\documentclass[final,5p,times,twocolumn,numbers]{elsarticle}

\usepackage{amsmath}
\DeclareMathOperator{\cov}{cov}
\usepackage{bm}
\usepackage{amssymb}
\usepackage{booktabs}
\usepackage{graphicx}
\usepackage{xcolor}
\usepackage[normalem]{ulem}
\usepackage{hyperref}
\hypersetup{hidelinks}
\let\ArxivMainUrlBreaks\UrlBreaks
\let\ArxivMainUrlSpecials\UrlSpecials
\newmuskip\ArxivMainUrlMuskip
\ArxivMainUrlMuskip=\Urlmuskip
\usepackage{xurl}
\let\ArxivSIUrlBreaks\UrlBreaks
\let\ArxivSIUrlSpecials\UrlSpecials
\newmuskip\ArxivSIUrlMuskip
\ArxivSIUrlMuskip=\Urlmuskip
\let\UrlBreaks\ArxivMainUrlBreaks
\let\UrlSpecials\ArxivMainUrlSpecials
\Urlmuskip=\ArxivMainUrlMuskip
\usepackage{float}
\usepackage{dblfloatfix}
\usepackage[section]{placeins}
\usepackage{subcaption}
\usepackage{tikz}
\usetikzlibrary{arrows.meta,fit,positioning,backgrounds}


\newdimen\ArxivFirstPageOriginalHoffset
\AddToHookNext{shipout/before}{\global\ArxivFirstPageOriginalHoffset=\hoffset\global\advance\hoffset by 4mm}
\AddToHookNext{shipout/after}{\global\hoffset=\ArxivFirstPageOriginalHoffset}

\begin{document}

\begin{frontmatter}

\author[1,2]{Danil Bortok\corref{cor1}}
\ead{bortok.de@phystech.edu}
\author[2,3]{Irina Yarysheva}
\author[2]{Timofei Miryashkin}
\cortext[cor1]{Corresponding author.}
\author[2,3]{Mikhail Polovinkin}
\author[1,2,3,4]{Nikita Rybin}
\author[2,3]{Alexander Shapeev}

\address[1]{Moscow Institute of Physics and Technology, Institutskiy Pereulok, 9, Dolgoprudny 141701, Russia}
\address[2]{Skolkovo Institute of Science and Technology, Skolkovo Innovation Center, Bolshoy boulevard, 30, bld. 1, Moscow 121205, Russia}
\address[3]{Digital Materials LLC, Bolshoy boulevard, 30, bld. 1, Moscow 121205, Russia}
\address[4]{Moscow Engineering Physics Institute, Kashirskoe Highway 31, 115409, Moscow, Russia}

\title{Bayesian phase--property maps for molten salt design: Application to LiF--NaF--KF}

\begin{abstract}
Materials design requires balancing target properties with phase stability
under operating conditions. For molten-salt electrolytes, this means
combining high ionic conductivity and low viscosity with a low liquidus
temperature. We construct phase--property maps across the full
LiF--NaF--KF composition range using moment tensor potentials trained
on density functional theory data, Bayesian free-energy reconstruction, and
Gaussian process models of density, viscosity, and ionic conductivity.
The reconstruction resolves asymmetric solid solutions and equilibria
involving up to four phases. The maps quantify statistical uncertainty and
support composition selection under liquidus-temperature constraints.
For the liquidus limits considered,
the highest predicted conductivity within the liquid region occurs on the
LiF--NaF cotectic, a valley in the liquidus surface.
With a liquidus-temperature limit of 823~K, the selected mixture is predicted to
have approximately 33\% higher conductivity and only 0.6\% higher viscosity
than the calculated ternary eutectic composition, both evaluated at 823~K.
Without fitting to experiment, liquidus boundaries agree with measurements
and density is reproduced within a few percent on average. Conductivity
agrees well for measured ternary mixtures except eutectic FLiNaK, where
deviations are larger. These maps connect phase stability and competing
properties to guide the selection of compositions and operating temperatures.
\end{abstract}


\end{frontmatter}
\raggedbottom

\section{Introduction}
\label{introduction}

Designing a multicomponent material requires selecting a composition and
operating temperature that jointly satisfy property and phase-stability
requirements. For molten-salt electrolytes, high ionic conductivity and low viscosity
must be balanced against the temperature required to maintain a liquid.
This balance matters for fluoride electrolytes used in titanium deposition and chromium
recovery~\cite{ElectrochemS03,ElectrochemS08}. Higher conductivity reduces
ohmic losses, while a low liquidus temperature permits liquid operation at
lower temperatures.

Phase–property maps support materials design at finite temperatures by combining information about phase boundaries and physical properties. Thermodynamic calculations can guide the selection of mixtures that meet specified phase-stability and property requirements. For example, FactOptimal can
minimize the liquidus temperature of salt mixtures under constraints on
composition and other properties~\cite{Bale2016FactSage}. Studies of molten
electrolytes have likewise combined thermodynamic calculations with property measurements to select mixtures by melting temperature and ionic
conductivity~\cite{Fujiwara2010Electrolytes,Hu2026Electrolyte}. Atomistic simulations can complement these approaches by supplying thermodynamic and property data from a consistent description of interatomic interactions, including where experimental coverage is limited. The challenge is to construct and validate these maps at a computational cost practical for exploring a wide range of compositions.

Density functional theory (DFT) can provide these atomistic data, but its computational cost limits extensive sampling over composition and temperature, particularly for viscosity and ionic conductivity, whose calculation requires long molecular-dynamics (MD) trajectories. Machine-learned interatomic potentials, including moment tensor potentials (MTPs), allow large-scale MD simulations using interactions fitted to DFT reference data~\cite{shapeev2016moment}. MTPs have already been used to predict thermophysical and transport properties of molten salts, including LiF-NaF-KF~\cite{Props_Rybin2024}, LiF-BeF$_{2}$~\cite{Polovinkin2026multiscale, Attarian2022} and
CaCl$_2$--KCl~\cite{Props_Polovinkin2026}. 

Locating the stable liquid region
requires comparable Gibbs free energies for the competing phases. Bayesian free-energy reconstruction uses Gaussian processes to infer
continuous free-energy surfaces from simulation data without prescribing
a fixed analytical expression for the full Gibbs free energy.
It also propagates statistical uncertainty to phase
boundaries~\cite{miryashkin2023bayesian}. The framework was developed
for binary systems and subsequently applied to a ternary metallic system
over a restricted composition range~\cite{Yarysheva2026inauhg}. These
demonstrations leave open how accurately and efficiently it can reconstruct
an ionic ternary system over its full composition range, including strongly
asymmetric solid solutions and complex multiphase equilibria.

We use LiF--NaF--KF as a benchmark because its three rock-salt solid
solutions exhibit markedly different composition ranges. Experimental
liquidus data~\cite{Holm1965PhaseRI,Bergman1941} and published thermodynamic
assessments~\cite{Wang2014FLiNaK,SchornePinto2024FLiNaK} provide complementary
references for validating the reconstruction. Previous MTP-based calculations addressed eutectic FLiNaK
(46.5/11.5/42~mol.\% LiF/NaF/KF)~\cite{Props_Rybin2024},
while subsequent simulations reported density, viscosity,
ionic conductivity, and other properties for 22 LiF--NaF--KF
compositions~\cite{Li2025FLiNaKProperties}. Our
focus is to connect continuous property predictions and their statistical
uncertainties to reconstructed phase boundaries, so that compositions can
be compared under a specified liquidus-temperature limit.

Using DFT-trained MTPs, we first establish a NaF--KF binary benchmark and
then reconstruct the full ternary LiF--NaF--KF system, including asymmetric
solid solutions and equilibria involving up to four phases. Separate
Gaussian-process models describe liquid density, viscosity, and ionic
conductivity; their continuous predictions and analytical gradients support
numerical optimization. Statistical uncertainty estimates for both phase
boundaries and properties can guide further sampling to improve precision. We assess
accuracy against experimental phase and property data, test consistency at
the binary limit, and quantify the computational cost of the complete
approach. 

We use the combined maps to identify compositions with the highest predicted ionic conductivity among those that are liquid at a specified temperature. We also evaluate the accompanying change in viscosity. The selected compositions lie on the LiF–NaF cotectic, a low-temperature valley in the liquidus surface. Along this valley, raising the allowed liquidus temperature increases the conductivity advantage over the calculated ternary eutectic composition, with each comparison made at the same temperature.

\section{Methods}
\label{sec:methods}

The calculations combine an atomistic description of the competing phases with statistical reconstruction of their thermodynamic and transport properties. DFT-trained moment tensor potentials (MTPs) provide the energies and forces for molecular dynamics (MD). Thermodynamic averages, harmonic reference data, and solid--liquid coexistence calculations constrain phase-specific Gibbs free energies through Gaussian process regression (GPR). Phase equilibria follow from these free energies, while separate GPR models interpolate liquid density from mean volumes and transport properties from longer MD trajectories. The thermodynamic reconstruction follows the binary and ternary formulations developed in Refs.~\cite{miryashkin2023bayesian,Yarysheva2026inauhg}; the definitions and working equations needed for the present salt system are given below.

\subsection{System definition and composition variables}

We consider stoichiometric LiF--NaF--KF mixtures with salt mole fractions $c_A=c_{\mathrm{KF}}$, $c_B=c_{\mathrm{LiF}}$, and \mbox{$c_C=c_{\mathrm{NaF}}=1-c_A-c_B$}. For the NaF--KF binary system, $c_B=0$ and $c_A$ is the independent composition variable. The phase set comprises the liquid and LiF-rich, NaF-rich, and KF-rich rock-salt solid solutions. Thermodynamic quantities are normalized per salt formula unit; a cell containing $N$ atoms has $N/2$ formula units. All thermodynamic calculations are performed at zero pressure.

\subsection{First-principles reference data and MTP training}

Interatomic interactions are described using level-16 Moment Tensor Potentials (MTPs) \cite{shapeev2016moment,zuo2020performance}. We first describe the training procedure for the NaF--KF binary potential. Reference energies, forces, and stresses were calculated with VASP \cite{VASP1,VASP3,VASP4} using the Perdew--Burke--Ernzerhof (PBE) exchange-correlation functional \cite{Perdew1996} supplemented by the Grimme D3 dispersion correction with Becke--Johnson damping \cite{Grimme2010,Grimme2011BJ}. The VASP projector-augmented-wave (PAW) datasets Li\_sv, Na\_pv,
K\_sv, and F were used for Li, Na, K, and F, respectively
\cite{Blochl1994,Kresse1999}. All DFT reference calculations used a plane-wave cutoff of 800~eV, a reciprocal-space k-point sampling density of 0.4~\AA$^{-1}$, and Gaussian smearing with a width of 0.1~eV.

\begin{figure}[t]
\centering
\includegraphics[clip,width=\linewidth]{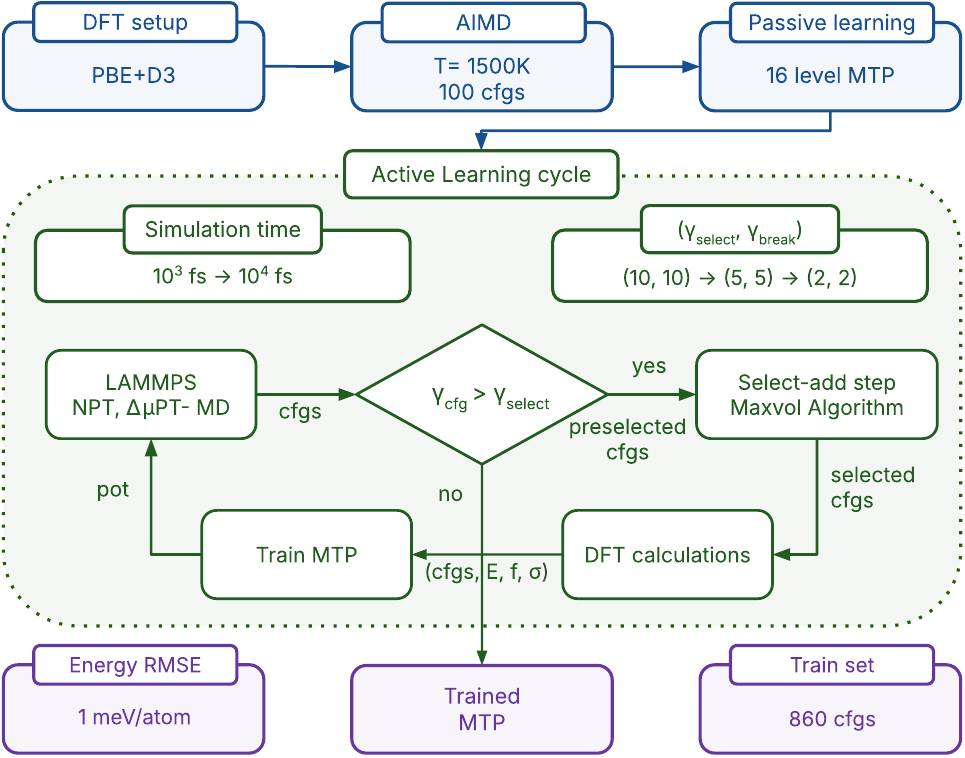}
\caption{Active-learning workflow used for MTP training. An initial MTP fitted to DFT reference configurations is used to generate MD trajectories. Configurations exceeding the extrapolation-grade selection threshold are collected, selected using the MaxVol algorithm, evaluated with DFT, and added to the training set for MTP refitting. The procedure is repeated with progressively stricter thresholds and extended trajectories until all simulations complete successfully. The final NaF--KF training set contains 860 configurations. The energy RMSE is approximately 1~meV/atom for both the training and independent test sets, while the force RMSE is below 20~meV/\AA. The overall training workflow required approximately 1000 CPU hours.}
\label{fig:mtp}
\end{figure}

The overall MTP training workflow is summarized in Fig.~\ref{fig:mtp}.
The initial training set contained a total of 100 configurations obtained
from \textit{ab initio} molecular dynamics (AIMD) at 1500~K in the isothermal--isobaric (NPT) ensemble.
The AIMD trajectory was 1000~fs long with a 1~fs time step.
This dataset was used to fit the initial MTP.

The training set was subsequently expanded by active learning using
MLIP-2 and MTP-driven MD simulations performed in LAMMPS
\cite{Podryabinkin2017,novikov2020mlip,lammps}. For these simulations, starting
configurations were constructed from 64-atom rock-salt cells, with
Na and K randomly distributed over the cation sublattice and F occupying
the anion sublattice. NPT simulations covered the full NaF--KF
composition range from 100 to 2000~K, using a KF mole-fraction step
of 0.03 and a temperature step of 100~K.

At each MTP-MD step, the extrapolation grade $\gamma_{\mathrm{cfg}}$ was evaluated. Configurations with $\gamma_{\mathrm{cfg}}>\gamma_{\mathrm{select}}$ were added to a candidate pool, while trajectories were terminated when $\gamma_{\mathrm{cfg}}>\gamma_{\mathrm{break}}$. The MaxVol algorithm was then used to select the most informative configurations for DFT evaluation \cite{maxvol}; these configurations were added to the training set and the MTP was refitted. Active learning was first carried out for 1000~fs trajectories and then repeated for trajectories extended to $10^4$~fs. The threshold pairs
\begin{equation}
 (\gamma_{\mathrm{select}},\gamma_{\mathrm{break}})
 \in \{(10,10),(5,5),(2,2)\}
\end{equation}
were applied sequentially. The procedure was considered converged when all trajectories completed successfully at the final threshold pair $(2,2)$. Sampling was then extended to the semigrand-canonical $\Delta\mu$PT ensemble over the same temperature range using chemical-potential differences chosen to cover the full composition interval.

The final NaF--KF training set contained 860 configurations. The energy root-mean-square error (RMSE) was approximately 1~meV/atom for both the training data and an independent test set spanning different temperatures, compositions, and phases, while the corresponding RMSE for atomic forces was below 20~meV/\AA. We applied the same training procedure to LiF--NaF--KF, obtaining a ternary training set of 1944 configurations. The independently trained binary and ternary MTPs were then used for the corresponding thermodynamic and liquid-property calculations.

\subsection{Thermodynamic sampling and reference free energies}

Three types of atomistic data constrain the free energies. Semigrand-canonical MD at fixed temperature, zero pressure, and prescribed chemical-potential differences supplies mean energies and compositions. Melting-point constraints are obtained from solid--liquid coexistence simulations \cite{meltingpoint}, while finite-displacement calculations using Phonopy provide the harmonic reference data \cite{Togo2023,Parlinski1997}. All thermodynamic MD simulations use a 1~fs time step and Langevin temperature control. For the binary NaF--KF system, each state point is equilibrated for 20~ps and followed by a 20~ps production trajectory, whereas for the ternary LiF--NaF--KF system both equilibration and production stages are 100~ps long. Thermodynamic averages are obtained from eight independent trajectories per state point.

In the semigrand-canonical simulations, MD segments alternate with Monte Carlo moves that change cation identities. NPT simulations at fixed composition are performed from approximately 10~K up to the corresponding melting region, providing a continuous connection between the low-temperature harmonic reference and the finite-temperature thermodynamic data. The binary dataset includes cells containing approximately 200--2000 atoms for extrapolation to the thermodynamic limit, while all ternary thermodynamic calculations use 512-atom cells. The stability of the intended phase during sampling is monitored using time traces of relevant physical observables together with structural analysis and inspection of the final configurations.

We separate known reference contributions from the part inferred from atomistic data by writing
\begin{equation}
 G=G_{\mathrm{ref}}-TS.
 \label{free_energy}
\end{equation}
Here $S=(G_{\mathrm{ref}}-G)/T$ is the reconstructed function, rather than the full thermodynamic entropy. The reference removes known limiting contributions before fitting the remaining dependence on temperature and composition. In the reconstruction equations below, temperature is expressed in energy units ($k_B=1$, $\beta=1/T$); the transport equations retain $k_B$ explicitly.

For compactness, define
\begin{equation}
\begin{aligned}
 h(\mathbf c)&=\sum_{i=A,B,C}c_i\log c_i,\\
 E_0(\mathbf c)&=E_Ac_A+E_Bc_B+E_Cc_C,
\end{aligned}
\end{equation}
where $\mathbf c=(c_A,c_B)$, $E_A$, $E_B$, and $E_C$ are the reference energies of KF, LiF, and NaF, respectively, and $c\log c$ is defined by continuity at $c=0$. The crystalline and liquid references are
\begin{equation}
\begin{aligned}
G_{\mathrm{ref}}^{\mathrm{sol}}
&=E_0(\mathbf c)+Th(\mathbf c)-2T\log N\\
&\quad+2T-3T\log(2\pi T),\\
G_{\mathrm{ref}}^{\mathrm{liq}}
&=Th(\mathbf c)-2T\log N.
\end{aligned}
\end{equation}
These reference terms do not constrain the total free energy to ideal mixing, since the residual is inferred from the atomistic data.

Because the thermodynamic MD data constrain derivatives of $S$, they leave an additive constant corresponding to a term proportional to $T$ in $G$. Relative free energies therefore require reference constraints. For each pure-salt crystal, the harmonic reference is expressed as
\begin{equation}
\begin{aligned}
 S(0,\mathbf c,N)
 &=\lim_{T\to0}\frac{G_{\mathrm{ref}}-G}{T}\\
 &=-\frac{1}{N}\log\det\hat H_0(N),
\end{aligned}
\label{eq:hessian}
\end{equation}
where $\hat H_0$ is the reduced ground-state potential-energy Hessian, with the three rigid-translation degrees of freedom fixed, following the harmonic-reference convention in Appendix~A of Ref.~\cite{miryashkin2023bayesian}.

For each pure salt (LiF, NaF, or KF), equality of the liquid and corresponding crystal free energies at the calculated melting point supplies a reference constraint. Define $\Delta G_{\mathrm{ls}}=G_{\mathrm{liq}}-G_{\mathrm{sol}}$. At the pure-salt composition $\mathbf c_m$ and fixed system size,
\begin{equation}
\begin{aligned}
 \Delta G_{\mathrm{ls}}(T_m,\mathbf c_m,N)&=0,\\
 u_{\mathrm{ls}}
 &=\left|
 \frac{\partial\Delta G_{\mathrm{ls}}}{\partial T}
 \right|_{T_m,\mathbf c_m,N}\Delta T_m,
\end{aligned}
\label{melting_point}
\end{equation}
where $\Delta T_m$ is the statistical uncertainty of the coexistence melting temperature and $u_{\mathrm{ls}}$ is its contribution to the uncertainty of the free-energy constraint \cite{meltingpoint}.

\subsection{Gaussian-process free-energy reconstruction}
\label{sec:GPR}

Bars denote estimates of mean observables obtained from the MD simulations. Thermodynamic identities relate these observables to derivatives of the residual \cite{miryashkin2023bayesian,Yarysheva2026inauhg}:
\begin{equation}
\begin{aligned}
 \frac{\partial S}{\partial T}
 &=\frac{\bar E}{T^2}
   +\frac{\partial(\beta G_{\mathrm{ref}})}{\partial T},\\
 \frac{\partial S}{\partial c_i}
 &=-\beta\mu_i
   +\frac{\partial(\beta G_{\mathrm{ref}})}{\partial c_i},
 \qquad i=A,B.
\end{aligned}
\end{equation}
The $\mu_i$ are chemical-potential differences relative to component $C$ (NaF), conjugate to the independent salt fractions.
The mean energies constrain the temperature derivative of $S$,
while the imposed chemical-potential differences constrain its composition
derivatives.

The covariance matrix of the estimated mean energy and compositions
is obtained from the independent trajectories. We estimate uncertainties in
the thermodynamic derivatives by linearizing their dependence on the mean
energy and compositions, retaining energy--composition and
composition--composition covariances
(Supplementary Section~\ref{SI-sec:gp_details}).

We place a Gaussian-process (GP) prior on $S$. Introduce the input vector $\mathbf x=(T,c_A,c_B,N^{-1})$ and covariance
\begin{equation}
 k(\mathbf x_1,\mathbf x_2)
 =\cov[S(\mathbf x_1),S(\mathbf x_2)].
\end{equation}
The squared-exponential factor is written as
\begin{equation}
\begin{aligned}
 R_{12}&=\exp\!\left[
 -\frac12\sum_{d=1}^{4}
 \frac{(x_{1d}-x_{2d})^2}{\ell_d^2}\right],\\
 (\ell_1,\ell_2,\ell_3,\ell_4)
 &=(\theta_T,\theta_{c_A},\theta_{c_B},\theta_N).
\end{aligned}
\end{equation}
The crystalline kernel is
\begin{equation}
 k_{\mathrm{cryst}}(\mathbf x_1,\mathbf x_2)
 =\theta_0^2+\theta_f^2R_{12}.
\end{equation}
For the liquid, additional terms represent composition-linear contributions to the energy:
\begin{equation}
\begin{aligned}
 k_{\mathrm{liq}}(\mathbf x_1,\mathbf x_2)
 &=\theta_0^2+\theta_f^2R_{12}\\
 &\quad+\sum_{i=A,B,C}
 \theta_i^2\frac{c_{i,1}c_{i,2}}{T_1T_2}.
\end{aligned}
\label{eq:kernel_liq}
\end{equation}
Here $c_{C,r}=1-c_{A,r}-c_{B,r}$ for input $r=1,2$. The amplitudes and length scales are fitted hyperparameters.

Derivative observations are incorporated by applying the corresponding differential operators to the covariance kernel \cite{williams2006gaussian}. For example,
\begin{equation}
 \cov[\partial_{T_1}S(\mathbf x_1),S(\mathbf x_2)]
 =\partial_{T_1}k(\mathbf x_1,\mathbf x_2).
\end{equation}
Following the original formulation, the GP likelihood includes the estimated sampling variance of each derivative observation but neglects correlations between the sampling errors of different derivative observations at the same thermodynamic state point.

Hyperparameters are determined by maximizing the log marginal
likelihood. The GP posterior and likelihood formulas are given in
Supplementary Section~\ref{SI-sec:gp_details}.
The system-size input permits evaluation at $N^{-1}=0$, corresponding to the thermodynamic limit.

\subsection{Phase-equilibrium calculation}

At a given temperature and pressure, equilibrium minimizes the total Gibbs free energy subject to conservation of the overall salt composition. For a candidate set $\mathcal P$ of coexisting phases, write $\mathbf c^p=(c_A^p,c_B^p)$. Equality of the common-tangent slopes and intercept gives
\begin{equation}
\begin{aligned}
 \partial_{c_A}G_p(T,\mathbf c^p)&=\lambda_A,\\
 \partial_{c_B}G_p(T,\mathbf c^p)&=\lambda_B,\\
 G_p(T,\mathbf c^p)
 -\lambda_A c_A^p-\lambda_B c_B^p&=\omega.
\end{aligned}
\label{eq:common_tangent_general}
\end{equation}
These conditions hold for every phase $p\in\mathcal P$. The common slopes $\lambda_A$ and $\lambda_B$ are the chemical-potential differences shared by the coexisting phases, and $\omega$ is the tangent-plane intercept.
The phase fractions $f_p$ satisfy
\begin{equation}
\begin{aligned}
 \sum_{p\in\mathcal P}f_p&=1,\qquad f_p\geq0,\\
 \sum_{p\in\mathcal P}f_p\mathbf c^p&=\mathbf c_{\mathrm{overall}}.
\end{aligned}
\end{equation}
A common tangent describes stable equilibrium only if no competing free-energy surface lies below it. Local tangencies alone can also describe metastable states. The calculated phase regions are therefore interpreted within the chosen set of solid solutions and liquid.

The coexistence conditions are solved using nonlinear least squares, and uncertainties are propagated from the GP posterior using the linearized Jacobian-based procedure of Ref.~\cite{miryashkin2023bayesian}.

\subsection{Liquid-state properties and their interpolation}
\label{sec:properties}

Transport properties and the density of the ternary system are evaluated using the MD protocol used in our previous molten-salt studies \cite{Props_Rybin2024, Props_Polovinkin2026}. The simulation cells for the binary transport calculations contain 1000, 1728, 2744, and 4096 atoms, whereas the calculations of ternary-system properties use cells containing 1000 atoms. At each state point, the system is equilibrated for 50~ps in the NPT ensemble, after which a 1~ns production run is performed in the same ensemble with a time step of 1~fs. The thermostat and barostat coupling time constants are 0.1 and 1~ps, respectively. Replica averages are obtained from five independent trajectories, each initialized with different velocities.

The density of the binary system is calculated using mean volumes
from the thermodynamic dataset.
The density is evaluated from the mean cell volume:
\begin{equation}
 \rho=\frac{m}{\bar V},
 \label{eq_dens}
\end{equation}
where $m$ is the cell mass. Dynamic viscosity and ionic conductivity are calculated from the Green--Kubo relations \cite{GK_Green1954,GK_Kubo1957}. For viscosity, the stress autocorrelation function is averaged over the three off-diagonal components \cite{GK_Maginn2018}:
\begin{equation}
 C_P(t)=\frac{1}{3}
 \sum_{\alpha\beta\in\{xy,xz,yz\}}
 \overline{
 P_{\alpha\beta}(0)P_{\alpha\beta}(t)
 } .
\end{equation}
The finite-time Green--Kubo estimate of viscosity is
\begin{equation}
 \eta(t_{\mathrm{cut}})
 =\frac{\bar V}{k_B T}
 \int_0^{t_{\mathrm{cut}}} C_P(t)\,\mathrm dt.
 \label{eq_visc}
\end{equation}

The total ionic charge flux is
\begin{equation}
 \mathbf J(t)=e\sum_i z_i\mathbf v_i(t),
 \label{J}
\end{equation}
where $e$ is the elementary charge and $\mathbf v_i(t)$ is the velocity of ion $i$; we use $z_{\mathrm{Li,Na,K}}=+1$ and $z_{\mathrm F}=-1$. For ionic conductivity, the three Cartesian components of the charge flux are accumulated independently and combined assuming isotropy,
\begin{equation}
 C_J(t)=\overline{\mathbf J(0)\cdot\mathbf J(t)} .
\end{equation}
The conductivity is calculated as
\begin{equation}
 \sigma(t_{\mathrm{cut}})
 =\frac{1}{3\bar V k_B T}
 \int_0^{t_{\mathrm{cut}}} C_J(t)\,\mathrm dt.
 \label{ec_GK}
\end{equation}
Because the total charge flux is correlated before integration, the resulting conductivity includes cross-correlations between different ionic species \cite{walz2021microscopic}. Both correlation functions are accumulated using time origins throughout the full 1~ns production trajectory and sampled at every MD step, corresponding to a sampling interval of 1~fs.

Here $T$ is the temperature in kelvin and $t_{\mathrm{cut}}=30$~ps is used for both properties. Running-integral tests for selected liquid states support convergence within the replica variability at this cutoff (Supplementary Section~\ref{SI-sec:gk}).

Previous finite-size tests showed that the dependence of viscosity and ionic conductivity on the simulation-cell size is within the statistical uncertainty \cite{Props_Polovinkin2026}; this motivates the use of 1000-atom cells for the ternary property simulations. The binary transport dataset includes four cell sizes, enabling GPR extrapolation to the thermodynamic limit.

Separate GPR models interpolate the liquid properties as functions of
temperature, composition, and system size. The \mbox{GP} inputs are written as
$(T,c_A,N)$ for binary \mbox{models} and $(T,c_A,c_B,N)$ for ternary \mbox{models}.
The same squared-exponential covariance kernels as in the solid-phase
free-energy reconstruction are used, with hyperparameters optimized
independently for each property by maximizing the marginal likelihood.
Binary maps are evaluated at $N=10^{30}$ to approximate the
thermodynamic limit, while ternary maps are evaluated at $N=1000$.

The volume models use volume per salt formula unit as the training
target. For both binary and ternary density models, the GP posterior mean is
converted to density, with uncertainty propagated as

\begin{equation}
\begin{aligned}
 \rho_{\mathrm{GP}}&=\frac{\bar m_{\mathrm{salt}}}{\bar v},\\
 u_\rho&\simeq\rho_{\mathrm{GP}}\frac{u_v}{\bar v}.
\end{aligned}
\end{equation}
Here $\bar m_{\mathrm{salt}}$ is the composition-weighted mass of
one formula unit, while $\bar v$ and $u_v$ are the GP posterior
mean and standard deviation of the volume. Viscosity and ionic
conductivity are fitted directly.

The models are trained on replica-averaged values, with the standard error
of the mean supplied as the GP observation uncertainty. Their posterior
variances quantify uncertainty conditional on the fitted GP models
and the MTP-generated dataset, excluding systematic errors from
the interatomic potentials and DFT reference calculations.
Experimental data are used only for comparison and do not enter
the fits. Property maps are restricted to the calculated stable
liquid region.

\subsection{Composition selection under a liquidus-temperature constraint}
\label{sec:selection_method}

To demonstrate composition selection for LiF--NaF--KF, we maximize
the predicted ionic conductivity $\sigma(\mathbf c,T)$ over composition
at temperatures from 773 to 923~K,
subject to $T_{\mathrm{liq}}(\mathbf c)\leq T$, where
$T_{\mathrm{liq}}(\mathbf c)$ is the reconstructed liquidus temperature.
The GP models provide smooth property predictions and analytical gradients
with respect to composition and temperature, supporting constrained
numerical optimization.

Percentage changes in conductivity and viscosity are expressed relative to the
calculated ternary eutectic composition, with both compositions evaluated
at the same temperature. Along the cotectic path, this temperature equals
the liquidus temperature of the selected composition and therefore varies
along the path.

\section{Results}
We first benchmark the methodology for NaF--KF and then reconstruct
the phase diagram across the full LiF--NaF--KF composition range.
We examine continuous maps of density, viscosity, and ionic conductivity,
assess consistency at the binary limit, and compare the predictions
with experimental data. Finally, we use the combined phase--property maps to select compositions with higher ionic conductivity while
accounting for liquid stability.

\subsection{NaF--KF benchmark: binary phase diagram reconstruction}
NaF--KF provides a convenient benchmark because it contains only the
NaF-rich and KF-rich rock-salt solid solutions and the liquid phase, without
additional intermediate compounds.

The NaF--KF reconstruction combines thermodynamic MD data from eight independent 20~ps production trajectories per state point, harmonic force constants, and melting-point data. The sampled temperatures, compositions, and cell sizes are shown in Supplementary Fig.~\ref{SI-fig:nafkf_points}.

Melting points with statistical uncertainties were calculated from coexistence simulations in the NPT ensemble \cite{meltingpoint}. The melting points of the NaF and KF phases were determined to be $T_{\text{NaF}} = (1293 \pm 1)\text{K}$ and $T_{\text{KF}} = (1105 \pm 1)\text{K}$, respectively. These values are close to the experimental data, $T_{\text{NaF}}^{\text{exp}} = 1268 \text{K}$ and $T_{\text{KF}}^{\text{exp}} = 1132\text{K}$ \cite{Holm1965PhaseRI}. Both melting points and second-order force constants were extrapolated to the thermodynamic limit using Gaussian process regression.

\begin{figure*}[!t]
	\centering
	\begin{minipage}[h]{0.33\linewidth}
		\center{\includegraphics[clip, width=1\linewidth]{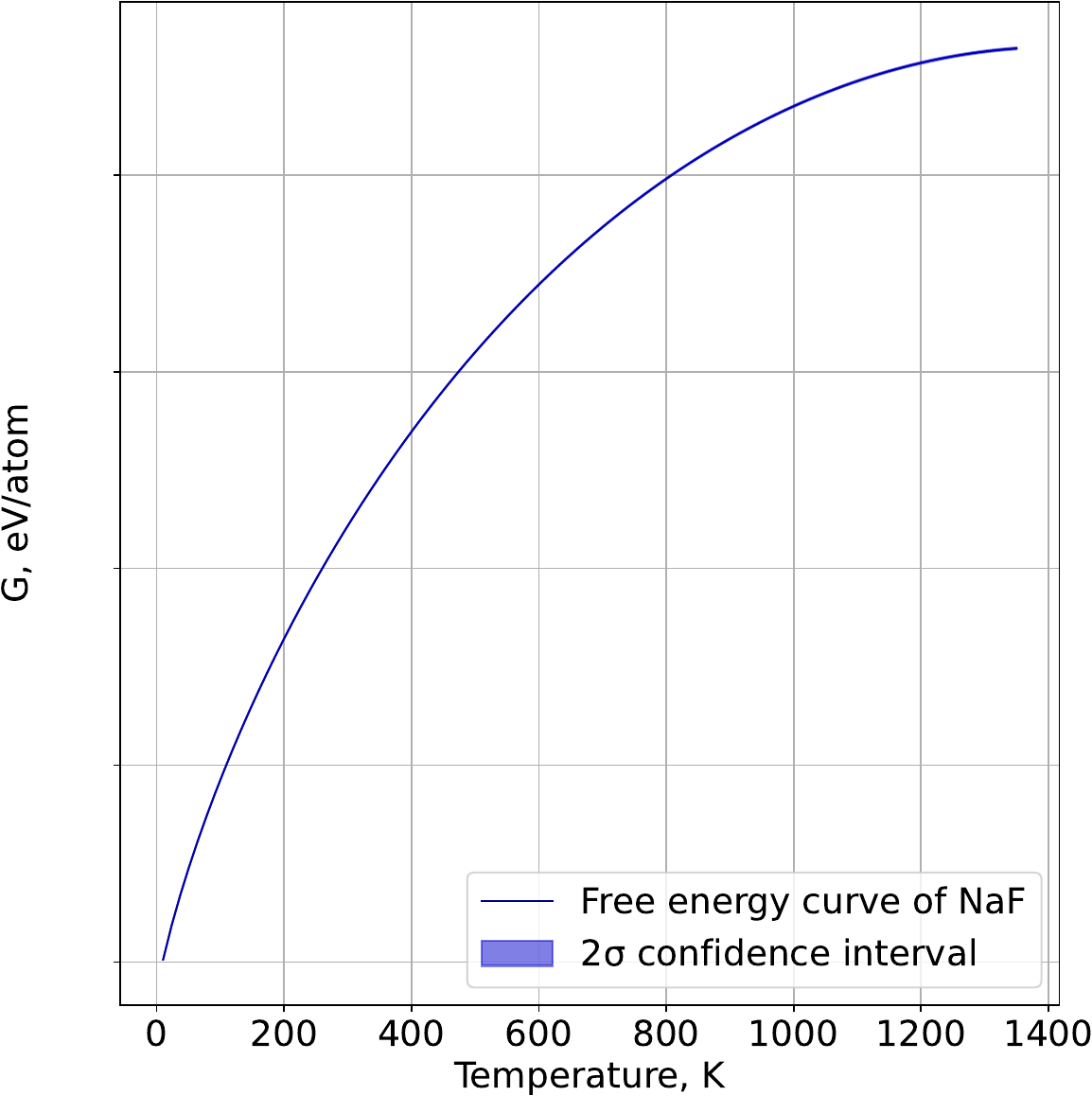}} \\ (a)
	\end{minipage}
 	\begin{minipage}[h]{0.33\linewidth}
		\center{\includegraphics[clip, width=1\linewidth]{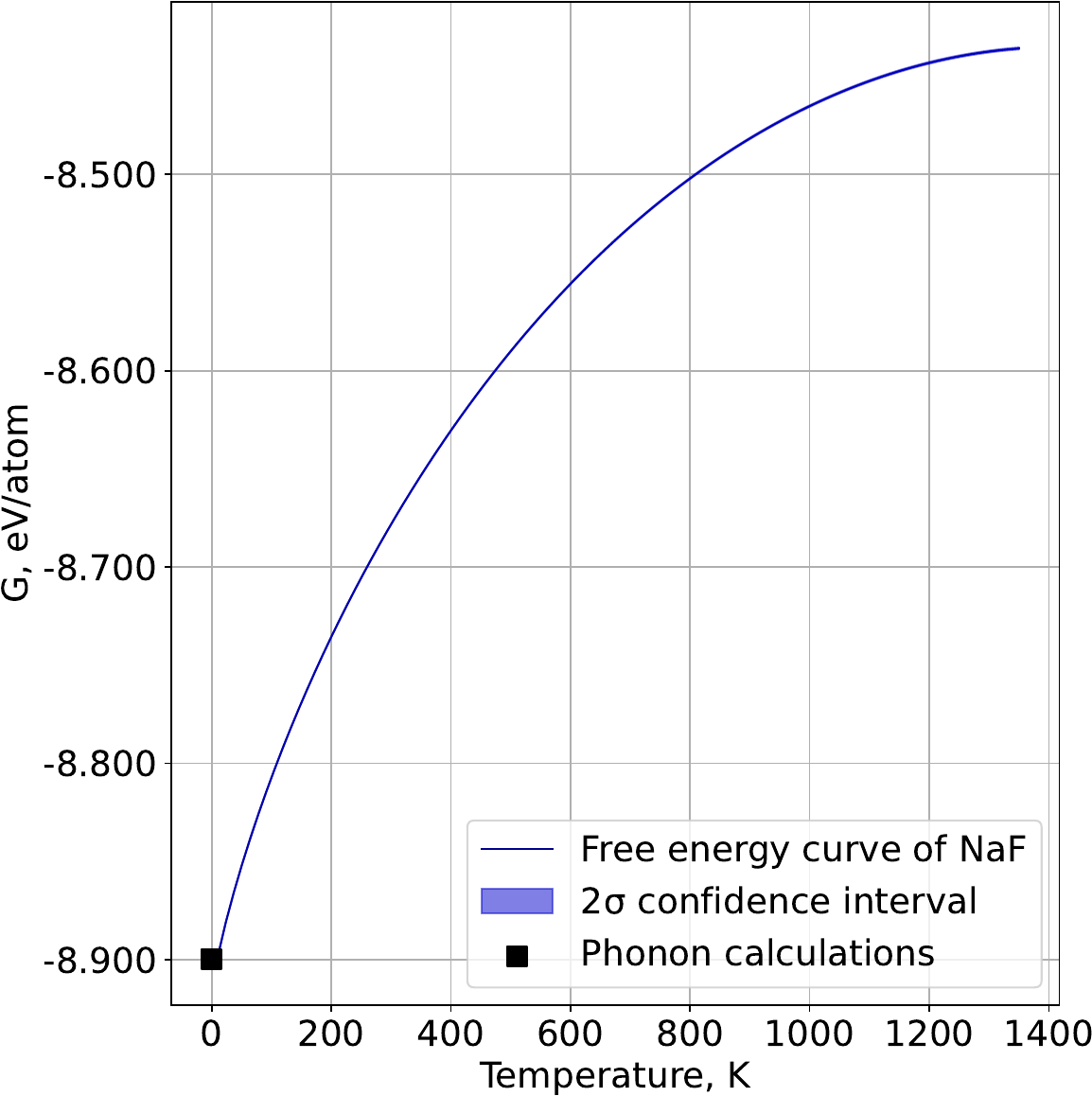}} \\ (b) 
	\end{minipage}
     \begin{minipage}[h]{0.33\linewidth}
		\center{\includegraphics[clip, width=1\linewidth]{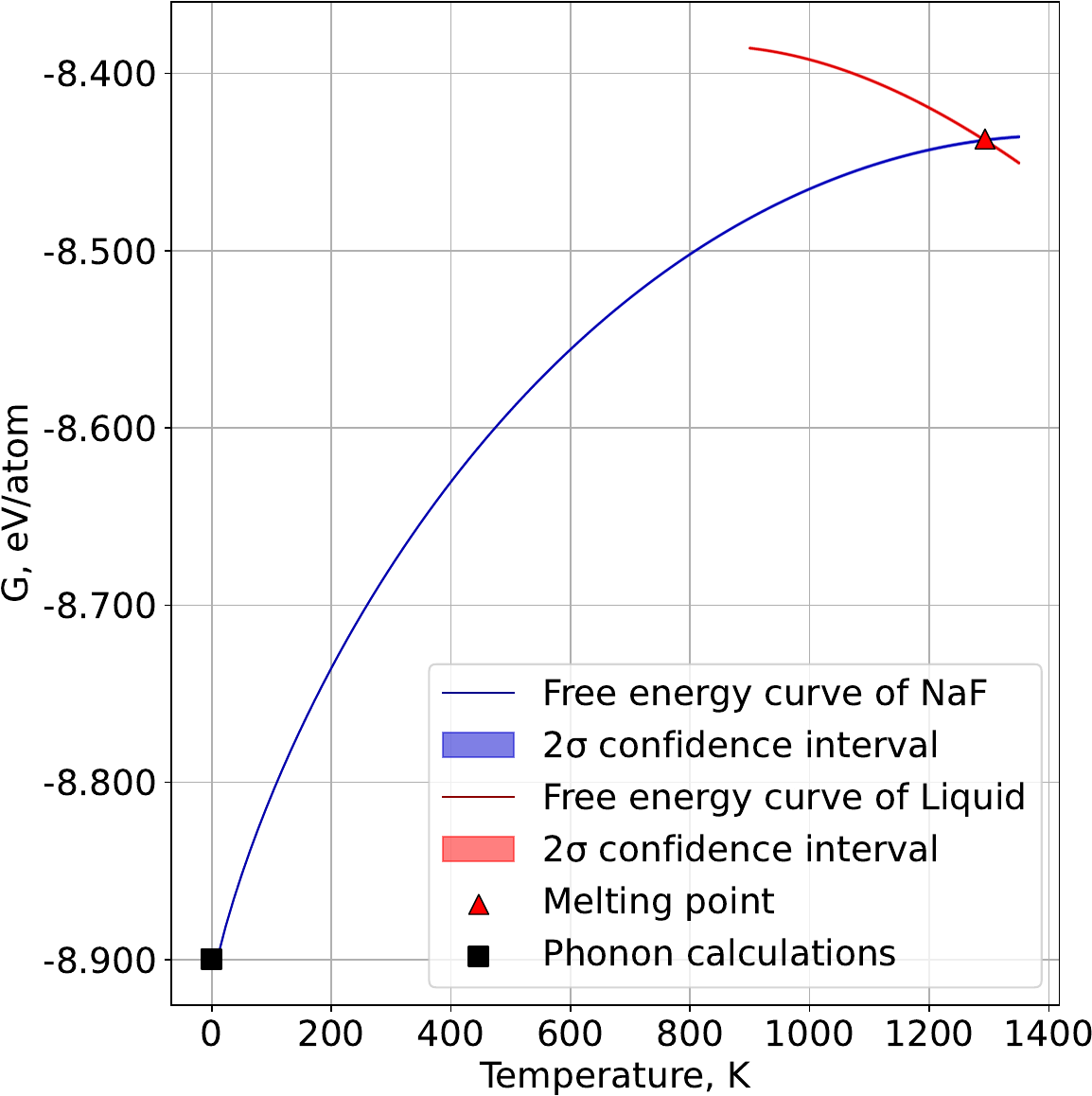}} \\ (c) 
	\end{minipage}
	\caption{
    Gibbs free energies $G(T,c=0)$ for the NaF phase and the liquid phase. The curves are shown together with their 2$\sigma$ confidence intervals.
    (a) Gibbs free energy of the NaF phase reconstructed using Gaussian process regression up to an integration constant.
    (b) The integration constant for the NaF phase is determined using the phonon calculations at 0\,K.
    (c) The integration constant for the liquid phase is obtained from the equality of Gibbs free energies with the NaF phase at the melting temperature.
    }
	\label{fig:curves}
\end{figure*}

Figure~\ref{fig:curves} illustrates how the reference constraints described in Methods make the reconstructed phase free energies comparable. The thermodynamic derivatives obtained from MD determine $G/T$ up to an additive constant, corresponding to a term proportional to $T$ in $G$ [Fig.~\ref{fig:curves}(a)].

The zero-temperature harmonic reference fixes this constant for the NaF solid [Fig.~\ref{fig:curves}(b)], while equality of the solid and liquid free energies at the calculated melting temperature anchors the liquid [Fig.~\ref{fig:curves}(c)]. With the corresponding reference constraints for KF, the free energies of both solid phases and the liquid can be compared to determine phase equilibrium.

\subsubsection{Phase diagram and validation against experiment}

\begin{figure}[!htbp]
	\centering 
	\includegraphics[clip, width=\linewidth]{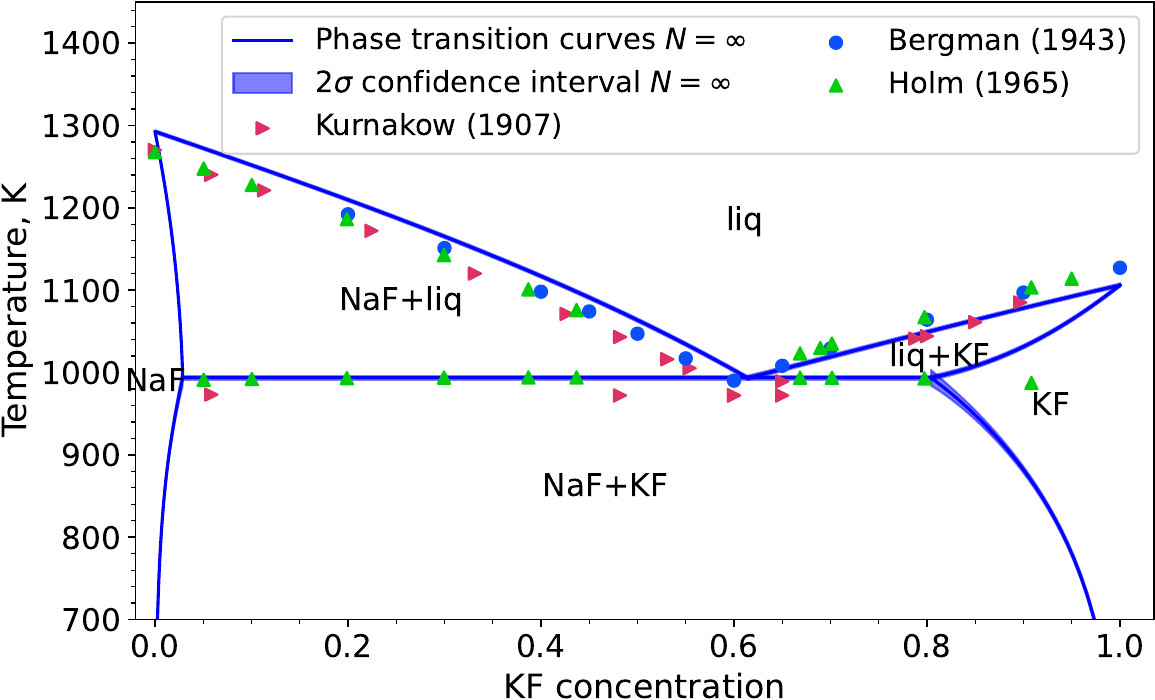}	
    \caption{
    Phase diagram of the NaF--KF system in the thermodynamic limit.
    Shaded bands show $\pm2\sigma$ statistical uncertainty in the reconstructed phase boundaries.
    Experimental data \cite{Kurnakow, BergmanNagorny1943, Holm1965PhaseRI} are included for comparison.
    The calculated liquidus and eutectic temperatures differ from experiment by less than 40~K.
    } 
	\label{fig:nafkf_diagram}
\end{figure}

Figure~\ref{fig:nafkf_diagram} shows the reconstructed NaF--KF phase diagram in the thermodynamic limit. The calculated liquidus and eutectic temperatures differ from the available experimental values by less than 40~K \cite{Kurnakow,BergmanNagorny1943,Holm1965PhaseRI}.

The finite-size comparison in Supplementary Section~\ref{SI-sec:size} (Fig.~\ref{SI-fig:nafkf_natoms}) shows that phase boundaries obtained with a 512-atom cell are already close to the thermodynamic-limit result. This supports the use of 512-atom cells in the subsequent ternary calculations. The complete binary reconstruction required approximately $2\times10^4$ CPU hours, providing a computational baseline for extending the approach to the full LiF--NaF--KF composition space.

\subsection{LiF--NaF--KF ternary phase diagram}
The LiF--NaF--KF reconstruction combines thermodynamic MD data for the
three rock-salt solid solutions and the liquid with phonon reference
calculations and melting-point constraints
(Supplementary Fig.~\ref{SI-fig:lifnafkf_points}). The pure-salt melting
temperatures calculated with the ternary MTP are summarized in
Table~\ref{tab:mpflinak} and differ from experiment by 20--42~K
(approximately 1.6--3.8\%).

\begin{table}[h]
\centering
\caption{Comparison of calculated melting points of LiF, NaF, and KF with experimental values reported by Holm~\protect\cite{Holm1965PhaseRI}. Calculated values are coexistence constraints obtained for systems containing \mbox{512 atoms} and used in the ternary reconstruction.}
\begin{tabular}{ccc}
\toprule
&$T_{\text{calc}},\,K$ & $T_{\text{exp}},\,K$ \\
\midrule
$T_{\text{m}\mathrm{\,LiF}}$ & $1161.2 \pm 1.0$ & 1119 \\
$T_{\text{m}\mathrm{\,NaF}}$ & $1288.0 \pm 1.0$ & 1268 \\
$T_{\text{m}\mathrm{\,KF}}$  & $1097.7 \pm 1.0$ & 1132 \\
\bottomrule
\end{tabular}
\label{tab:mpflinak}
\end{table}

\begin{figure*}[!t]
	\centering
	\begin{minipage}[h]{0.5\linewidth}
		\center{\includegraphics[clip, width=1\linewidth]{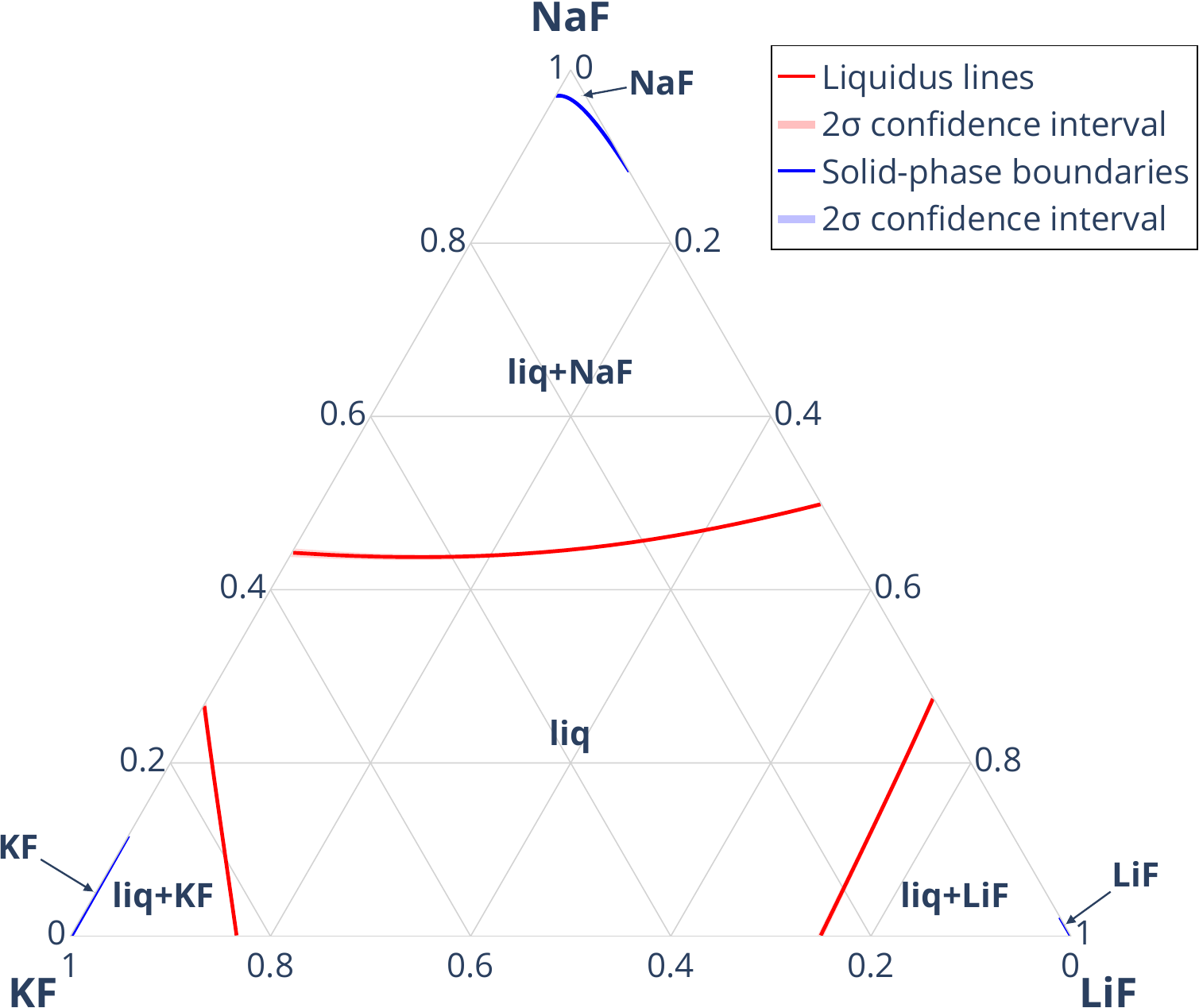}} \\ (a)
	\end{minipage}
 	\begin{minipage}[h]{0.48\linewidth}
		\center{\includegraphics[clip, width=1\linewidth]{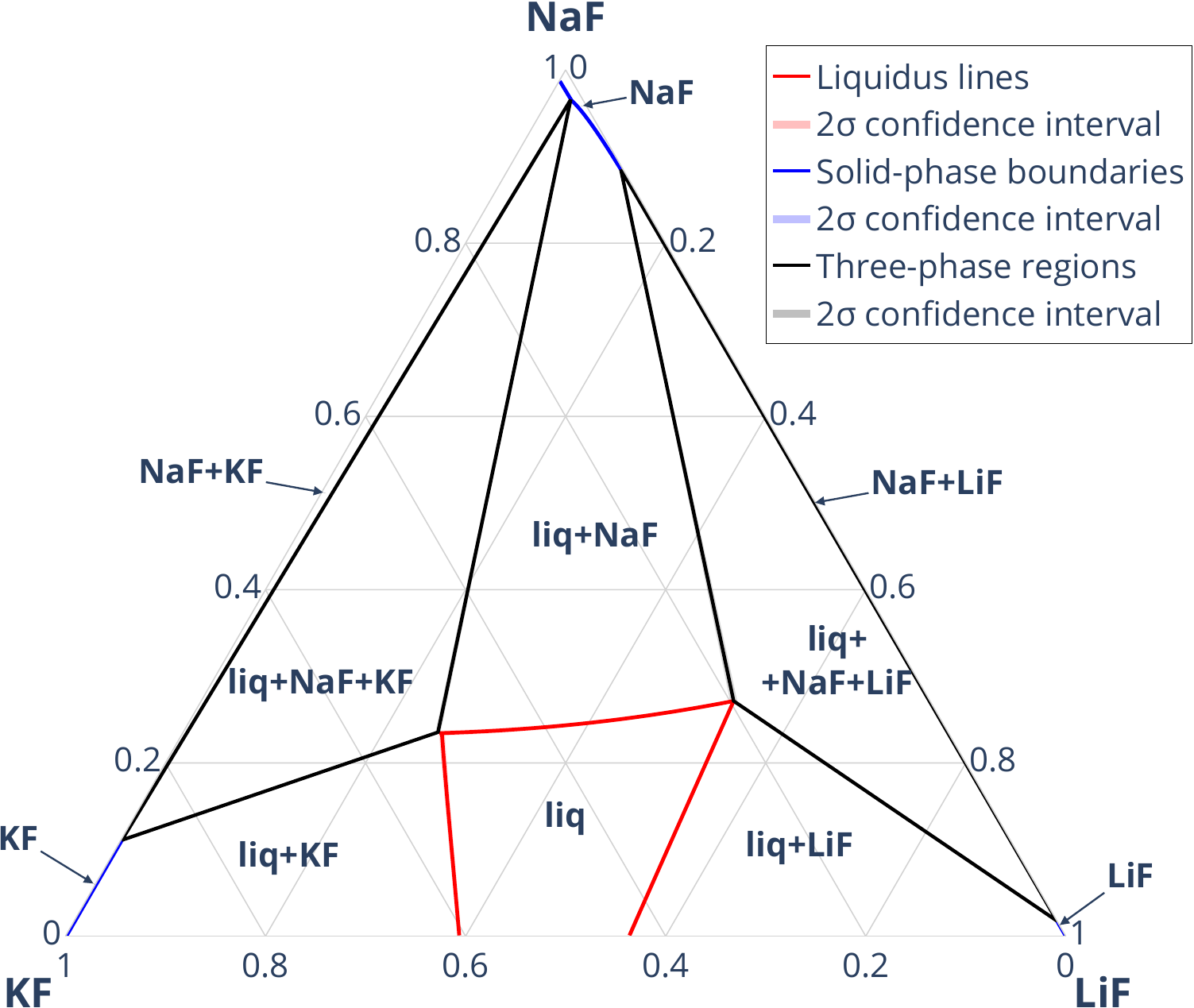}} \\ (b) 
	\end{minipage}
    \centering
	\begin{minipage}[h]{0.5\linewidth}
		\center{\includegraphics[clip, width=1\linewidth]{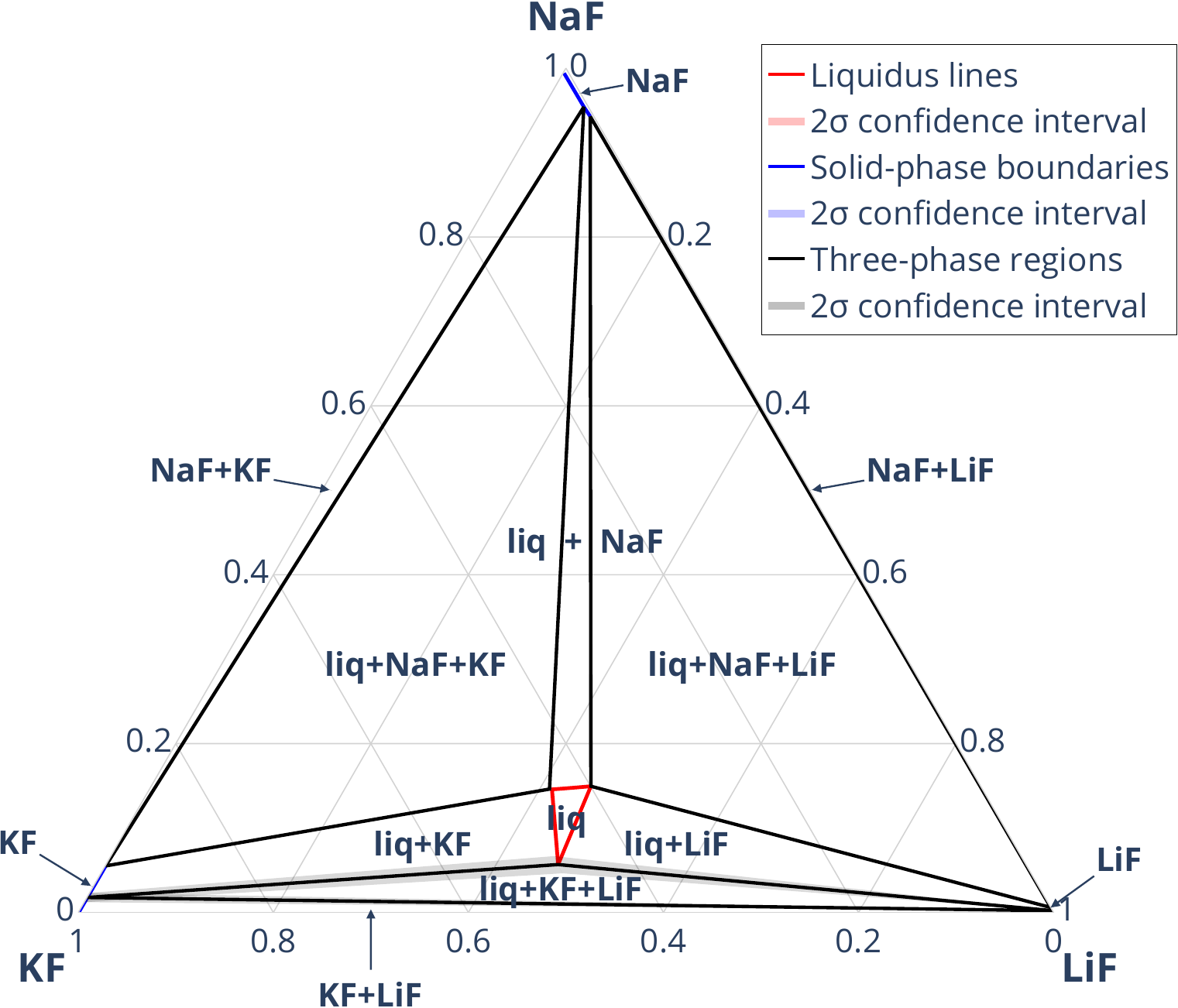}} \\ (c)
	\end{minipage}
 	\begin{minipage}[h]{0.48\linewidth}
		\center{\includegraphics[clip, width=1\linewidth]{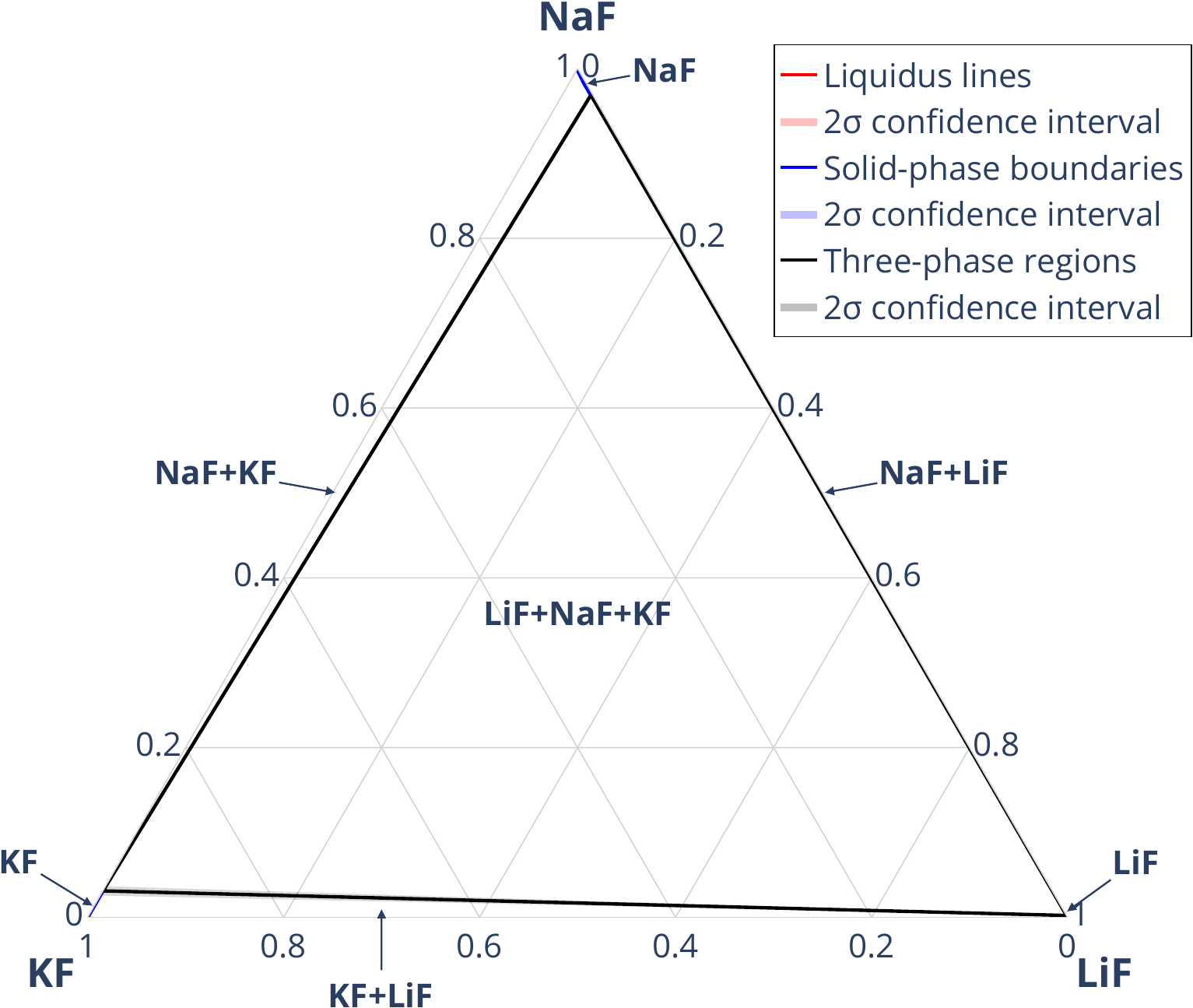}} \\ (d) 
	\end{minipage}
    \caption{
    Isothermal sections of the phase diagram of the LiF--NaF--KF system at
    (a) $T=1023$ K, (b) $T=873$ K, (c) $T=773$ K, and (d) $T=700$ K.
    Phase boundaries are shown together with their 2$\sigma$ confidence intervals.
    All single-, two-, and three-phase regions present in these sections are resolved.
    Along the NaF--KF edge, the reconstructed boundaries remain consistent with the direct binary calculation shown in Fig.~\ref{fig:nafkf_diagram}.
    }
	\label{fig:lifnafkf}
\end{figure*}

The ternary reconstruction resolves phase equilibria over the full
LiF--NaF--KF composition range, including markedly different solid-solution
ranges and the associated two- and three-phase regions
(Fig.~\ref{fig:lifnafkf}). At 1023~K [Fig.~\ref{fig:lifnafkf}(a)], a broad
single-phase liquid region is bordered by regions of coexistence with each
of the three rock-salt solid solutions. The NaF-rich solid solution extends
toward both LiF and KF, more strongly toward LiF. Both the KF-rich and
LiF-rich solid solutions extend mainly toward NaF, but the composition
range of the KF-rich phase is much wider. Mutual solubility between LiF
and KF is limited.

As temperature decreases, the fully liquid composition region contracts
and three-phase coexistence regions appear. At 873~K
[Fig.~\ref{fig:lifnafkf}(b)], two such regions contain the liquid together
with the NaF-rich phase and either the LiF-rich or KF-rich phase.
At 773~K [Fig.~\ref{fig:lifnafkf}(c)], a third region involving the liquid
and the LiF-rich and KF-rich phases is also present, leaving only a small
fully liquid region. At 700~K [Fig.~\ref{fig:lifnafkf}(d)], below the
ternary eutectic, the liquid is no longer stable and a broad region of
coexistence among the three solid solutions occupies the interior of the
composition triangle. The overall phase-diagram topology is qualitatively
consistent with the reported experimental phase relations
\cite{Holm1965PhaseRI,Aukrust,Bergman1941}.

\begin{figure*}[!t]
	\centering 
	\includegraphics[clip, width=0.49\textwidth]{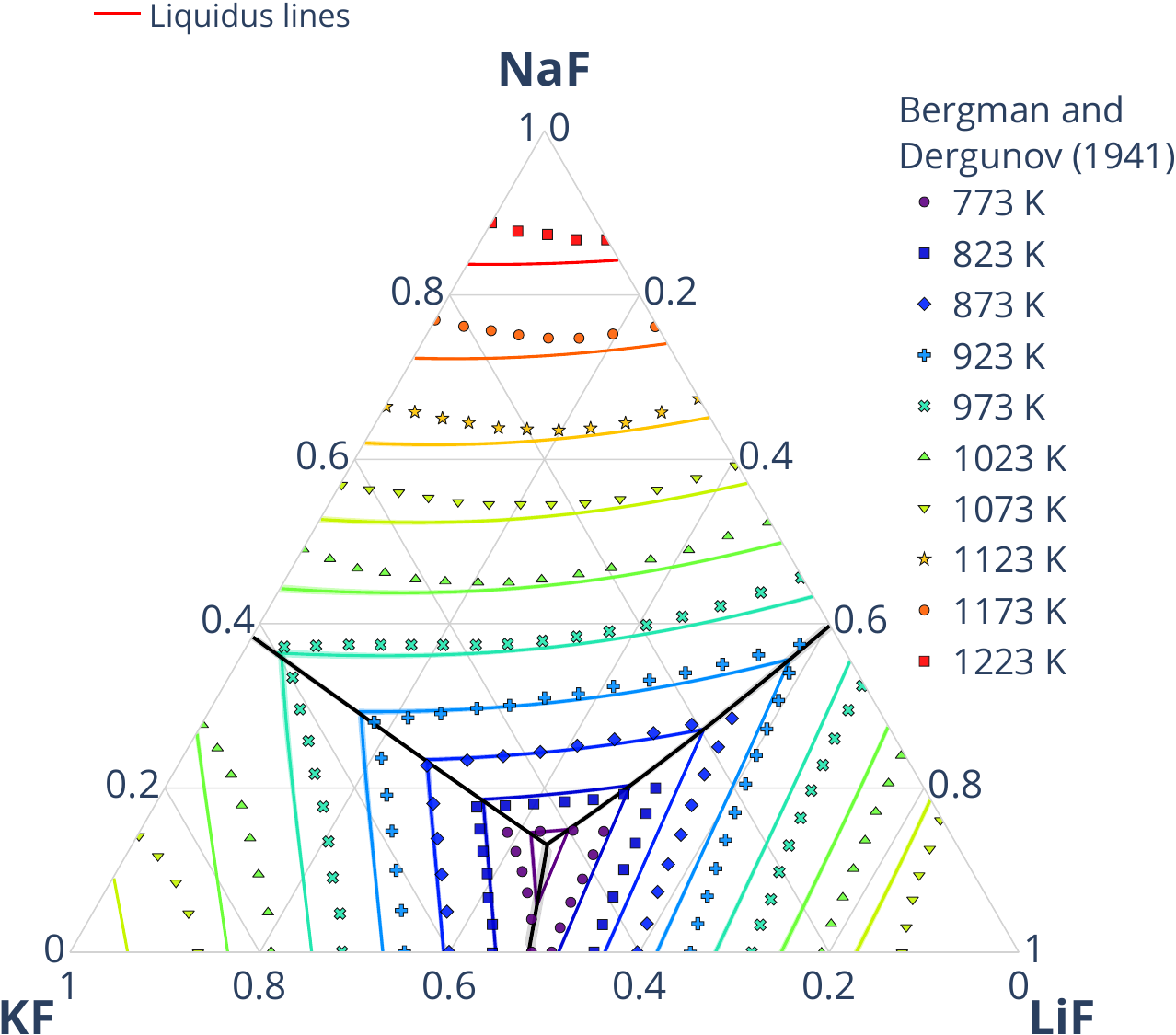}	
    \caption{
    Liquidus curves of the LiF--NaF--KF system over $T=773$--1223 K.
    Experimental data from Bergman and Dergunov \cite{Bergman1941} are shown as colored markers, with identical colors corresponding to identical temperatures.
    Phase boundaries are shown with 2$\sigma$ confidence intervals.
    The black curves mark the cotectic branches, where the liquid coexists with two solid solutions.
    The reconstruction also identifies a four-phase invariant point below the plotted temperature range, at $T=(754 \pm 1)$ K, $c_\mathrm{NaF}=0.132\pm0.002$, and $c_\mathrm{KF}=0.431\pm0.002$.
    }
	\label{fig:lifnafkf_liq}
\end{figure*}

Figure~\ref{fig:lifnafkf_liq} presents the liquidus projection. The black
curves trace the liquid compositions in equilibrium with two solid
solutions, defining the cotectic branches of the liquidus surface. The
calculated liquidus contours follow the available experimental data of
Bergman and Dergunov \cite{Bergman1941}. The reconstruction also identifies
the ternary eutectic as a four-phase invariant, where the liquid coexists
with all three solid solutions. The calculated eutectic composition is
close to the CALPHAD assessment of Schorne-Pinto et al.
\cite{SchornePinto2024FLiNaK}, while its temperature of 754~K is
approximately 21~K higher (Table~\ref{tab:flinak_eutectic}).

\begin{table}[h]
\centering
\small
\setlength{\tabcolsep}{4pt}
\caption{Calculated ternary eutectic compared with the CALPHAD assessment
of FLiNaK by Schorne-Pinto et al.~\protect\cite{SchornePinto2024FLiNaK}.}
\label{tab:flinak_eutectic}
\begin{tabular}{lrrr}
\toprule
Quantity & This work & CALPHAD & Difference \\
\midrule
$T_\mathrm{eut}$, K & $754\pm1$ & 732.9 & $+21.1$ \\
$x_\mathrm{LiF}$, mol\% & 43.7 & 46.5 & $-2.8$ \\
$x_\mathrm{NaF}$, mol\% & $13.2\pm0.2$ & 11.5 & $+1.7$ \\
$x_\mathrm{KF}$, mol\% & $43.1\pm0.2$ & 42.0 & $+1.1$ \\
\bottomrule
\end{tabular}
\end{table}

Together, these results demonstrate the extension of the ternary
methodology to fluoride mixtures with contrasting solid-solution
behavior, resolving single-, two-, and three-phase regions and the
four-phase eutectic invariant across the full composition range. The
complete ternary phase-diagram reconstruction required approximately
$10^5$ CPU hours in total, including all independent MD trajectories
and MTP training.

\subsection{Liquid-state property maps}

Building on our previous fixed-composition study of FLiNaK
\cite{Props_Rybin2024}, we construct continuous maps of density, viscosity,
and ionic conductivity for NaF--KF and LiF--NaF--KF over temperature and
composition. The maps are evaluated within the stable single-phase liquid
regions determined from the reconstructed phase diagrams.

\subsubsection{Binary NaF--KF system}

NaF--KF provides an independent binary reference for the ternary system.
The maps establish the temperature and composition trends in the absence
of LiF, while the density predictions are compared with the NaF--KF limit
of the ternary model in Section~\ref{sec:binary_limit}.

\begin{figure*}[!t]
	\centering
	\begin{minipage}[h]{0.5\linewidth}
		\center{\includegraphics[clip, width=1\linewidth]{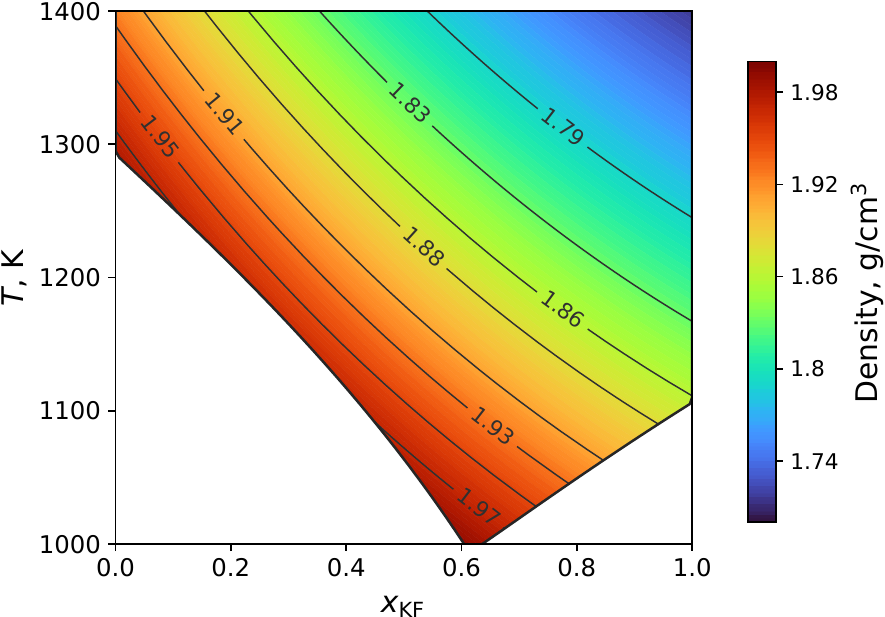}} \\ (a)
	\end{minipage}
 	\begin{minipage}[h]{0.48\linewidth}
		\center{\includegraphics[clip, width=1\linewidth]{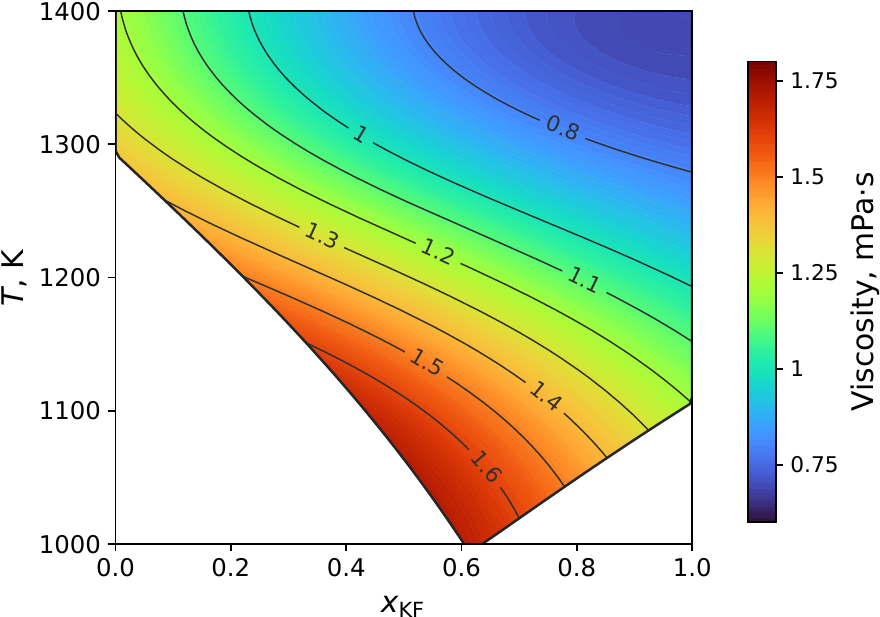}} \\ (b) 
	\end{minipage}
    \caption{Density (a) and dynamic viscosity (b) of liquid NaF--KF as
    functions of temperature and KF mole fraction, predicted by the GP models.
    The maps are restricted to the stable single-phase liquid region determined
    from the reconstructed phase diagram. The relative $2\sigma$ statistical
    uncertainty remains below 1\% for density and below 17\% for viscosity.
    The corresponding uncertainty maps are provided in Supplementary
    Fig.~\ref{SI-fig:binary_uncertainty}.}
	\label{fig:binary_density_viscosity}
\end{figure*}

Figure~\ref{fig:binary_density_viscosity} presents the density and dynamic
viscosity of liquid NaF--KF. Both properties decrease with increasing
temperature. Density also decreases with increasing KF content
[Fig.~\ref{fig:binary_density_viscosity}(a)], while viscosity generally
follows the same composition trend
[Fig.~\ref{fig:binary_density_viscosity}(b)]. The lowest density and
viscosity are therefore found toward the KF-rich, high-temperature part
of the liquid region.

\begin{figure*}[!t]
	\centering
	\begin{minipage}[h]{0.5\linewidth}
		\center{\includegraphics[clip, width=1\linewidth]{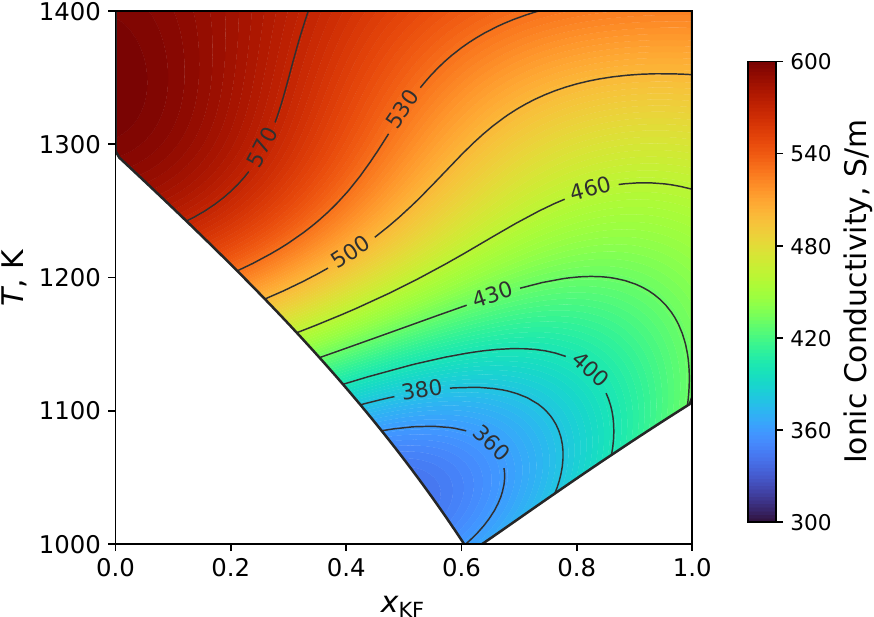}} \\ (a)
	\end{minipage}
 	\begin{minipage}[h]{0.48\linewidth}
		\center{\includegraphics[clip, width=1\linewidth]{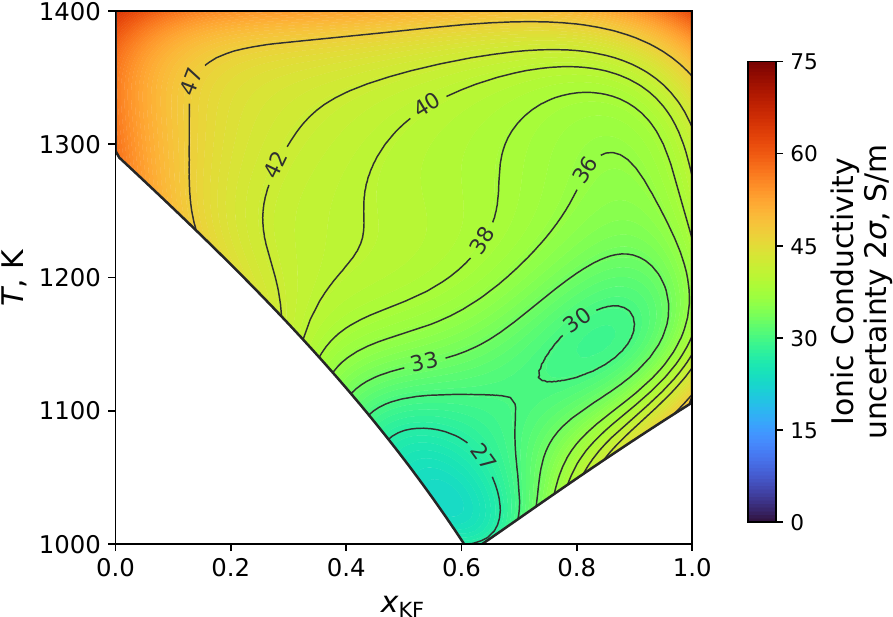}} \\ (b) 
	\end{minipage}
    \caption{Ionic conductivity of liquid NaF--KF as a function of temperature
    and KF mole fraction. (a) GP mean prediction and (b) GP statistical uncertainty,
    expressed as $2\sigma$ in S/m. Both maps are restricted to the stable
    single-phase liquid region. The relative $2\sigma$ uncertainty remains
    below 12\% throughout this region.}

	\label{fig:nafkf_conductivity}
\end{figure*}

Ionic conductivity generally increases with temperature and decreases with
increasing KF content [Fig.~\ref{fig:nafkf_conductivity}(a)]. The
corresponding GP statistical uncertainty is shown in
Fig.~\ref{fig:nafkf_conductivity}(b). Higher temperatures thus generally
favor both lower viscosity and higher conductivity, while increasing the
KF fraction can improve fluidity at the expense of conductivity. The
reconstructed liquidus boundaries delimit the temperature--composition
region in which these trends describe a stable single-phase liquid.

\subsubsection{Ternary LiF--NaF--KF system}

\begin{figure*}[!t]
    \centering
    \begin{minipage}{0.49\linewidth}
    \centering
    \includegraphics[width=\linewidth]{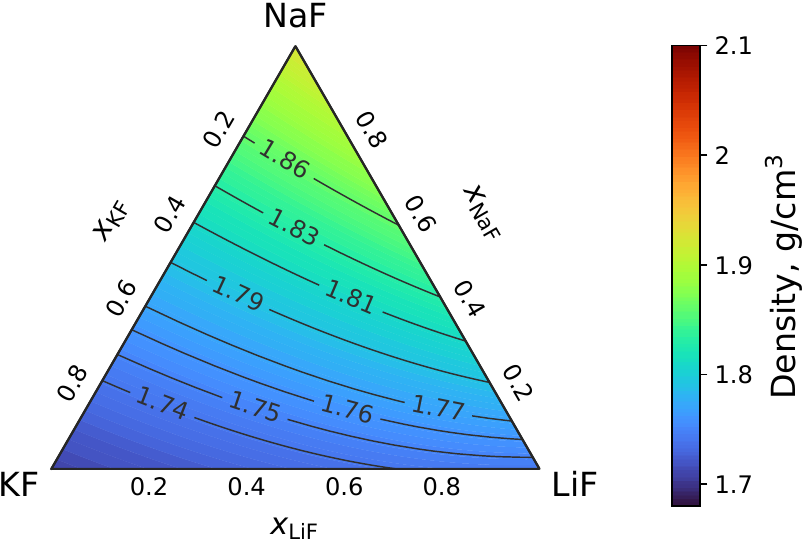}\\(a)
    \end{minipage}\hfill
    \begin{minipage}{0.49\linewidth}
    \centering
    \includegraphics[width=\linewidth]{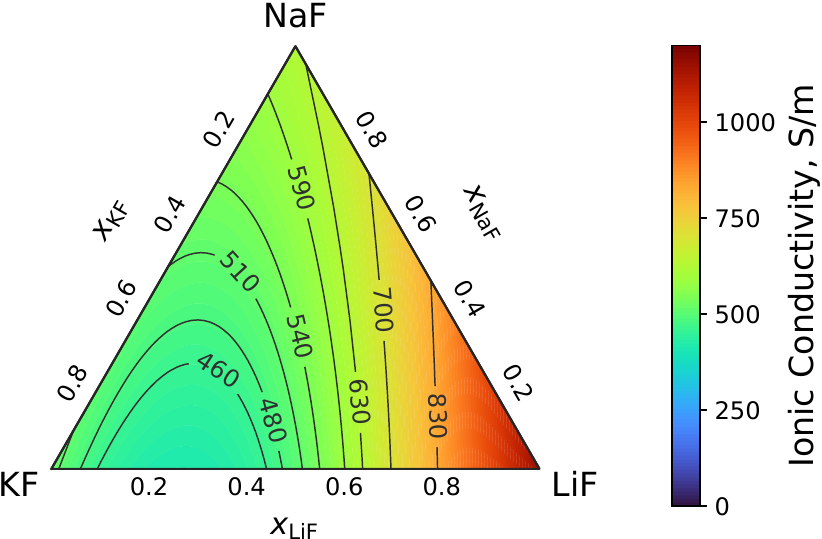}\\(b)
    \end{minipage}
    \caption{Density (a) and ionic conductivity (b) of liquid LiF--NaF--KF
    at 1400~K, predicted by the GP models. The entire ternary composition
    range is liquid at this temperature. The relative $2\sigma$ statistical
    uncertainty remains below 1\% for density and below 15\% for ionic
    conductivity. The corresponding uncertainty maps are provided in
    Supplementary Fig.~\ref{SI-fig:ternary_uncertainty}.}
	\label{fig:lifnafkf_density_IC_1400}
\end{figure*}

At 1400~K, the entire LiF--NaF--KF composition range is liquid, allowing
the composition dependence of density and ionic conductivity to be
compared across the full ternary diagram
(Fig.~\ref{fig:lifnafkf_density_IC_1400}). Density increases when KF is
replaced by NaF and, to a lesser extent, by LiF. Ionic conductivity
generally increases with LiF content and shows a weaker increase when
NaF replaces KF. A local minimum occurs along the LiF--KF edge at
approximately 25--30~mol\% LiF.

\begin{figure*}[!t]
    \centering
    \includegraphics[width=\textwidth]{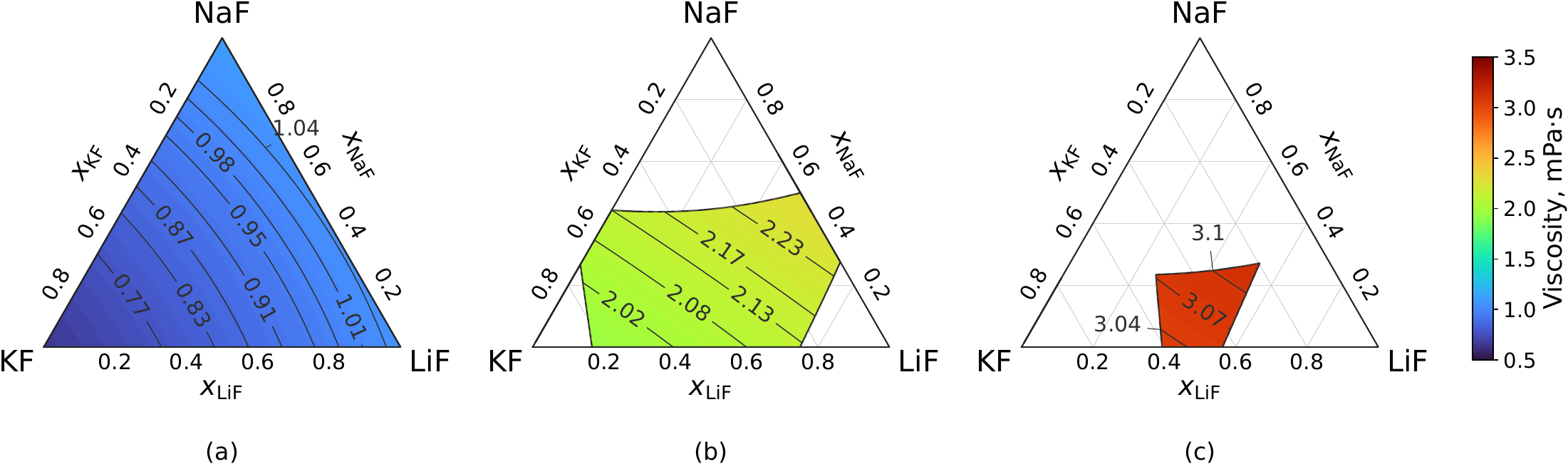}
    \caption{Dynamic viscosity of liquid LiF--NaF--KF at (a) 1400~K,
    (b) 1023~K, and (c) 873~K, predicted by the GP model. All panels share
    the same color scale, and colors are shown only within the stable
    single-phase liquid region. The $2\sigma$ uncertainty map at 1400~K
    is provided in Supplementary Fig.~\ref{SI-fig:viscosity_uncertainty_1400};
    lower-temperature uncertainty maps are given in Supplementary
    Section~\ref{SI-sec:missing_maps}.}
    \label{fig:lifnafkf_visc_1400}
\end{figure*}

Figure~\ref{fig:lifnafkf_visc_1400} compares viscosity at 1400, 1023, and
873~K using a common color scale. Replacing KF with NaF or LiF generally
increases viscosity, with a stronger effect for NaF. Cooling increases
viscosity and contracts the stable liquid region, excluding much of the
KF-rich composition range that offers low viscosity at high temperature.
The accessible viscosity range is therefore controlled by both the
composition dependence of the property and the limits of liquid stability.

Additional density and ionic-conductivity maps at 1023 and 873~K are
provided in Supplementary Section~\ref{SI-sec:lowt_maps}. Together, the
maps identify different composition directions for lowering viscosity
and increasing conductivity, while the phase boundaries determine which
compositions remain accessible as liquids on cooling.

The binary and ternary property maps required approximately
$8\times10^3$ CPU hours of MD simulations in total, about
$4\times10^3$ CPU hours for each system. Consistency at the binary limit
and comparison with experimental measurements are examined in
Sections~\ref{sec:binary_limit} and~\ref{sec:experimental_validation}, respectively.

\clearpage
\twocolumn[{\begin{minipage}[t]{0.48\textwidth}
\vspace{0pt}
\subsection{Consistency at the binary limit}
\label{sec:binary_limit}

Figure~\ref{fig:nafkf_ternary} compares the direct NaF--KF reconstruction
with the NaF--KF edge of the ternary LiF--NaF--KF model. The two
calculations use independent MD datasets and separately trained MTPs.
We compare the liquidus boundaries and liquid-density fields to assess
consistency between the binary and ternary descriptions.

For systems containing \mbox{512 atoms}, the liquidus branches \mbox{differ} by
less than 9~K, with the largest difference near the NaF melting point.
The liquid densities predicted by the two models agree within
approximately 1\% over the NaF--KF composition range.

Agreement in both the NaF--KF liquidus and liquid density
provides a consistency check of the independently trained MTPs and
the reconstruction at the binary limit.
\end{minipage}\hfill
\begin{minipage}[t]{0.49\textwidth}
\vspace{0pt}
\centering
	\includegraphics[clip, width=\linewidth]{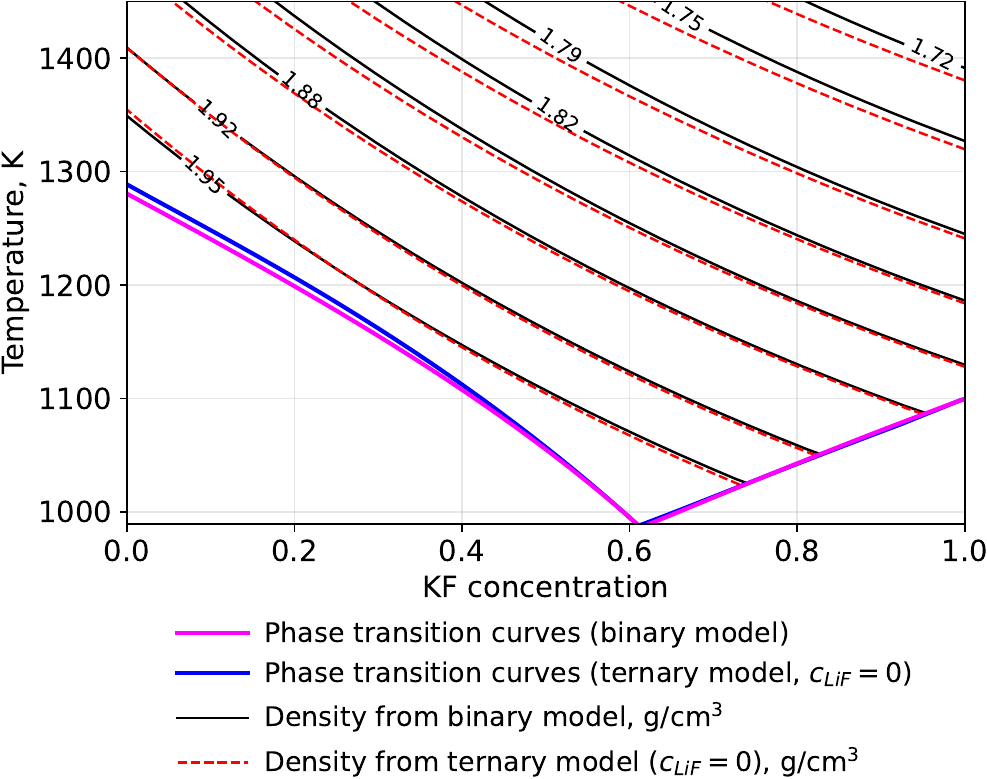}
    \captionof{figure}{Comparison between the direct NaF--KF reconstruction and the $c_{\mathrm{LiF}}=0$ edge of the ternary LiF--NaF--KF reconstruction. Both are evaluated for systems containing \mbox{512 atoms}. The two models are based on independent MD datasets and different MTPs trained on separate training sets. The largest difference between the plotted liquidus branches is less than 9~K near the NaF melting point, while the liquid densities predicted by the two models agree to within approximately 1\% over the NaF--KF composition range.}
	\label{fig:nafkf_ternary}
\end{minipage}
\vspace{10pt}
}]

\subsection{Comparison of liquid-state properties with experiment}
\label{sec:experimental_validation}

\begin{table*}[!b]
\centering
\small
\setlength{\tabcolsep}{3pt}
\caption{Summary of liquid-property validation.
Mean $\delta$ is the mean signed relative deviation from experiment
(positive for overestimation), and AARD is the average absolute
relative deviation. Mean GP $2\sigma$ is the mean relative GP
half-width; inter-study $2s$ measures the relative spread between
independent experimental works. All values are in percent.
Ranges span the minimum and maximum system-level values within
each composition category.
Inter-study ranges include only systems with sufficient experimental
overlap; dashes indicate unavailable estimates.
The full system-resolved comparison, including maximum pointwise
deviations, is given in Supplementary
Table~\ref{SI-tab:experimental_validation_full}.}
\label{tab:experimental_validation}
\begin{tabular*}{\textwidth}{@{\extracolsep{\fill}}llrrrr@{}}
\toprule
Property & Composition category & \shortstack{Mean $\delta$,\\\%}
& \shortstack{AARD,\\\%} & \shortstack{Mean GP\\$2\sigma$, \%}
& \shortstack{Inter-study\\$2s$, \%} \\
\midrule
Density & Pure salts & $-2.7\ \text{to}\ +4.3$ & 2.8--4.3 & 0.09--0.14 & 1.2--3.4 \\
 & Binary mixtures & $+0.69\ \text{to}\ +3.7$ & 2.3--3.7 & 0.07--0.14 & 2.7--5.4 \\
 & FLiNaK & $-1.3$ & 1.4 & 0.13 & 1.9 \\
 & Other ternary & $+2.9$ & 2.9 & 0.06 & -- \\
\midrule
Viscosity & Pure salts & $-10\ \text{to}\ -5.5$ & 5.5--10 & 12--15 & 3.2--4.5 \\
 & Binary mixtures & $-7.1\ \text{to}\ -0.18$ & 4.6--15 & 7--9.7 & 38 \\
 & FLiNaK & $-8.8$ & 22 & 8.5 & 42 \\
\midrule
Ionic conductivity & Pure salts & $+13\ \text{to}\ +19$ & 13--19 & 8.3--9.4 & 7.7--17 \\
 & Binary mixtures & $-2\ \text{to}\ +21$ & 15--21 & 5--14 & 36--44 \\
 & FLiNaK & $+36$ & 36 & 21 & 55 \\
 & Other ternary & $+3.9$ & 5.1 & 7.2 & -- \\
\bottomrule
\end{tabular*}

\end{table*}

\begin{figure*}[!t]
    \centering
    \includegraphics[width=\textwidth]{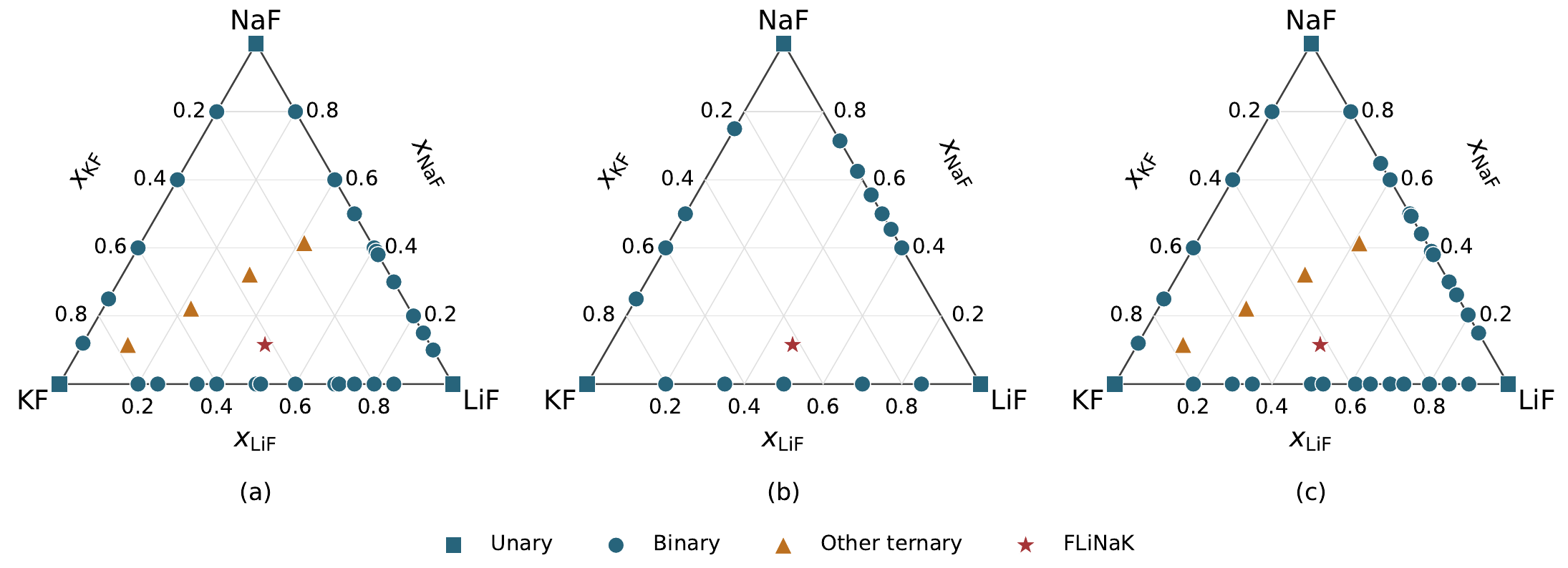}
    \caption{Experimental composition coverage used to validate
    the calculated liquid-state properties of LiF--NaF--KF:
    (a) density, (b) dynamic viscosity, and (c) ionic conductivity.
    Markers indicate retained experimental compositions.}
    \label{fig:experimental_coverage}
\end{figure*}

We compare the predicted density, dynamic viscosity, and
ionic conductivity with available experimental data. The experimental
datasets are used exclusively for validation and do not enter the
training or correction of the MD-based GPR \mbox{models}.
Figure~\ref{fig:experimental_coverage} shows the compositions
for which experimental data are available, while
Table~\ref{tab:experimental_validation} summarizes the comparison
for $T\leq1500$~K. The validation protocol, experimental sources,
and source-resolved comparisons are provided in Supplementary
Sections~\ref{SI-sec:validation_protocol}--\ref{SI-sec:conductivity}.

Four quantities are reported in Table~\ref{tab:experimental_validation}.
The mean signed relative deviation, $\mathrm{Mean}\,\delta$,
characterizes systematic bias, with positive values indicating
overestimation by the calculation. The Average Absolute Relative Deviation (AARD) measures the typical
magnitude of the calculation--experiment deviation.
Mean GP $2\sigma$ characterizes the relative statistical uncertainty
of the GPR prediction. To assess these deviations in the context
of experimental variability, we also report the inter-study spread,
quantified as twice the sample standard deviation, $2s$, of
independent measurements at matched temperatures and compositions.
The full system-resolved metrics, including the largest pointwise
discrepancies, are reported in Supplementary
Table~\ref{SI-tab:experimental_validation_full}.

The calculated densities agree most closely with the experimental data,
with AARDs of 1.4--4.3\% across the examined salt systems. The lowest AARD is obtained for FLiNaK, whereas larger deviations
are found for the pure salts. Mean signed deviations change sign between systems, indicating no
common direction of error across the examined compositions. The GP statistical
uncertainty is substantially smaller than the AARDs. Where independent experimental
studies overlap in temperature and composition, the calculation--experiment
differences are often comparable to the inter-study spread.

The calculated viscosities are generally lower than the experimental values. The AARDs are lower for the pure salts and binary mixtures than for FLiNaK, for which the AARD is about 22\%. GP
statistical uncertainties are also larger than for density, indicating lower
statistical precision of the viscosity maps. For the pure salts, the deviations from
experiment exceed the inter-study spread. The FLiNaK measurements have a much larger
inter-study spread, which should be considered alongside the larger
calculation--experiment discrepancy.

Mean signed deviations for ionic conductivity are predominantly positive, indicating
a tendency to overestimate the experimental values. The largest AARD, about 36\%,
occurs for FLiNaK, while the other measured ternary compositions have an AARD
of about 5\%. The AARDs for the pure salts and binary mixtures lie between these values. Conductivity
predictions also have broader relative GP uncertainty bands than the density
predictions. Independent experimental studies report widely varying conductivities
for FLiNaK, so the large prediction discrepancy is accompanied by substantial
variability in the measurements.

\clearpage
\twocolumn[{\begin{minipage}{\textwidth}
\subsection{Phase--property maps for molten salt design}
\label{sec:cotectic_selection}
\centering
\includegraphics[width=\textwidth]{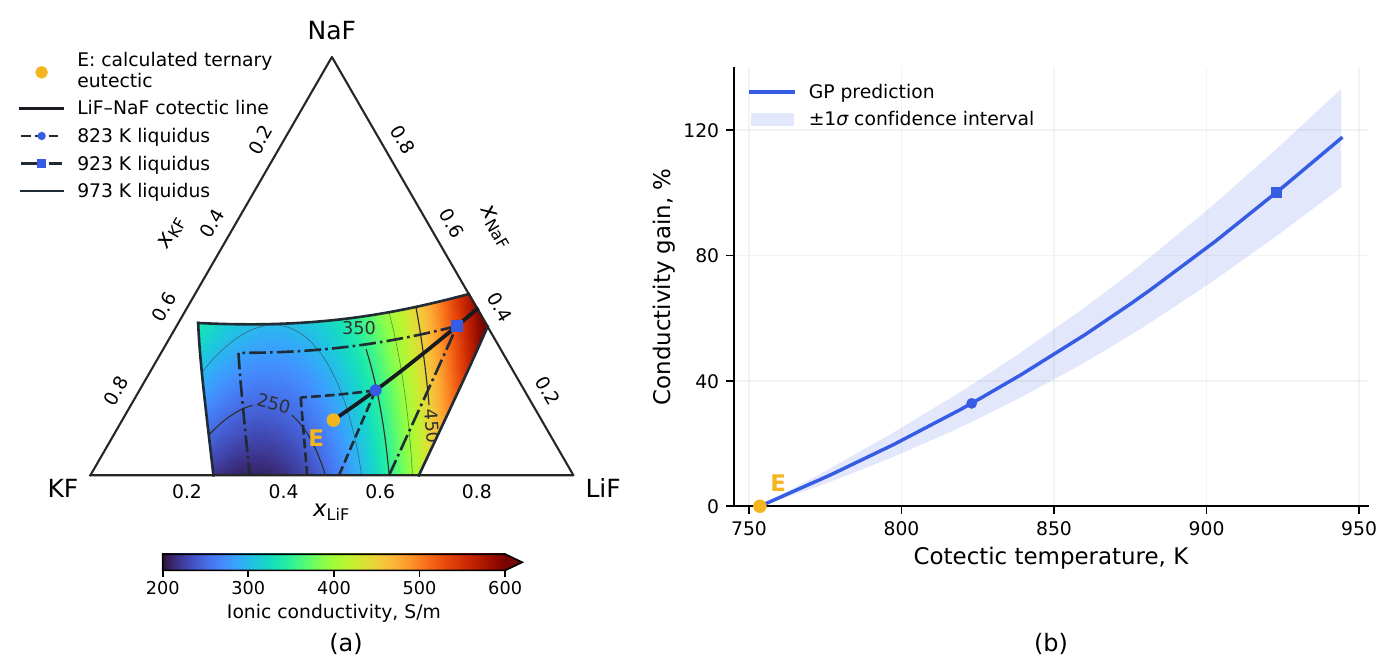}
\captionof{figure}{Ionic conductivity and cotectic temperature along the
LiF--NaF cotectic line. (a) Map of the ionic conductivity across the liquid
composition region at 973~K. The thick black line traces the cotectic,
a low-temperature valley in the liquidus surface. The liquidus contours
enclose fully liquid compositions at the indicated temperatures:
823~K (dashed), 923~K (dash-dotted), and 973~K (thin solid).
For this map, the conductivity maxima within the 823 and 923~K
liquidus limits lie at the upper-right tips of these regions on the
cotectic (blue circle: 823~K; blue square: 923~K).
E denotes the calculated ternary eutectic, approximately
43.7/13.2/43.1 mol.\% LiF/NaF/KF. (b) Percentage conductivity gain
relative to E along the cotectic, comparing both compositions at the
cotectic temperature of the selected composition. The gain rises to
about 33\% at 823~K and 100\% at 923~K, showing how accepting a higher
minimum temperature for liquid operation enables a more conductive
composition. The band shows pointwise $\pm1\sigma$ from the joint GP
posterior at fixed phase-boundary compositions and temperatures.}
\label{fig:cotectic_selection}
\end{minipage}
\vspace{10pt}
}]

In molten-salt electrolysis, higher ionic conductivity reduces ohmic losses, while a low liquidus temperature permits liquid operation at lower temperatures. The phase diagram and property maps together identify a path for
increasing ionic conductivity while retaining low melting temperatures.
Figure~\ref{fig:cotectic_selection}(a) shows the conductivity map at
973~K with the LiF--NaF cotectic line. This line follows a
low-temperature valley in the liquidus surface.
For each composition on this line, the cotectic temperature is its
liquidus temperature: the lower equilibrium temperature limit for
using that composition as a fully liquid electrolyte. Operating above
this temperature provides a margin against crystallization.

Starting from the calculated ternary eutectic E, the cotectic extends
toward the LiF--NaF edge as the KF content decreases. Conductivity
increases along this direction, accompanied by a rise in cotectic
temperature. At all four examined temperatures (773, 823, 873, and
923~K), the maximum predicted conductivity within the liquid region
occurs where the corresponding liquidus contour intersects the
LiF--NaF cotectic. Following this low-temperature valley therefore helps balance
the conductivity gain against the increase in the minimum temperature
for liquid operation.

\newpage
Figure~\ref{fig:cotectic_selection}(b) expresses the gain in the ionic conductivity
as the percentage increase relative to the calculated ternary
eutectic composition (marked ``E'' in Fig.~\ref{fig:cotectic_selection}).
Each point compares a
cotectic composition with the eutectic composition at the same temperature, equal to the
cotectic temperature of the selected composition. Moving along the
curve therefore changes both composition and temperature. The
calculated ternary eutectic has a liquidus temperature of approximately
754~K. At 823~K, the selected cotectic composition has about 33\% higher
predicted conductivity and 0.6\% higher viscosity than the eutectic
composition, when both compositions are evaluated at 823~K. At 923~K,
the corresponding increases are about 100\% and 4\%, respectively.

The cotectic thus defines a path from the eutectic to more conductive
salt mixtures. It allows the acceptable minimum operating temperature
to be translated into a composition choice, with a large conductivity
gain and only a small viscosity increase in the illustrated cases.

\clearpage
\section{Discussion}

\subsection{Bayesian reconstruction of ternary molten-salt phase \texorpdfstring{\mbox{equilibria}}{equilibria}}

Describing ionic mixtures in terms of stoichiometric salt components allows
the Bayesian framework developed for metallic systems to be applied to
molten salts. For NaF--KF, we use the formulation of Miryashkin et
al.~\cite{miryashkin2023bayesian} to reconstruct phase-specific Gibbs free
energies from atomistic thermodynamic data and propagate statistical
uncertainty to phase boundaries.

The ternary formulation of Yarysheva et al.~\cite{Yarysheva2026inauhg} was
previously demonstrated for a metallic system over a restricted composition
range and with three-phase coexistence. Here, the reconstructed free
energies of the liquid and three rock-salt solid solutions span the full
LiF--NaF--KF composition range, describing the liquidus surface,
lower-temperature coexistence among the solids, and the four-phase
eutectic. The broad NaF-rich field, contrasting widths of the KF-rich and
LiF-rich fields, and limited LiF--KF mutual solubility are captured within
this common thermodynamic description (Figs.~\ref{fig:lifnafkf}
and~\ref{fig:lifnafkf_liq}).

The reconstruction supplies continuous free-energy surfaces without
prescribing a fixed analytical expression for the total Gibbs free energy.
These surfaces and the resulting coexistence data can provide input for
CALPHAD assessments in regions with sparse experimental coverage. They
also establish the liquid stability limits needed for composition
selection from property maps.

\subsection{Materials design using phase--property maps}

The phase diagram converts a liquidus-temperature limit into an admissible
composition region, within which the property maps identify candidate
mixtures. In LiF--NaF--KF, increasing conductivity along the LiF--NaF
cotectic is accompanied by an increasing liquidus temperature. At the four
temperatures examined from 773 to 923~K, the highest predicted conductivity
in the liquid region lies on this cotectic, a valley in the liquidus surface
(Fig.~\ref{fig:cotectic_selection}). Raising the liquidus-temperature limit
therefore moves the selected composition along this valley toward more
conductive mixtures.

Comparing each selected composition with the calculated ternary eutectic
at the same temperature isolates the predicted benefit of changing
composition. The small predicted viscosity increases in the illustrated
cases show that the conductivity gain can be achieved with little
viscosity penalty. This balance is relevant to fluoride electrolyte bases
used for titanium deposition and chromium
recovery~\cite{ElectrochemS03,ElectrochemS08}. For a fixed electrolyte
geometry and current, higher conductivity reduces resistance, the ohmic
voltage drop, and the associated electrical power loss.

The GP property models provide continuous functions of composition and
temperature with gradients that can be evaluated analytically. This
representation supports gradient-based optimization: a target property can
be maximized or minimized while phase-stability constraints and bounds on
other properties define the admissible region. Both property values and
their gradients can be evaluated without new MD simulations, allowing the
maps to support repeated optimization under different design objectives.

The same selection principle can be applied to other salt mixtures and
alloys using suitable atomistic calculations and interpolation models for
the target properties. Composition and operating temperature become joint
design variables, with phase stability constraining which property
combinations can be realized.

\subsection{Validation and predictive reliability}

The independently generated MD datasets and separately trained binary and
ternary potentials give consistent liquidus boundaries and liquid density
at the NaF--KF limit. This comparison checks consistency of both the
atomistic description and the reconstruction methodology. Comparison with
experimental phase boundaries assesses the physical accuracy of the
predicted equilibria. Together, these checks support using the ternary
phase diagram to define the composition region available for liquid
operation.

The maps predict density and transport properties without fitting to
experiment. Agreement is strongest for density and is also good for
viscosity in most mixtures. The predicted conductivity generally exceeds the experimental values, although agreement is good for the measured ternary mixtures other than FLiNaK. For several mixtures, transport-property deviations are
comparable to the spread between independent experimental studies.

The GP intervals quantify statistical uncertainty within the chosen
atomistic description. They do not include systematic errors in the DFT
calculations or the interatomic potentials. Additional sampling can reduce
statistical uncertainty. Testing alternative exchange--correlation
functionals and retraining the MTPs can assess whether changes to the
underlying atomistic description improve agreement with experiment. The
computational cost discussed below leaves scope for both more extensive
sampling and more accurate reference calculations when greater precision
or accuracy is required.

Experimental data cover only part of the composition--temperature space.
The continuous maps can guide measurements toward compositions that
combine promising properties with predicted liquid stability. This can
focus the experimental search and reduce the number of measurements needed
to identify suitable mixtures.

\subsection{Computational efficiency and implications for screening}

The complete NaF--KF and LiF--NaF--KF phase-diagram reconstructions required
approximately 20,000 and 100,000 CPU hours, respectively, including MTP
training and all independent thermodynamic MD trajectories. Training
accounted for approximately 1000 and 5000 CPU hours, respectively, so MD
sampling dominated the cost. With the potentials available, the density,
viscosity, and ionic-conductivity maps added approximately 8000 CPU hours of
MD in total for the two systems. This modest additional investment links
the phase descriptions to three liquid properties.

The phase-reconstruction costs are comparable to those of earlier
applications: approximately 23,000 and 131,500 CPU hours for Ge--Si and
K--Na, respectively~\cite{miryashkin2023bayesian}, and 28,000 and 90,000 CPU
hours for In--Au and In--Au--Hg,
respectively~\cite{Yarysheva2026inauhg}. Full ternary composition coverage
and four-phase coexistence in ionic salts are therefore accessible at a
computational cost on the scale of the earlier applications.

The reported costs include extensive sampling for method development and
validation, using long trajectories and dense coverage of temperature and
composition to examine errors and convergence. Fewer state points or
shorter trajectories may suffice in applications where the posterior
uncertainty indicates adequate statistical precision. A reduction in
phase-diagram cost by roughly a factor of 2--4 appears plausible for less
validation-intensive applications, but remains a prospective estimate
whose realization depends on the system and required precision.

This low computational cost supports screening across candidate salt or
alloy systems and within the composition--temperature space of each system.
Once the maps are constructed, selection criteria can be varied and
candidate compositions compared without a new MD calculation for each
comparison. The initial investment can therefore support repeated
selection under different property requirements and liquidus-temperature
limits.

\section{Conclusions}

We have combined Bayesian free-energy reconstruction and prediction of temperature-dependent physical properties into phase--property maps for targeted materials design. Using DFT-trained moment tensor potentials, the
approach covers the full LiF--NaF--KF composition range, resolving strongly
asymmetric rock-salt solid solutions and equilibria involving up to four
phases, with statistical uncertainty estimates.

The reconstructed liquidus boundaries agree with the available experimental
data. The agreement between independently constructed binary and ternary models
at the NaF--KF limit supports the consistency of both the atomistic
description and the reconstruction methodology. Without fitting to
experiment, the maps reproduce density within a few percent on average and
viscosity well for most mixtures. The predicted ionic conductivity is generally higher than the experimental
values but agrees well with measurements for ternary mixtures
other than FLiNaK.
For several mixtures, transport-property deviations are comparable to the
spread between independent experimental studies. 

For the liquidus limits considered, the highest predicted ionic
conductivity within the liquid region occurs on the LiF--NaF cotectic. Following this low-temperature valley in the liquidus surface allows
more conductive compositions to be selected as the liquidus-temperature
limit is raised. For a liquidus-temperature limit of 823~K, the selected composition is predicted to have approximately 33\%
higher conductivity and only 0.6\% higher viscosity than the calculated ternary eutectic composition,
with both compositions evaluated at 823~K. This illustrates how composition selection can balance ionic conductivity, viscosity, and the minimum temperature required to keep the salts in molten form.

The ternary phase reconstruction required approximately 100,000 CPU hours, with liquid-property calculations adding a comparatively small cost. The low cost of constructing phase--property maps makes it practical to compare candidate salt or alloy systems and select compositions that meet the required property and phase-stability constraints. Once constructed, the continuous property models and their analytical gradients support repeated composition optimization under different property requirements and liquidus-temperature limits without additional MD simulations.

\section*{CRediT authorship contribution statement}

\begin{itemize}
    \item \textbf{Danil Bortok}: Formal analysis, Investigation, Methodology, Software, Validation, Writing -- original draft.
    \item \textbf{Irina Yarysheva}: Methodology, Software, Writing -- review \& editing.
    \item \textbf{Timofei Miryashkin}: Conceptualization, Methodology, Software, Supervision.
    \item \textbf{Mikhail Polovinkin}: Formal analysis, Investigation, Writing -- review \& editing.
    \item \textbf{Nikita Rybin}: Writing -- review \& editing.
    \item \textbf{Alexander Shapeev}: Conceptualization, Funding acquisition, Methodology, Resources, Software, Supervision.
\end{itemize}

\section*{Data availability}
The interatomic potentials, their training datasets, thermodynamic and liquid-property simulation data, and compiled experimental reference tables are deposited at \url{https://gitlab.com/bortokdanil/lif-naf-kf}.

\section*{Declaration of generative AI and AI-assisted technologies in the writing process}

During the preparation of this work the authors used ChatGPT in order to fix grammatical errors and improve readability of the manuscript. After using this tool/service, the authors reviewed and edited the content as needed and take full responsibility for the content of the publication.

\section*{Acknowledgments}
This work was supported by the Russian Science Foundation (grant number \href{https://rscf.ru/project/o1lAYssxxx_Xaigbp3FDvKlk1cSGmznLBI5PElh5hsVLpAIq5NfP3hboJl4_fzGYsH3UD3-JSQE~/}{23-13-00332-P}).

The authors thank \mbox{Olga Klimanova} for assistance with the melting-point calculations.

\clearpage
\onecolumn
\newgeometry{margin=2cm,twocolumn=false}
\onecolumn
\begingroup
\let\UrlBreaks\ArxivSIUrlBreaks
\let\UrlSpecials\ArxivSIUrlSpecials
\Urlmuskip=\ArxivSIUrlMuskip
\makeatletter
\renewcommand\normalsize{\@setfontsize\normalsize{10.95pt}{13.6pt}}
\renewcommand\small{\@setfontsize\small{10pt}{12pt}}
\renewcommand\footnotesize{\@setfontsize\footnotesize{9pt}{11pt}}
\let\SIoriginaladdcontentsline\addcontentsline
\renewcommand\addcontentsline[3]{\ifstrequal{#1}{toc}{\SIoriginaladdcontentsline{sitoc}{#2}{#3}}{\SIoriginaladdcontentsline{#1}{#2}{#3}}}
\renewcommand\tableofcontents{\section*{\contentsname}\@starttoc{sitoc}}
\makeatother
\fontfamily{lmr}\normalsize
\setcounter{section}{0}
\setcounter{subsection}{0}
\setcounter{figure}{0}
\setcounter{table}{0}
\setcounter{equation}{0}
\setcounter{page}{1}
\renewcommand{\thepage}{S\arabic{page}}
\renewcommand{\thesection}{S\arabic{section}}
\renewcommand{\thefigure}{S\arabic{figure}}
\renewcommand{\thetable}{S\arabic{table}}
\renewcommand{\theHsection}{SI.\arabic{section}}
\renewcommand{\theHsubsection}{SI.\arabic{section}.\arabic{subsection}}
\renewcommand{\theHfigure}{SI.\arabic{figure}}
\renewcommand{\theHtable}{SI.\arabic{table}}
\renewcommand{\theHequation}{SI.\arabic{equation}}
\setlength{\parindent}{0pt}
\setlength{\parskip}{5pt}
\captionsetup{font=small}

\begin{center}
{\Large\bfseries Supplementary Information}\\[1em]
{\large Bayesian phase--property maps for molten salt design: Application to LiF--NaF--KF}\\[1em]
Danil Bortok, Irina Yarysheva, Timofei Miryashkin, Mikhail Polovinkin, Nikita Rybin, Alexander Shapeev
\end{center}

This supplement documents the thermodynamic and liquid-property datasets, Gaussian-process reconstruction and uncertainty propagation, finite-size and Green--Kubo cutoff convergence, additional liquid-property maps, and source-resolved experimental validation.
\tableofcontents
\clearpage

\section{Simulation datasets and reproducibility}
\label{SI-sec:datasets}
\subsection{Thermodynamic sampling}
Salt compositions are molar fractions in LiF/NaF/KF order, with $x_{\mathrm{LiF}}+x_{\mathrm{NaF}}+x_{\mathrm{KF}}=1$. The atom count includes both cations and fluorine; a 1000-atom cell contains 500 salt formula units. Binary and ternary simulations use independently trained MTPs.

Thermodynamic averages use eight independent trajectories per state point and a 1~fs time step. Equilibration and production stages are 20/20~ps for NaF--KF and 100/100~ps for LiF--NaF--KF. The sampled states, melting-point constraints, and phonon reference data are shown in Figs.~\ref{SI-fig:nafkf_points} and~\ref{SI-fig:lifnafkf_points}. Binary calculations use different cell sizes for extrapolation to the thermodynamic limit; ternary free-energy calculations use 512 atoms.

\begin{figure}[htbp]
	\centering 
	\includegraphics[clip, width=0.82\linewidth]{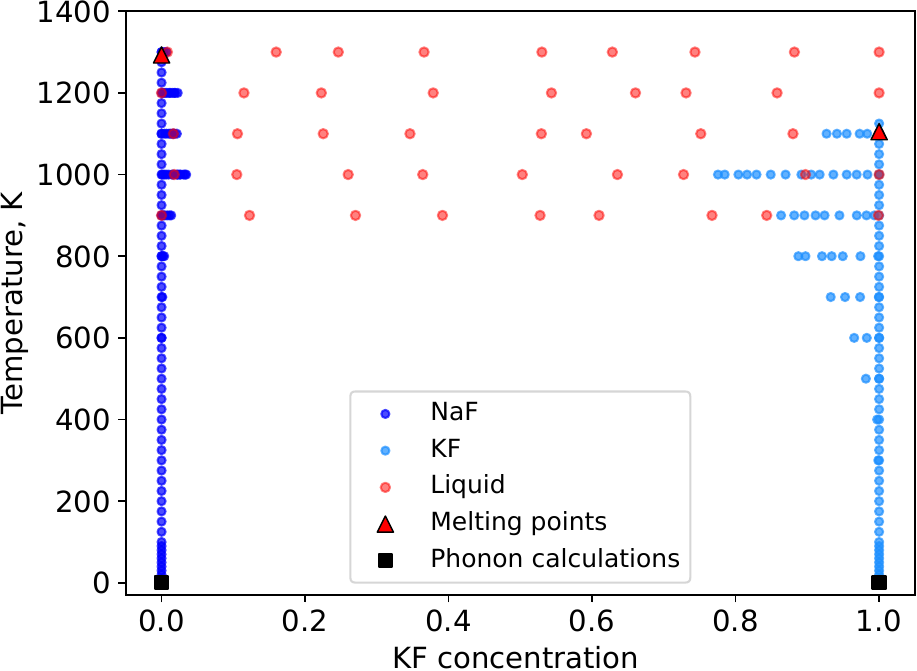}	
	\caption{Thermodynamic dataset for NaF, KF, and liquid phases, including MD simulations, melting-point data, and phonon calculations. Thermodynamic properties were averaged over eight independent trajectories for each state point in the NPT and $\Delta\mu$PT ensembles. Simulations were carried out for systems containing 200--2000 atoms, enabling extrapolation to the thermodynamic limit.}
	\label{SI-fig:nafkf_points}
\end{figure}
\clearpage
\begin{figure}[htbp]
	\centering 
	\includegraphics[clip, width=0.82\linewidth]{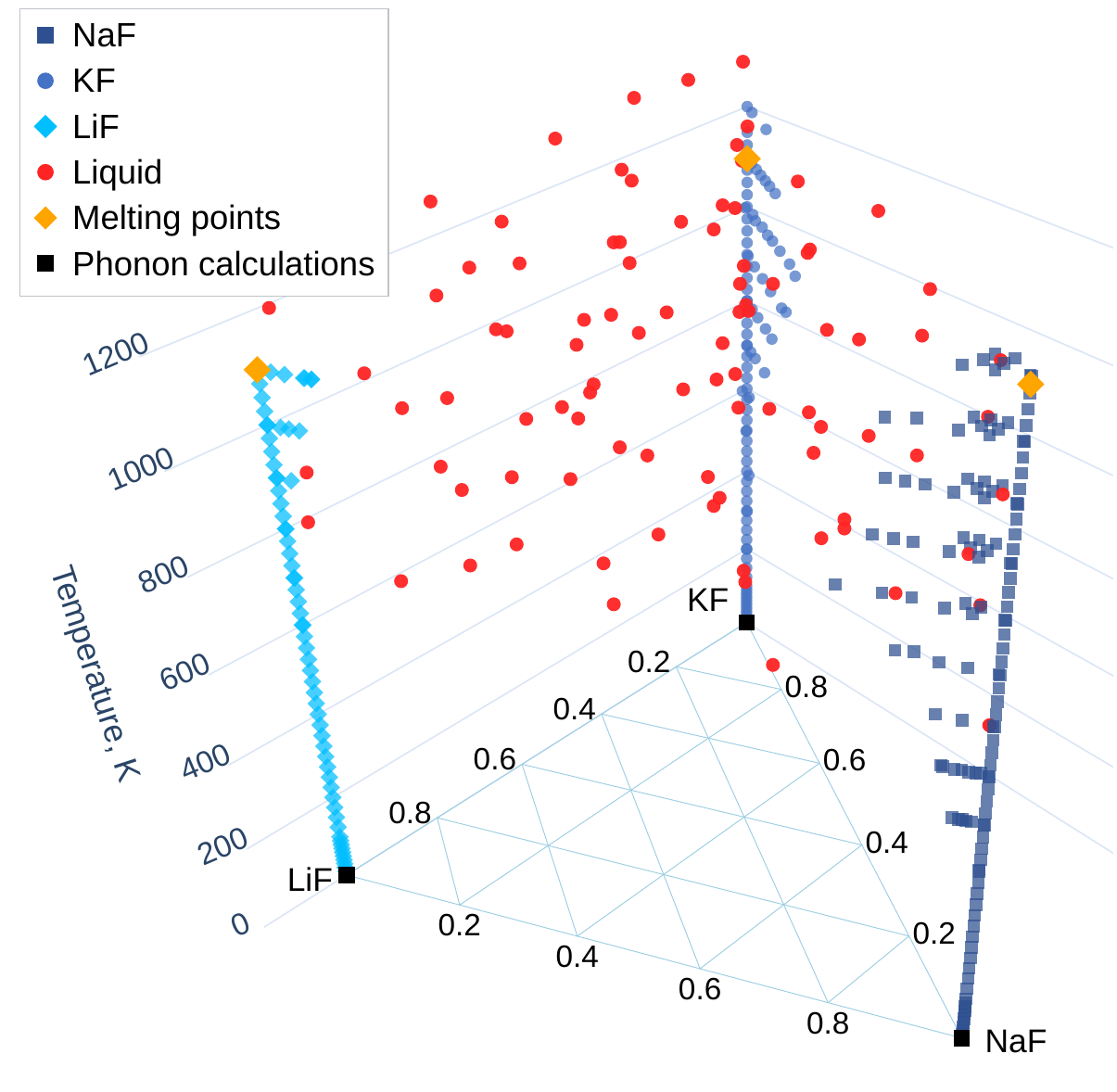}	
	\caption{Thermodynamic dataset for NaF, KF, LiF, and liquid phases, including MD simulations, melting-point data, and phonon calculations. Thermodynamic properties were averaged over eight independent trajectories for each state point in the NPT and $\Delta\mu$PT ensembles. Simulations were carried out for systems containing 512 atoms.}
	\label{SI-fig:lifnafkf_points}
\end{figure}
\clearpage
\subsection{Liquid-property datasets}
\label{SI-sec:liquid_property_datasets}
Binary transport calculations use 1000, 1728, 2744, and 4096 atoms; ternary transport and density calculations use 1000 atoms. Each state point uses five replicas, each comprising 50~ps of NPT equilibration and a 1~ns NPT production trajectory. Transport integrals use a 30~ps cutoff; the convergence tests are presented in Section~\ref{SI-sec:gk}. Table~\ref{SI-tab:md_inventory} summarizes the available liquid-property datasets.

\begin{table}[htbp]
\centering
\caption{Inventory of the available liquid-property CSV summaries. A state is a unique composition, nominal temperature and atom count. Counts describe the archived summaries, not a liquidus-filtered training set.}
\label{SI-tab:md_inventory}
\begin{tabular}{lrrrr}
\toprule
System & States & Replicas/state & Rows & $T$ range (K)\\
\midrule
NaF--KF & 40 & 5 & 200 & 1000--1400\\
LiF--NaF--KF & 36 & 5 & 180 & 830--1481\\
\bottomrule
\end{tabular}
\end{table}
The data repository linked in the main article provides per-replica liquid-property estimates in the \path{simulation_data/transport/} directory. The files are \path{naf_kf.csv} for NaF--KF and \path{lif_naf_kf.csv} for LiF--NaF--KF.

The property GPs are trained on MD estimates of volume, viscosity, and ionic conductivity, 
with replica-averaged values used for the transport-property targets.
The standard error of each mean is supplied as the GP observation uncertainty.
The binary density model uses the mean volumes and their estimated standard
errors from the thermodynamic dataset.
Binary property maps are evaluated in the thermodynamic-limit approximation, $N=10^{30}$, 
while ternary maps and the experimental-validation calculations use $N=1000$. 
The binary transport training sets contain state points at 1000, 1728, 2744, and 4096 atoms. 
\clearpage

\section{Gaussian-process reconstruction and uncertainty propagation}
\label{SI-sec:gp_details}

This section gives the statistical formulas used with the free-energy
representation and covariance kernels defined in Methods. For each phase,
$G=G_{\mathrm{ref}}-TS$, where $G$ is the Gibbs free energy per salt
formula unit and $S$ is the residual reconstructed by the GP. Temperature
is in energy units, with $k_B=1$ and $\beta=1/T$.
The independent composition variables are $c_A=c_{\mathrm{KF}}$ and
$c_B=c_{\mathrm{LiF}}$, with $c_C=c_{\mathrm{NaF}}=1-c_A-c_B$.

\subsection{Uncertainties of thermodynamic derivative observations}

Bars denote estimates of mean observables obtained from the independent
MD trajectories. The matrix $C$ contains the variances and covariances
of the estimated mean energy and compositions
\cite{SI-miryashkin2023bayesian,SI-Yarysheva2026inauhg}.
To write the propagated uncertainties without expanding repeated terms, define
\begin{equation}
\begin{aligned}
 a_i&=\frac{\partial^2(\beta G)}{\partial T\,\partial c_i},
 &b_{ij}&=\frac{\partial^2G}{\partial c_i\,\partial c_j},\\
 C_{ij}&=\cov(\bar c_i,\bar c_j),
 &C_{Ei}&=\cov(\bar E,\bar c_i),\\
 C_{EE}&=\cov(\bar E,\bar E).
\end{aligned}
\end{equation}
The first-order propagation formulas are then
\begin{equation}
\begin{aligned}
 \left[\Delta\!\left(\frac{\partial S}{\partial T}\right)\right]^2
 &=\sum_{i,j=A,B}a_i C_{ij}a_j\\
 &\quad+\frac{2}{T^2}\sum_{i=A,B}a_i C_{Ei}
       +\frac{C_{EE}}{T^4},\\
 \left[\Delta\!\left(\frac{\partial S}{\partial c_i}\right)\right]^2
 &=\beta^2\sum_{j,k=A,B}b_{ij}C_{jk}b_{ik},
 \quad i=A,B.
\end{aligned}
\label{SI-eq:S_ders}
\end{equation}
These expressions retain the energy--composition and composition--composition
covariances within each state point. The covariance matrix of the estimated
mean energy and compositions is obtained from the independent trajectories
and propagated to the derivative uncertainties through Eq.~\eqref{SI-eq:S_ders}.

\clearpage
\subsection{GP posterior and hyperparameter fitting}

Let $\mathbf Y$ contain the training observations, including the
thermodynamic derivatives and harmonic and melting-point reference constraints,
$\mathbf K$ their prior covariance, and $\mathbf k_*$ the covariance vector
between these observations and a target quantity $y_*$. Covariances involving
derivatives are obtained by differentiating the phase-specific kernels
\cite{SI-williams2006gaussian}. With observation uncertainties $\Delta Y_r$,
\begin{equation}
 \mathbf K_y=\mathbf K+
 \operatorname{diag}\!\left[(\Delta Y_r)^2\right].
\end{equation}
Following the original formulation of the method, only the resulting marginal
variances of the individual derivative observations are included in the GP
likelihood; cross-correlations between different derivative observations
originating from the same thermodynamic state point are neglected.
The posterior mean and variance are
\begin{equation}
\begin{aligned}
 \mathbb E[y_*]&=\mathbf k_*^{\mathsf T}\mathbf K_y^{-1}\mathbf Y,\\
 \mathbb V[y_*]&=k_{**}
 -\mathbf k_*^{\mathsf T}\mathbf K_y^{-1}\mathbf k_*,
\end{aligned}
\label{SI-eq:GPR}
\end{equation}
where $k_{**}$ is the prior variance of $y_*$. Hyperparameters are determined
by maximizing the log marginal likelihood,
\begin{equation}
\begin{aligned}
 \log p(\mathbf Y\mid X,\boldsymbol\theta)
 &=-\frac12\mathbf Y^{\mathsf T}\mathbf K_y^{-1}\mathbf Y\\
 &\quad-\frac12\log|\mathbf K_y|
       -\frac n2\log(2\pi),
\end{aligned}
\end{equation}
with $X$ denoting the observation inputs, $\boldsymbol\theta$ the kernel
hyperparameters, and $n$ the number of observations.

\clearpage

\section{Finite-size convergence of the NaF--KF phase diagram}\label{SI-sec:size}

To assess the effect of the simulation-cell size on the reconstructed phase boundaries, the NaF--KF phase diagram was calculated for systems containing 216 and 512 atoms and compared with the thermodynamic-limit extrapolation. Figure~\ref{SI-fig:nafkf_natoms} shows that the finite-size dependence decreases substantially with increasing system size. The phase boundaries obtained with 512 atoms are already close to those extrapolated to the thermodynamic limit, whereas the 216-atom system exhibits a more noticeable shift.

The remaining difference between the 512-atom result and the thermodynamic-limit phase diagram is small compared with the residual discrepancy between the calculated and experimental phase boundaries. This indicates that finite-size effects at 512 atoms are not a dominant source of error at the accuracy level considered in the present study. Based on this convergence analysis, 512-atom simulation cells were used for the subsequent LiF--NaF--KF ternary phase-diagram reconstruction.

\begin{figure}[ht!]
\centering
\includegraphics[clip, width=0.82\linewidth]{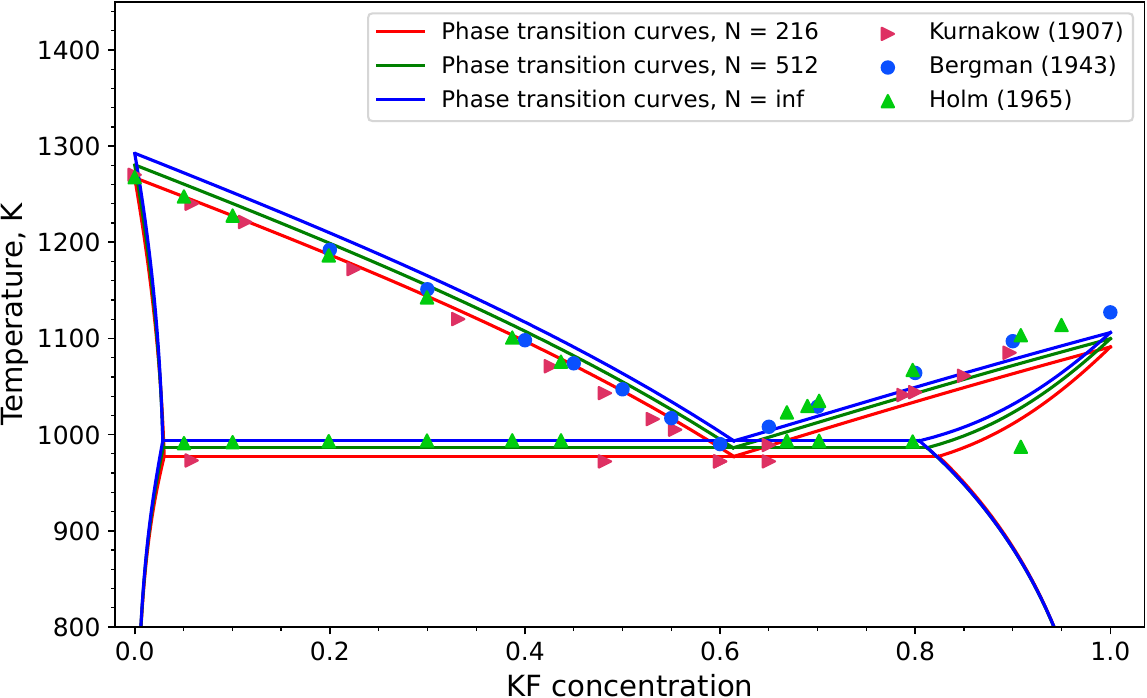}
\caption{Finite-size convergence of the reconstructed NaF--KF phase diagram. Phase boundaries obtained for systems containing 216 and 512 atoms are compared with the thermodynamic-limit extrapolation. Experimental phase-boundary data are from \protect\cite{SI-Kurnakow,SI-BergmanNagorny1943,SI-Holm1965PhaseRI}. The 512-atom result is already close to the thermodynamic limit, and the remaining finite-size shift is small compared with the discrepancy between the calculated and experimental phase boundaries.}
\label{SI-fig:nafkf_natoms}
\end{figure}

\clearpage
\section{Green--Kubo cutoff convergence}
\label{SI-sec:gk}

For a running upper integration limit $t$, define
\begin{equation*}
\eta(t)=\frac{\bar V}{k_B T}
\int_0^t C_P(\tau)\,\mathrm d\tau,
\qquad
\sigma(t)=\frac{1}{3\bar V k_B T}
\int_0^t C_J(\tau)\,\mathrm d\tau.
\end{equation*}
Here $C_P$ averages the three off-diagonal stress autocorrelations
and $C_J$ is the autocorrelation of the total nominal-charge flux,
as defined in the main text. The adopted cutoff is 30~ps.

Figure~\ref{SI-fig:gk_convergence} shows the running Green--Kubo integrals
for the lowest- and highest-viscosity and conductivity state points.
Both integrals approach a plateau by 30~ps, with residual variations
comparable to the scatter among independent replicas.
This supports the adopted cutoff within the statistical uncertainty
of the simulations.

The running-integral tests assess the integration cutoff. Replica means and their standard errors enter the property GP models as described in Section~\ref{SI-sec:liquid_property_datasets}.

\begin{figure}[htbp]
\centering
\begin{minipage}{0.49\linewidth}
\centering
(a) Lowest viscosity\\[2pt]
\includegraphics[width=\linewidth]{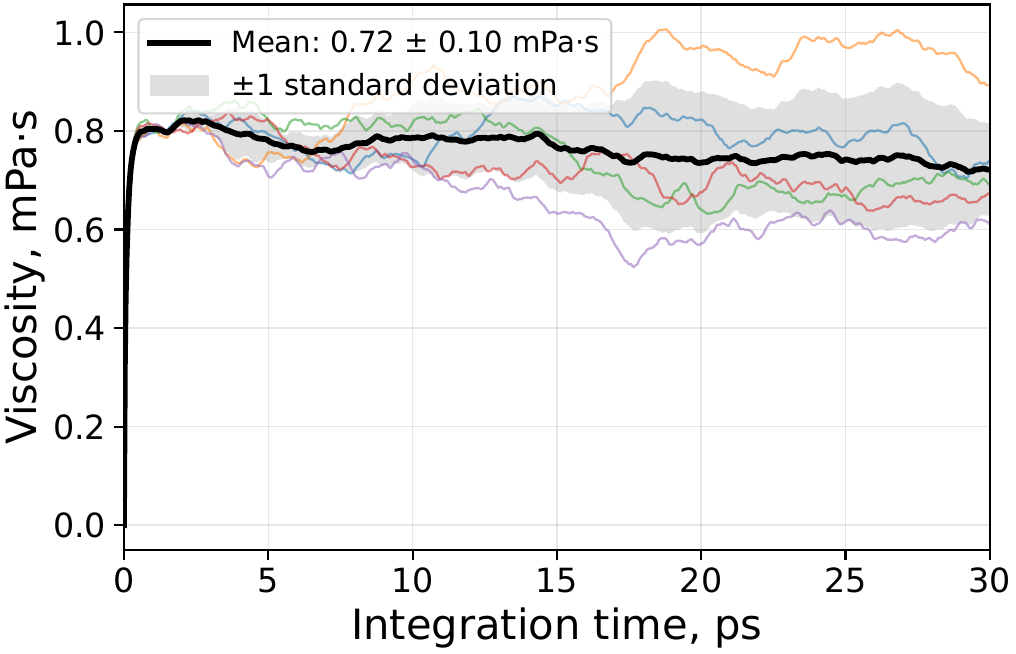}
\end{minipage}\hfill
\begin{minipage}{0.49\linewidth}
\centering
(b) Highest viscosity\\[2pt]
\includegraphics[width=\linewidth]{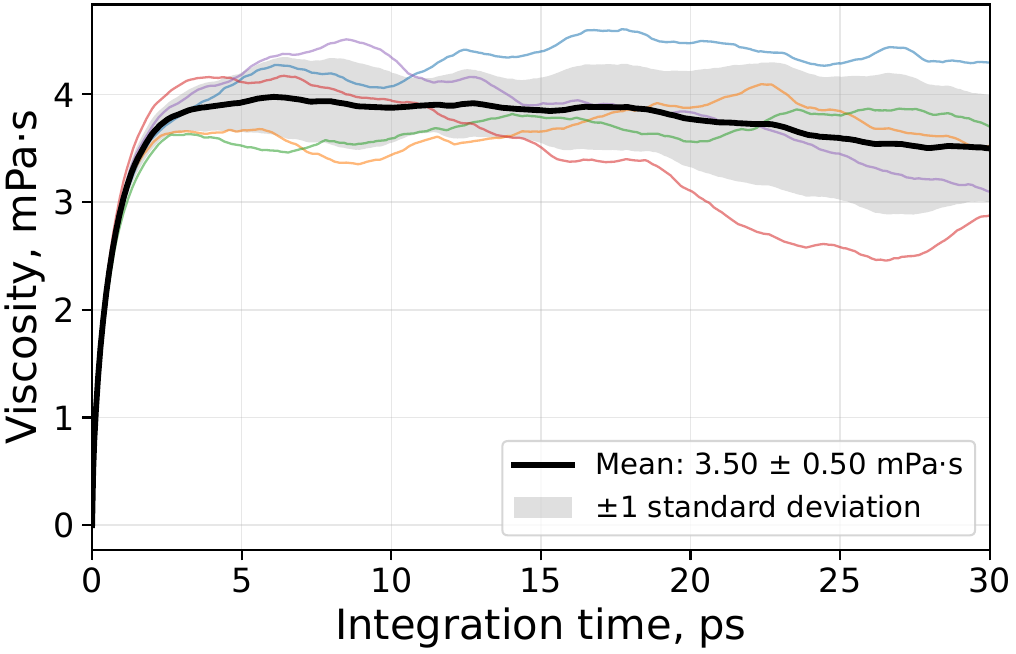}
\end{minipage}

\par\medskip

\begin{minipage}{0.49\linewidth}
\centering
(c) Lowest conductivity\\[2pt]
\includegraphics[width=\linewidth]{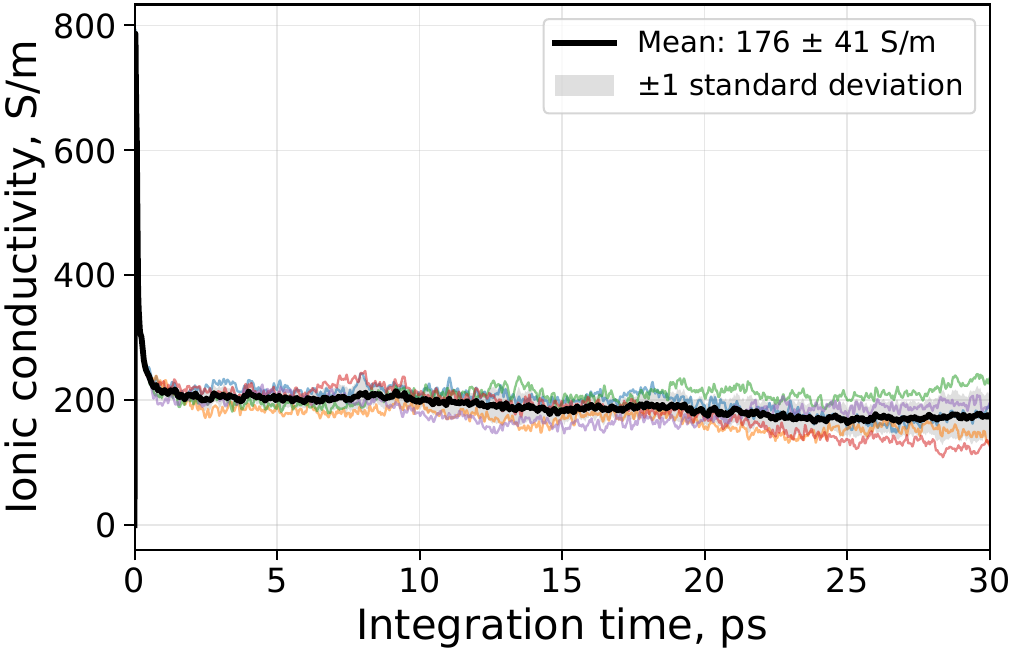}
\end{minipage}\hfill
\begin{minipage}{0.49\linewidth}
\centering
(d) Highest conductivity\\[2pt]
\includegraphics[width=\linewidth]{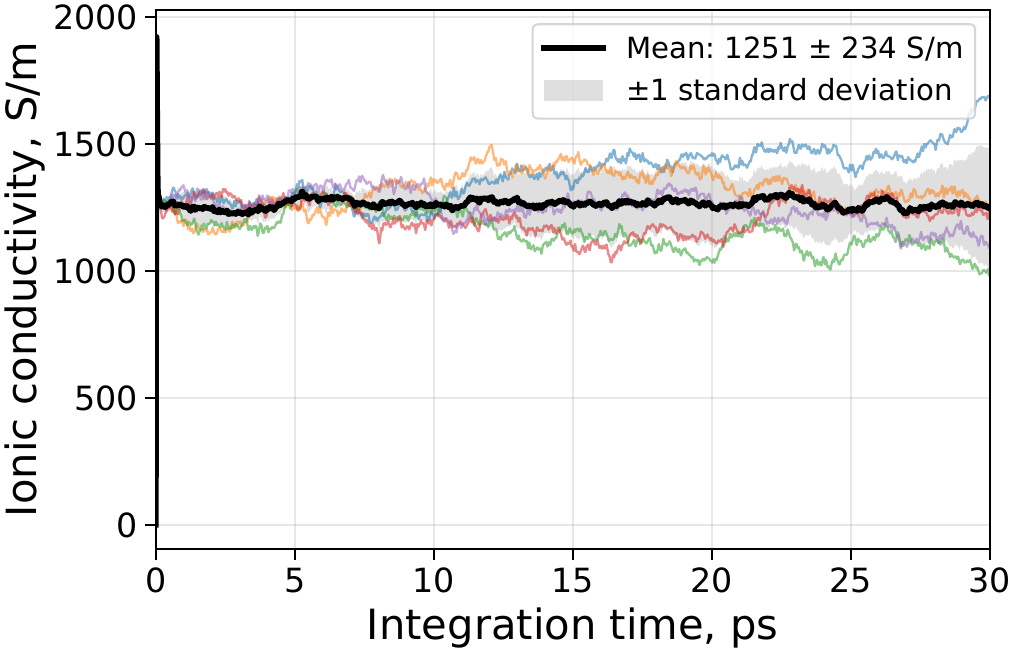}
\end{minipage}

\caption{Convergence of the running Green--Kubo integrals for
(a) the lowest- and (b) the highest-viscosity state points,
and (c) the lowest- and (d) the highest-conductivity state points.
Thin coloured lines show five independent replicas, black lines
their mean, and grey bands indicate $\pm1$ standard deviation
across replicas. The integrals approach plateaus by the adopted
cutoff of 30~ps within the statistical scatter of the replicas.
State-point compositions $(x_{\mathrm{LiF}},x_{\mathrm{NaF}},x_{\mathrm{KF}})$ and temperatures:
(a) $(0.218,0.266,0.516)$, $T=1465$~K;
(b) $(0.266,0.172,0.562)$, $T=830$~K;
(c) $(0.266,0.172,0.562)$, $T=830$~K;
(d) $(1,0,0)$, $T=1368$~K.}
\label{SI-fig:gk_convergence}
\end{figure}
\clearpage

\section{Additional liquid-property maps}
\label{SI-sec:maps}
These figures complement the property maps in the main text.
The color scale $2\sigma$ shows the absolute GP statistical uncertainty. Maximum relative uncertainties are evaluated as $\max(2\sigma/|\mu|)\times100\%$ over the mapped liquid region, where $\mu$ is the GP mean prediction.
Systematic DFT/MTP errors and uncertainty in the liquid-region
boundaries are not included.

\subsection{NaF--KF statistical uncertainty maps}
\label{SI-sec:binary_maps}
\begin{figure}[htbp]
\centering
\begin{minipage}{0.48\linewidth}\centering
\includegraphics[width=\linewidth,height=0.31\textheight,keepaspectratio]{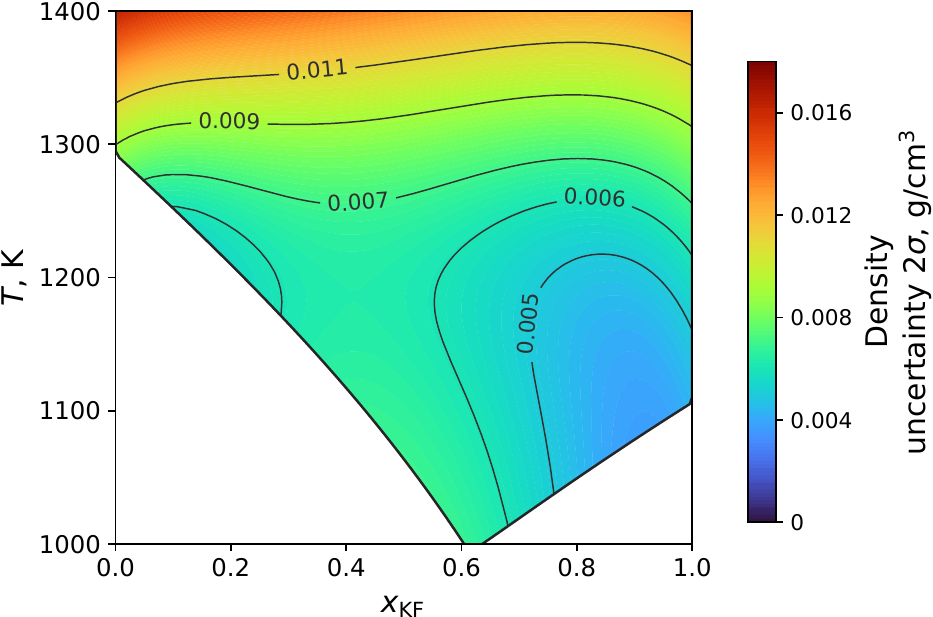}
\par (a)
\end{minipage}
\hfill
\begin{minipage}{0.48\linewidth}\centering
\includegraphics[width=\linewidth,height=0.31\textheight,keepaspectratio]{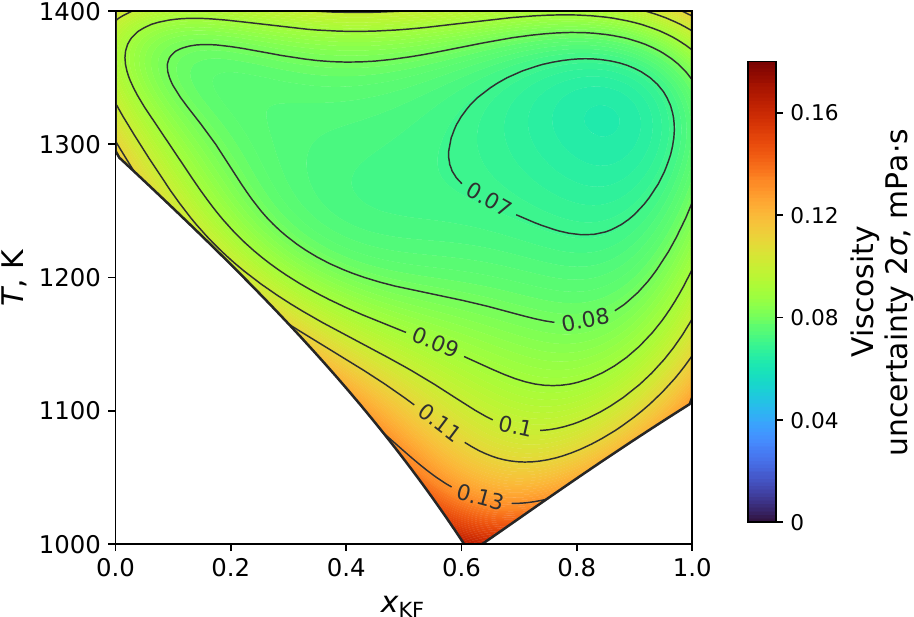}
\par (b)
\end{minipage}
\caption{Statistical uncertainty in the liquid-state property predictions for the NaF--KF system as a function of temperature and composition. Panels (a) and (b) show the $2\sigma$ uncertainty of the density and dynamic viscosity predictions, respectively, obtained from the corresponding GPR models fitted to the molecular-dynamics data. Both maps are restricted to the thermodynamically stable single-phase liquid region determined from the reconstructed NaF--KF phase diagram. The maximum relative $2\sigma$ uncertainties are 0.85\% for density and 16\% for viscosity.}
\label{SI-fig:binary_uncertainty}
\end{figure}
Over the displayed temperature range of 1000--1400~K, the maximum relative $2\sigma$ half-widths are 0.85\% for density and 16\% for viscosity.
The binary ionic-conductivity uncertainty map already appears in the main text; it is not duplicated here.
\clearpage
\subsection{Ternary statistical uncertainty maps at 1400~K}
\label{SI-sec:ternary_uncertainty}
Figure~\ref{SI-fig:ternary_uncertainty} shows the density and ionic-conductivity uncertainties at 1400~K.

\begin{figure}[htbp]
\centering
\begin{minipage}{0.48\linewidth}\centering
\includegraphics[width=\linewidth,height=0.31\textheight,keepaspectratio]{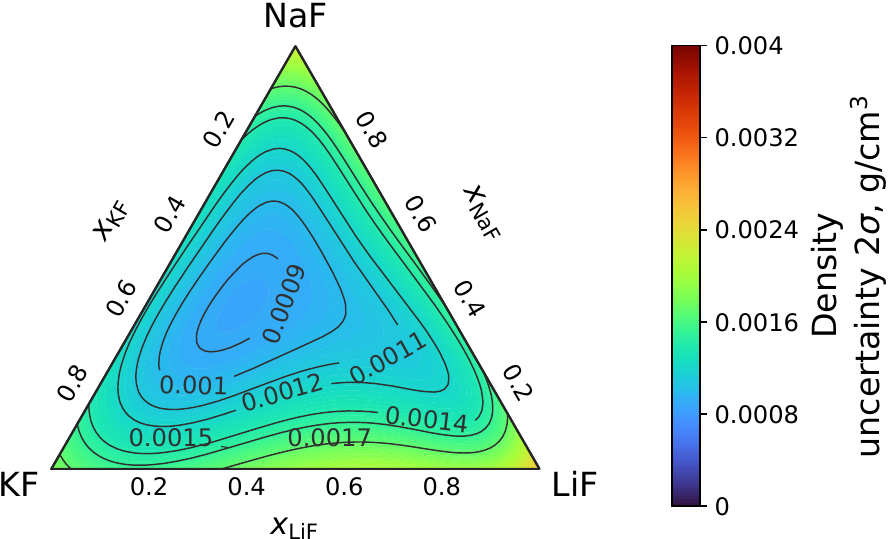}
\par (a)
\end{minipage}
\hfill
\begin{minipage}{0.48\linewidth}\centering
\includegraphics[width=\linewidth,height=0.31\textheight,keepaspectratio]{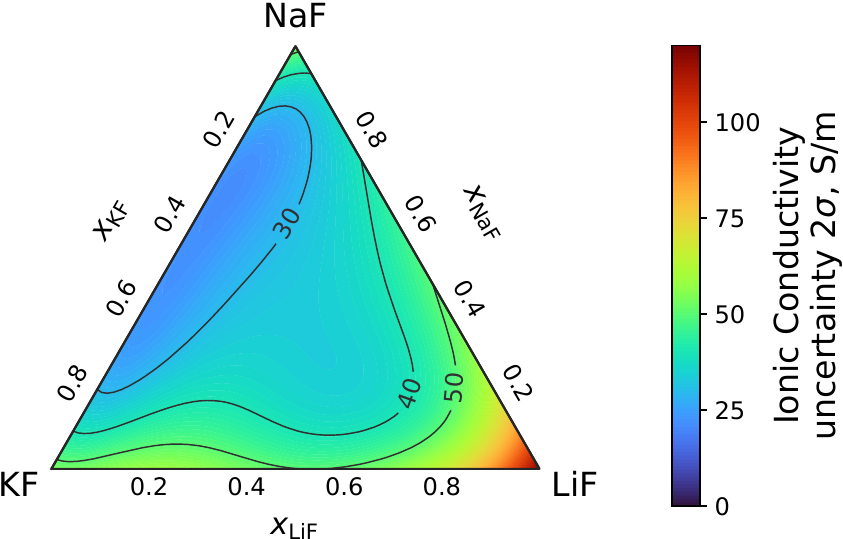}
\par (b)
\end{minipage}
\caption{Statistical uncertainty in the liquid-state property predictions for the LiF--NaF--KF system at 1400~K. Panels (a) and (b) show the $2\sigma$ uncertainty of the density and ionic conductivity predictions, respectively, obtained from the corresponding GPR models fitted to the molecular-dynamics data. At this temperature, the entire ternary composition range lies within the thermodynamically stable liquid region. The maximum relative $2\sigma$ uncertainties are 0.15\% for density and 14\% for ionic conductivity.}
\label{SI-fig:ternary_uncertainty}
\end{figure}

The corresponding viscosity uncertainty is shown in Fig.~\ref{SI-fig:viscosity_uncertainty_1400}; the mean-viscosity maps are in the main text. All property uncertainty maps use $2\sigma$. Source-resolved conductivity comparisons in Section~\ref{SI-sec:conductivity} instead show $1\sigma$ bands.
\begin{figure}[htbp]
\centering
\includegraphics[width=0.52\textwidth]{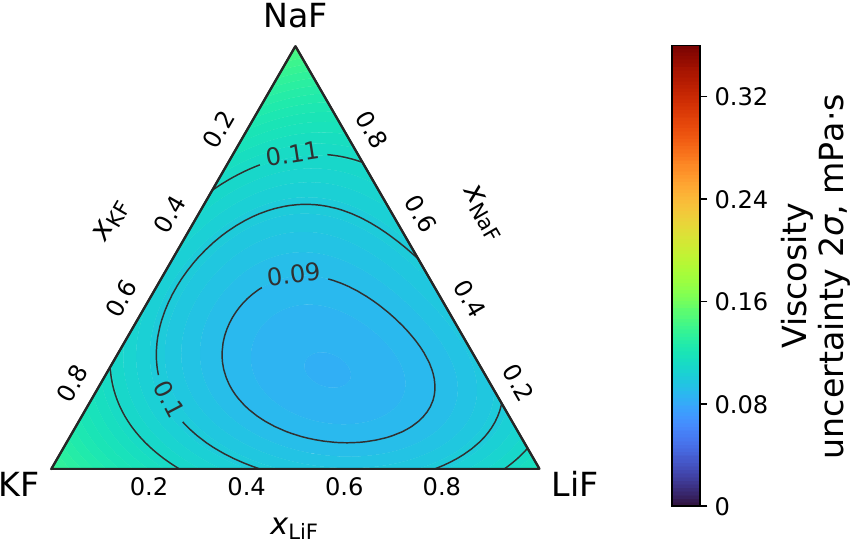}
\caption{Statistical uncertainty in the dynamic viscosity of liquid LiF--NaF--KF at 1400~K predicted by the GPR model. The color scale shows $2\sigma$. At this temperature, the entire ternary composition range lies within the thermodynamically stable liquid region. The maximum relative $2\sigma$ uncertainty is 21\%.}
\label{SI-fig:viscosity_uncertainty_1400}
\end{figure}

\clearpage
\subsection{Ternary mean-property maps at 1023 and 873~K}
\label{SI-sec:lowt_maps}
Figures~\ref{SI-fig:lowt_density} and~\ref{SI-fig:lowt_conductivity} show density and ionic-conductivity maps, respectively, at both 1023 and 873~K. The viscosity maps at the same temperatures are provided in the main text.
\begin{figure}[htbp]
\centering
\begin{minipage}{0.48\linewidth}\centering
\includegraphics[width=\linewidth,height=0.31\textheight,keepaspectratio]{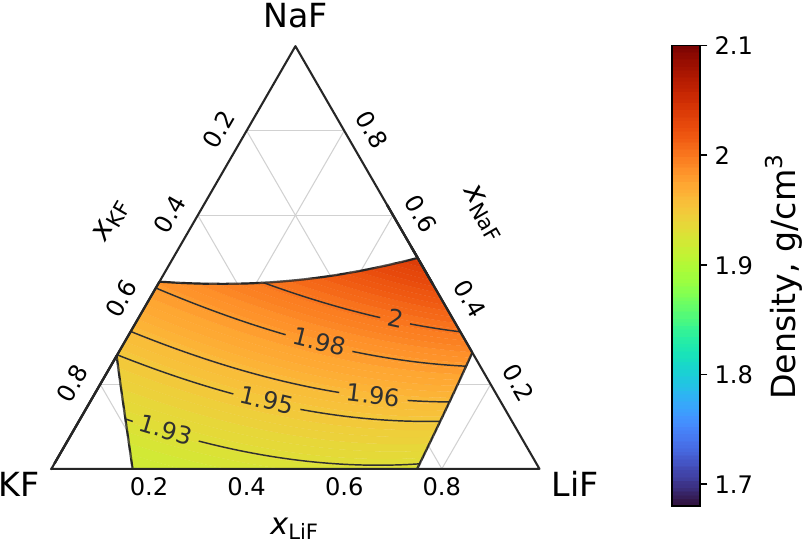}
\par (a)
\end{minipage}
\hfill
\begin{minipage}{0.48\linewidth}\centering
\includegraphics[width=\linewidth,height=0.31\textheight,keepaspectratio]{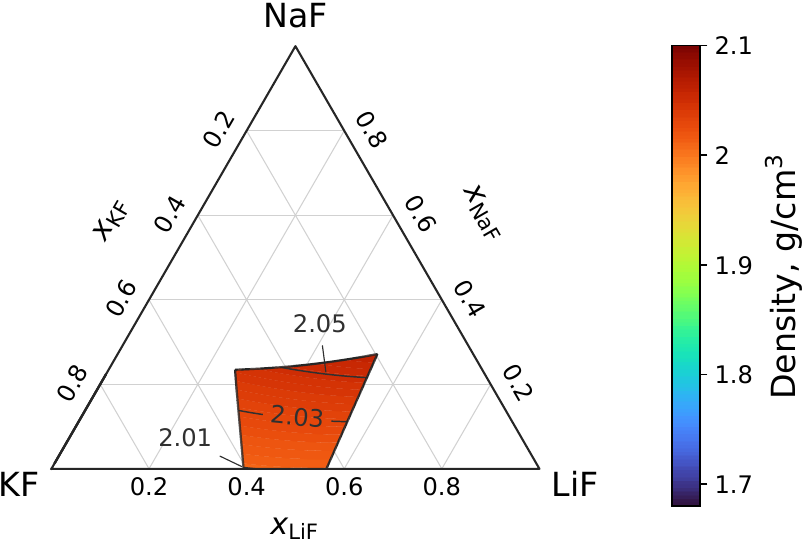}
\par (b)
\end{minipage}
\caption{Density of liquid LiF--NaF--KF at (a) 1023~K and (b) 873~K predicted by the GPR model fitted to the molecular-dynamics data. Both panels share the same color scale. The maps are restricted to the thermodynamically stable liquid region determined from the reconstructed LiF--NaF--KF phase diagram; dark boundary lines show its limits.}
\label{SI-fig:lowt_density}
\end{figure}
\begin{figure}[htbp]
\centering
\begin{minipage}{0.48\linewidth}\centering
\includegraphics[width=\linewidth,height=0.31\textheight,keepaspectratio]{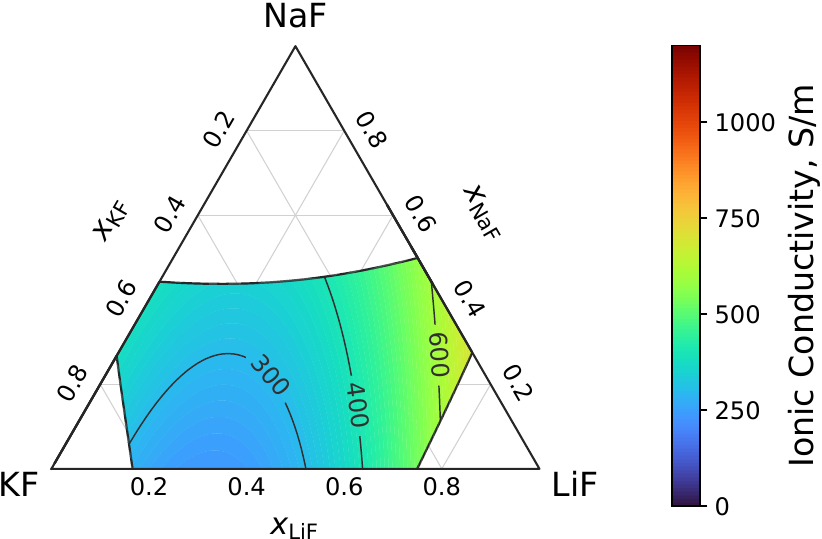}
\par (a)
\end{minipage}
\hfill
\begin{minipage}{0.48\linewidth}\centering
\includegraphics[width=\linewidth,height=0.31\textheight,keepaspectratio]{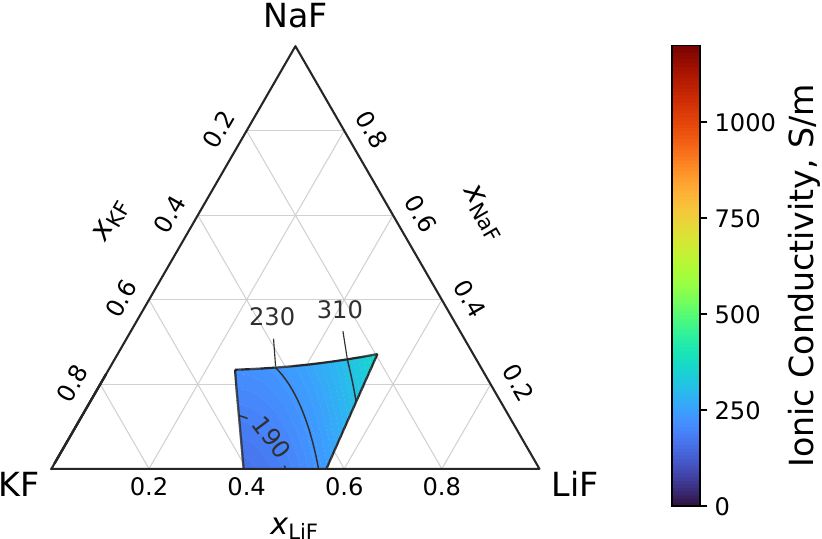}
\par (b)
\end{minipage}
\caption{Ionic conductivity of liquid LiF--NaF--KF at (a) 1023~K and (b) 873~K predicted by the GPR model fitted to the molecular-dynamics data. Both panels share the same color scale. The maps are restricted to the thermodynamically stable liquid region determined from the reconstructed LiF--NaF--KF phase diagram; dark boundary lines show its limits.}
\label{SI-fig:lowt_conductivity}
\end{figure}
\clearpage
\subsection{Statistical uncertainty maps at 1023 and 873~K}
\label{SI-sec:missing_maps}
Figures~\ref{SI-fig:lowt_density_uncertainty}--\ref{SI-fig:lowt_conductivity_uncertainty} show the posterior uncertainty for all three properties at 1023 and 873~K. Mean-property maps use a common color scale across the three ternary temperatures, and $2\sigma$ maps use a separate common scale for each property. Dark outlines mark the boundary of the thermodynamically stable liquid region. Table~\ref{SI-tab:missing_maps} summarizes the maximum relative $2\sigma$ uncertainties for all three properties at 873, 1023, and 1400~K.
\begin{figure}[htbp]
\centering
\begin{minipage}{0.48\linewidth}\centering
\includegraphics[width=\linewidth]{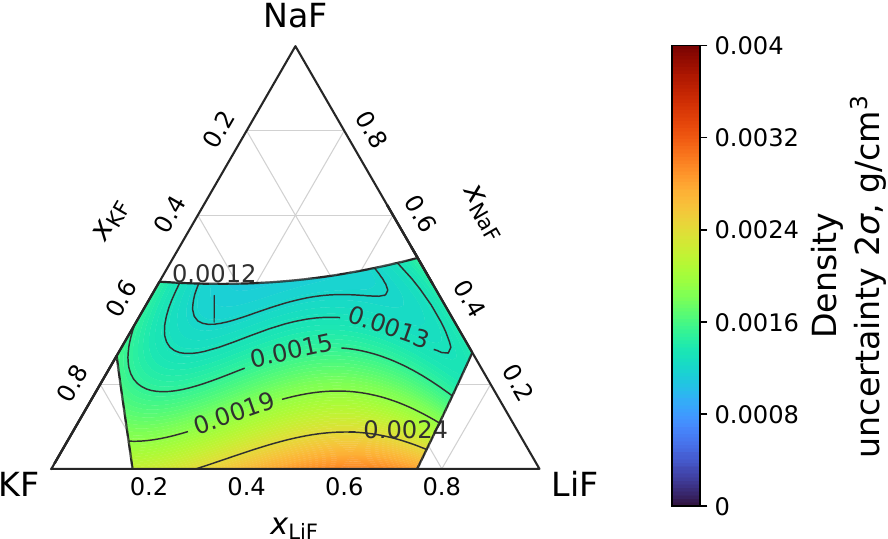}
\par (a)\end{minipage}\hfill
\begin{minipage}{0.48\linewidth}\centering
\includegraphics[width=\linewidth]{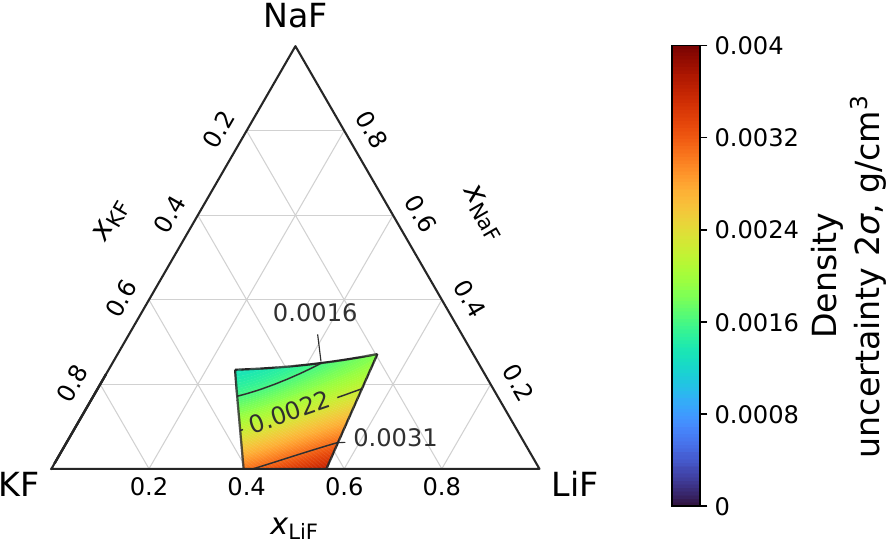}
\par (b)\end{minipage}
\caption{Statistical uncertainty in the density of liquid LiF--NaF--KF at (a) 1023~K and (b) 873~K predicted by the GPR model. Both panels show $2\sigma$ on a common color scale and are restricted to the thermodynamically stable liquid region determined from the reconstructed LiF--NaF--KF phase diagram. The maximum relative $2\sigma$ uncertainties are (a) 0.15\% and (b) 0.18\%.}
\label{SI-fig:lowt_density_uncertainty}
\end{figure}
\begin{figure}[htbp]
\centering
\begin{minipage}{0.48\linewidth}\centering
\includegraphics[width=\linewidth]{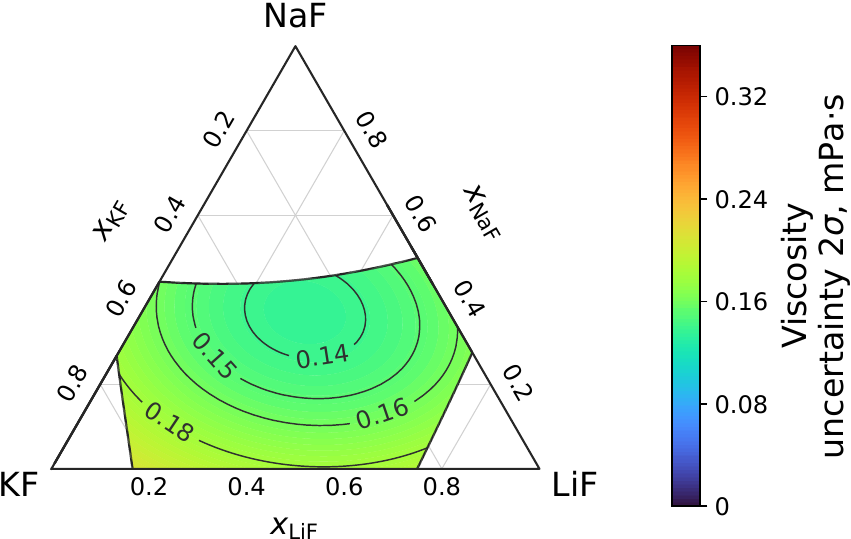}
\par (a)\end{minipage}\hfill
\begin{minipage}{0.48\linewidth}\centering
\includegraphics[width=\linewidth]{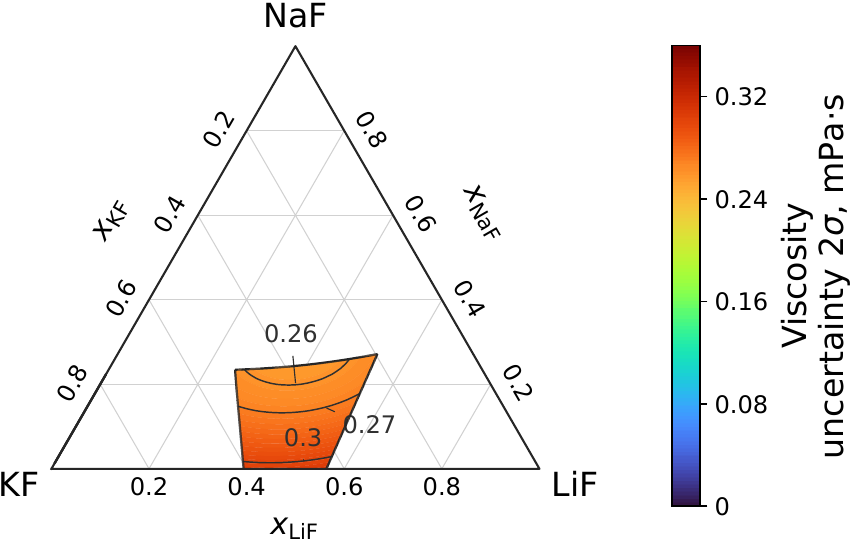}
\par (b)\end{minipage}
\caption{Statistical uncertainty in the dynamic viscosity of liquid LiF--NaF--KF at (a) 1023~K and (b) 873~K predicted by the GPR model. Both panels show $2\sigma$ on a common color scale and are restricted to the thermodynamically stable liquid region determined from the reconstructed LiF--NaF--KF phase diagram. The maximum relative $2\sigma$ uncertainty is 12\% in each panel.}
\label{SI-fig:lowt_viscosity_uncertainty}
\end{figure}
\clearpage
\begin{figure}[htbp]
\centering
\begin{minipage}{0.48\linewidth}\centering
\includegraphics[width=\linewidth]{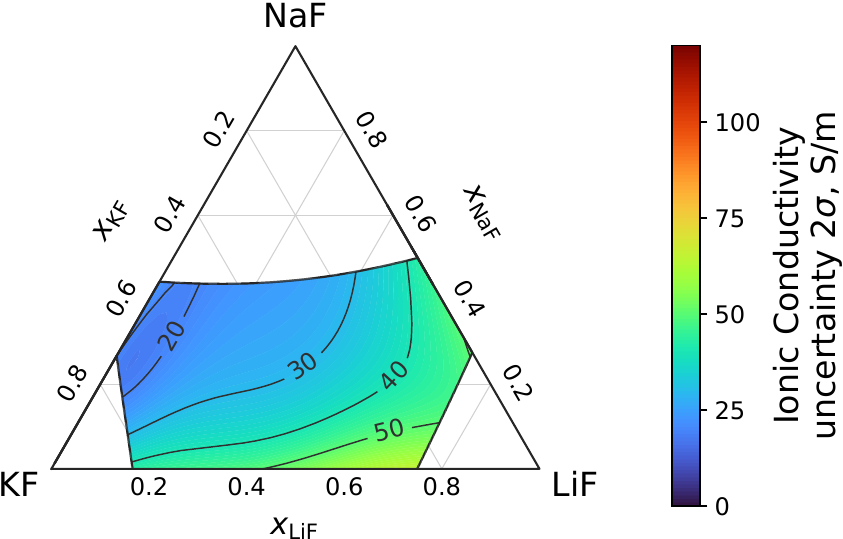}
\par (a)\end{minipage}\hfill
\begin{minipage}{0.48\linewidth}\centering
\includegraphics[width=\linewidth]{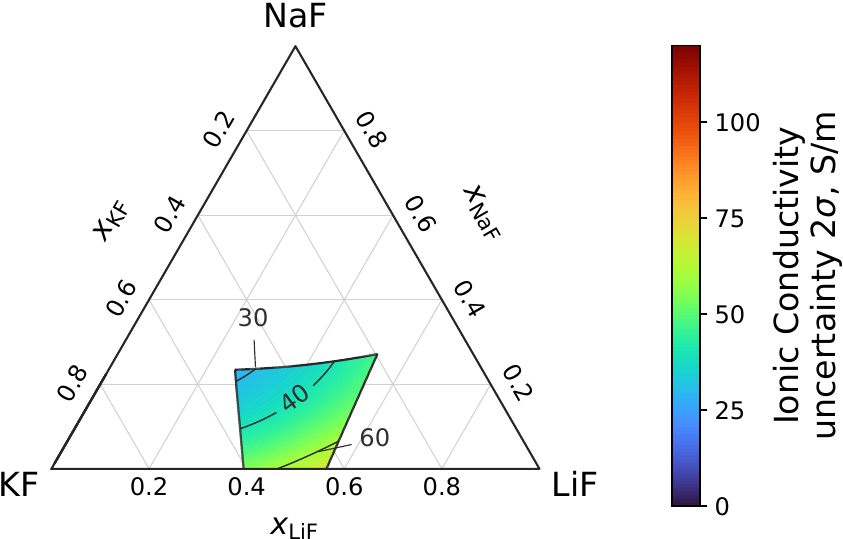}
\par (b)\end{minipage}
\caption{Statistical uncertainty in the ionic conductivity of liquid LiF--NaF--KF at (a) 1023~K and (b) 873~K predicted by the GPR model. Both panels show $2\sigma$ on a common color scale and are restricted to the thermodynamically stable liquid region determined from the reconstructed LiF--NaF--KF phase diagram. The maximum relative $2\sigma$ uncertainties are (a) 20\% and (b) 34\%.}
\label{SI-fig:lowt_conductivity_uncertainty}
\end{figure}
\begin{table}[htbp]
\centering
\caption{Maximum relative $2\sigma$ statistical uncertainty (\%) of the GPR property predictions within the thermodynamically stable liquid region of LiF--NaF--KF at each temperature.}
\label{SI-tab:missing_maps}
\begin{tabular}{lrrr}
\toprule
Property & 873 K & 1023 K & 1400 K\\
\midrule
Density & 0.18 & 0.15 & 0.15 \\
Viscosity & 12 & 12 & 21 \\
Conductivity & 34 & 20 & 14 \\
\bottomrule\end{tabular}\end{table}
\clearpage
\section{Experimental-validation protocol}
\label{SI-sec:validation_protocol}

The figures compare the Gaussian process (GP) property models with the literature data retained in the density, viscosity, and ionic conductivity registries. All experimental comparisons use the ternary property models evaluated at the reported compositions and $N=1000$, including pure salts and binary mixtures. Experimental data were not used for training or correcting the models. Compositions are molar fractions in LiF/NaF/KF order; FLiNaK denotes 0.465/0.115/0.420. Comparisons are restricted to $T\leq1500$~K.

An experimental series comprises values of one property at a fixed composition from one work. Each series is represented by a published correlation or by tabulated or digitized measurements. Alternative representations of the same series are not counted twice in the deviation statistics.

For each series, the relative deviation, mean signed deviation, and average absolute relative deviation are
\begin{align*}
\delta_i &= 100\frac{q_{\mathrm{GP},i}-q_{\mathrm{exp},i}}{q_{\mathrm{exp},i}}, \\
\overline{\delta} &= \frac{1}{n}\sum_{i=1}^{n}\delta_i, \\
\mathrm{AARD} &= \frac{1}{n}\sum_{i=1}^{n}|\delta_i|.
\end{align*}
Here $q_{\mathrm{GP},i}$ and $q_{\mathrm{exp},i}$ are the predicted and experimental values of the same property (density, dynamic viscosity, or ionic conductivity) at comparison temperature $i$, and $n$ is the number of comparison temperatures in that series.
Correlations are evaluated at 50 evenly spaced temperatures, including the endpoints; a zero-width interval contributes one temperature. Point datasets use only their available temperatures. The continuous analogue of the mean signed deviation at fixed composition is
\begin{equation*}
\frac{1}{T_{\max}-T_{\min}}\int_{T_{\min}}^{T_{\max}}\delta(T)\,\mathrm{d}T.
\end{equation*}
The reported metrics use the discrete sums above. Temperature samples of a correlation are numerical evaluations, not independent measurements.

In the absolute-property figures below, black dashed curves show the GP model and gray bands show its statistical uncertainty: mean $\pm2\sigma$ for density and viscosity, and mean $\pm1\sigma$ for ionic conductivity. Here $\sigma$ is the propagated GP standard deviation. These bands exclude experimental uncertainty and systematic model error, including the nominal-charge approximation for conductivity. Markers on literature correlation curves distinguish sources and are not raw measurements; available tabulated or digitized data are shown as unconnected points.

The system-level means reported in Table~\ref{SI-tab:experimental_validation_full} are calculated in stages. After obtaining a value for each series, we average with equal weights over series at the same composition in one work, then over compositions within that work, and finally over works within each system. The maximum absolute deviation is the largest value among all comparison points in the system.

\subsection{Statistical uncertainty of GP predictions and between-work experimental spread}
At each comparison point, the relative GP statistical uncertainty is $200\sigma_{\mathrm{GP}}/|\mu_{\mathrm{GP}}|$, where $\mu_{\mathrm{GP}}$ and $\sigma_{\mathrm{GP}}$ are the predicted mean and standard deviation. We average these values over series, compositions, and works in the same way as the deviation statistics. The result appears as Mean GP $2\sigma$ in the validation tables. This measure is the mean relative half-width of the $2\sigma$ band, not the uncertainty of the mean deviation. It uses $2\sigma$ for all properties, including conductivity, whose comparison figures show $1\sigma$ bands.

For the inter-study comparison, compositions are grouped only when every pair differs by strictly less than 0.01 in each salt fraction. Values at these nearby compositions are compared as reported, without adjusting them to a common composition. At each matched temperature, we first average repeated series at the same composition within a work. If that work reports several compositions in the group, we then average their values. Each work thus contributes one value to the between-work comparison. At least two works are required. The local measure is $200s/|\bar q_{\mathrm{exp}}|$, where $\bar q_{\mathrm{exp}}$ and $s$ are the mean and sample standard deviation of the experimental values across works (denominator $n_{\mathrm{works}}-1$).

Experimental spread is calculated where at least two works cover the same temperatures at matched compositions. Published correlations are evaluated at those temperatures, and discrete data are interpolated between reported points. We divide each overlapping temperature range at the series endpoints and evaluate 200 midpoints per segment. The between-work $2s$ values are averaged in proportion to the segment lengths; matched composition groups then receive equal weight within each system. If the works overlap only at an isolated temperature, that point is used. This gives a measure of experimental variability under comparable conditions. Inter-study spread estimates are reported for all composition groups where at least two independent experimental works overlap in temperature at matched compositions. A dash indicates insufficient data to estimate the inter-study spread.

The inter-study spread covers only overlapping temperatures and matched compositions; calculation--experiment deviations use the available range of each retained series.

\clearpage
\subsection{System-resolved validation summary}
Table~\ref{SI-tab:experimental_validation_full} reports all system-level metrics
underlying the grouped summary in the main article.

\begin{table}[!ht]
\centering
\small
\setlength{\tabcolsep}{4pt}
\caption{Summary of calculated and experimental liquid-state
properties. Mean $\delta$ is the mean signed relative deviation
between calculation and experiment, AARD is the average absolute
relative deviation, and Max.~$|\delta|$ is the largest pointwise
absolute relative deviation. Mean GP $2\sigma$ is the
hierarchically averaged relative GP half-width. Inter-study $2s$
is twice the sample standard deviation of values reported by
independent experimental works relative to their mean, averaged
over overlapping temperatures and matched compositions for which
each molar fraction differs by less than 0.01. All numerical
deviations and uncertainty measures are given in percent.
Dashes indicate insufficient experimental data to estimate
the inter-study spread.}
\label{SI-tab:experimental_validation_full}

\begin{tabular*}{\textwidth}{@{\extracolsep{\fill}}llrrrrr@{}}
\toprule
Property & System & Mean $\delta$, \% & AARD, \%
& Max. $|\delta|$, \%
& \shortstack{Mean GP\\$2\sigma$, \%}
& \shortstack{Inter-study\\$2s$, \%} \\
\midrule
Density & LiF & 4.3 & 4.3 & 9.9 & 0.14 & 3.4 \\
& NaF & 2.8 & 2.8 & 5.5 & 0.11 & 1.2 \\
& KF & -2.7 & 2.8 & 5.7 & 0.09 & 2.7 \\
& LiF--NaF & 2.3 & 2.5 & 9.9 & 0.08 & 2.7 \\
& LiF--KF & 0.69 & 2.3 & 9.8 & 0.14 & 5.4 \\
& NaF--KF & 3.7 & 3.7 & 7.7 & 0.07 & -- \\
& FLiNaK & -1.3 & 1.4 & 3.7 & 0.13 & 1.9 \\
& Other ternary compositions & 2.9 & 2.9 & 5.4 & 0.06 & -- \\
\midrule
Viscosity & LiF & -10 & 10 & 13 & 12 & 4.3 \\
& NaF & -5.5 & 5.5 & 8.4 & 14 & 3.2 \\
& KF & -9.5 & 9.6 & 20 & 15 & 4.5 \\
& LiF--NaF & -4.6 & 15 & 36 & 7 & 38 \\
& LiF--KF & -0.18 & 4.6 & 22 & 9.7 & -- \\
& NaF--KF & -7.1 & 7.5 & 17 & 8.3 & -- \\
& FLiNaK & -8.8 & 22 & 61 & 8.5 & 42 \\
\midrule
Ionic conductivity & LiF & 13 & 13 & 22 & 9.1 & 11 \\
& NaF & 19 & 19 & 85 & 9.4 & 7.7 \\
& KF & 17 & 17 & 31 & 8.3 & 17 \\
& LiF--NaF & 21 & 21 & 56 & 6.5 & 44 \\
& LiF--KF & -2 & 21 & 40 & 14 & 36 \\
& NaF--KF & 15 & 15 & 21 & 5 & -- \\
& FLiNaK & 36 & 36 & 100 & 21 & 55 \\
& Other ternary compositions & 3.9 & 5.1 & 12 & 7.2 & -- \\
\bottomrule
\end{tabular*}
\end{table}

\clearpage
\section{Density}\label{SI-sec:density}
Figures~\ref{SI-fig:compact_density_01}--\ref{SI-fig:compact_density_07} compare the GPR predictions with experimental density data. Compositions in the panels are given as LiF/NaF/KF molar percentages; FLiNaK denotes 46.5/11.5/42.0. Experimental composition coverage is shown in the main text.

\begin{figure}[!htbp]
\centering\includegraphics[width=\textwidth,height=0.78\textheight,keepaspectratio]{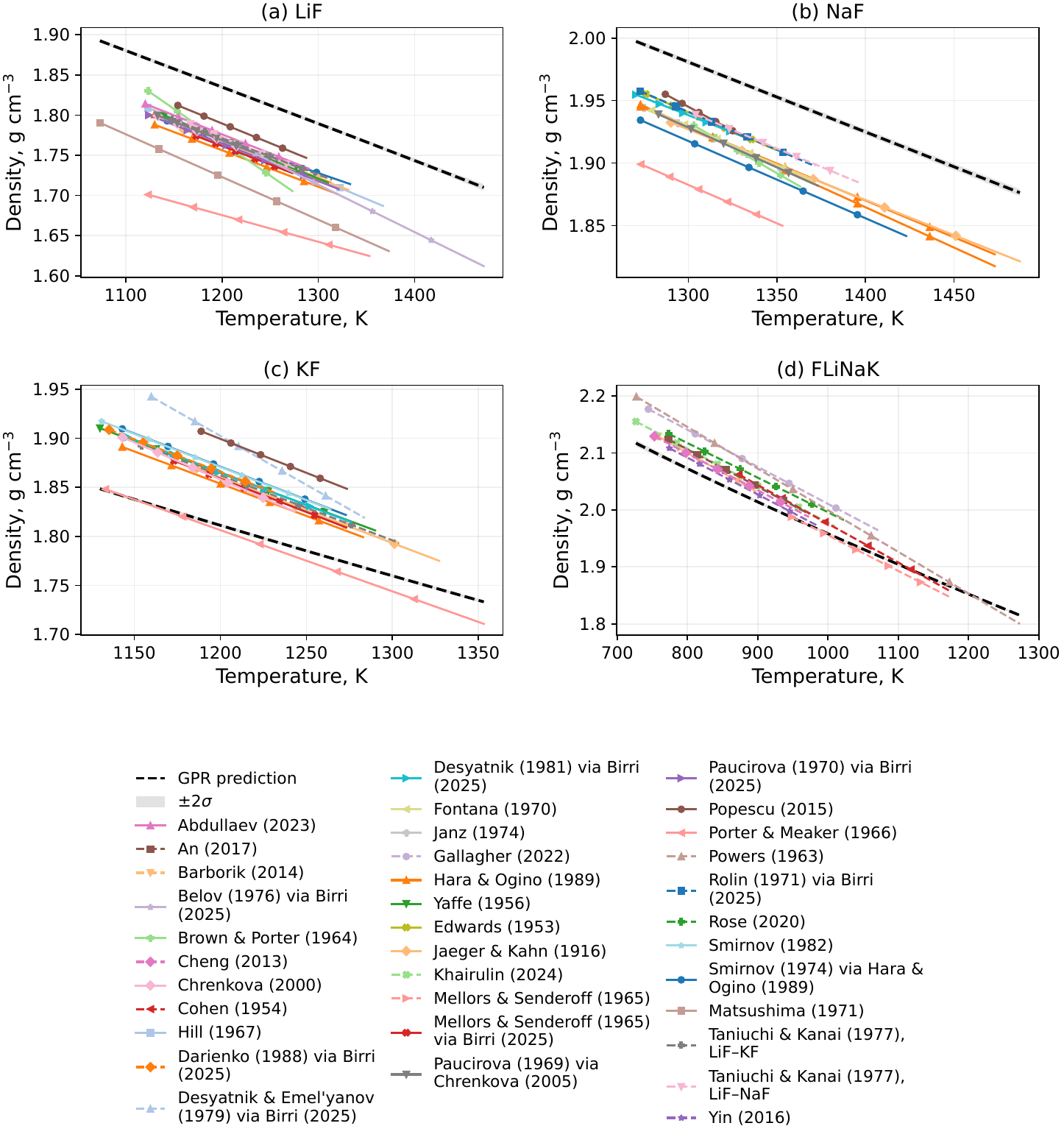}
\caption{Calculated and experimental density for LiF, NaF, KF, FLiNaK. Black dashed curves show the GPR predictions, and gray bands indicate $\pm2\sigma$. Colored curves represent published correlations; unconnected symbols denote tabulated or digitized measurements. Source references: \protect\cite{SI-Edwards1953,SI-FontanaWinand1970,SI-PorterMeaker1966,SI-Powers1963,SI-Abdullaev2023,SI-GallagherDensity2022,SI-BirriEtAl2025,SI-An2017,SI-Hill1967,SI-Rose2020,SI-Barborik2014,SI-JaegerKahn1916,SI-HaraOgino1989,SI-BrownPorter1964,SI-Janz1974,SI-SmirnovStepanov1982,SI-Cheng2013,SI-Khairulin2024,SI-Chrenkova2000,SI-Matsushima1971,SI-Taniuchi1977_LiFKF,SI-Taniuchi1977_LiFNaF,SI-CohenJones1954,SI-MellorsSenderoff1965,SI-YaffeVanArtsdalen1956,SI-Chrenkova2005,SI-PopescuConstantin2015,SI-Yin2016}.}
\label{SI-fig:compact_density_01}
\end{figure}\clearpage
\begin{figure}[!htbp]
\centering\includegraphics[width=\textwidth,height=0.78\textheight,keepaspectratio]{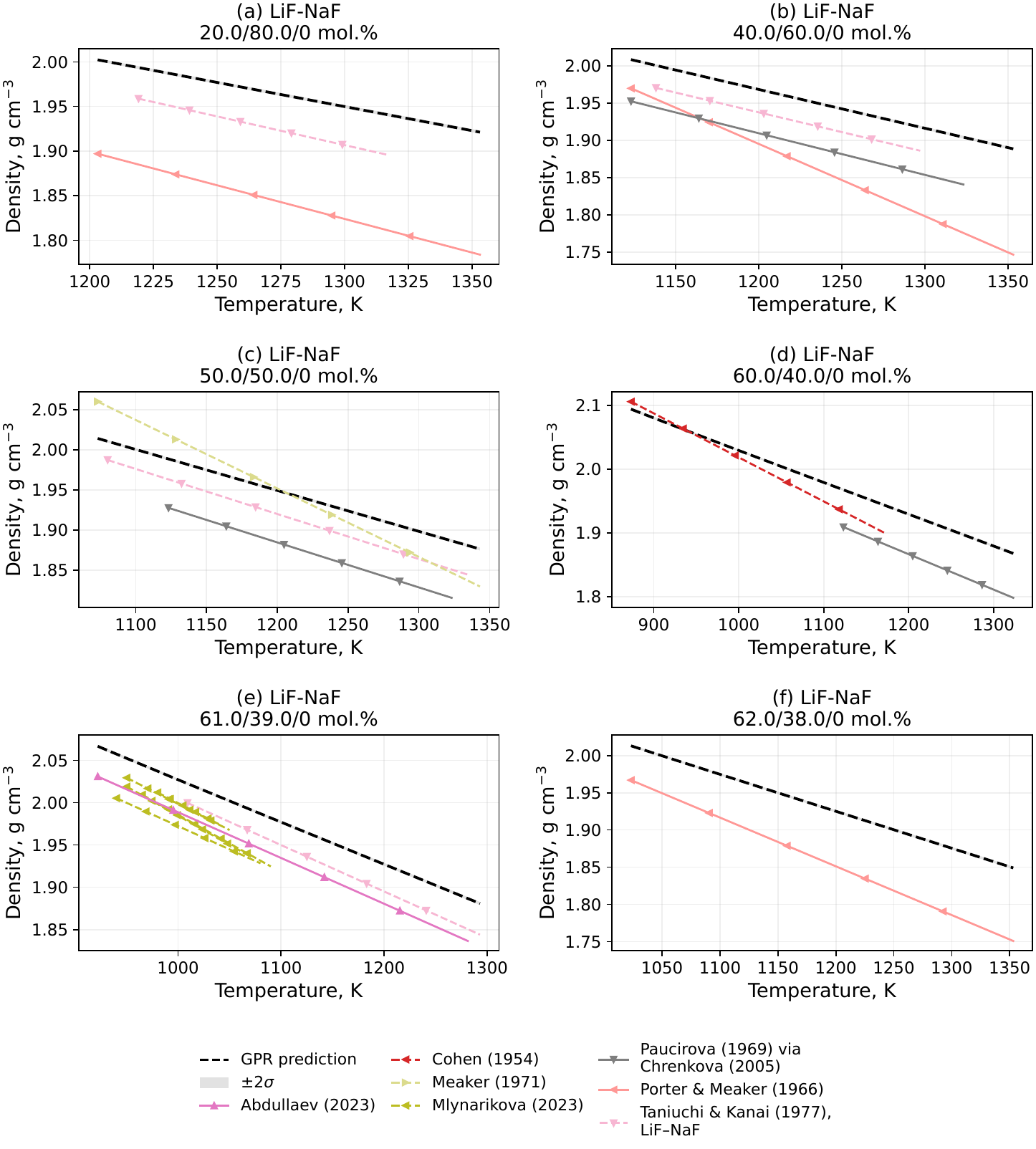}
\caption{Calculated and experimental density for LiF--NaF. Black dashed curves show the GPR predictions, and gray bands indicate $\pm2\sigma$. Colored curves represent published correlations; unconnected symbols denote tabulated or digitized measurements. Numerical triples in panel titles give LiF/NaF/KF mol.\% in that order. Source references: \protect\cite{SI-Abdullaev2023,SI-CohenJones1954,SI-Meaker1971,SI-Mlynarikova2023,SI-Chrenkova2005,SI-PorterMeaker1966,SI-Taniuchi1977_LiFNaF}.}
\label{SI-fig:compact_density_02}
\end{figure}\clearpage
\begin{figure}[!htbp]
\centering\includegraphics[width=\textwidth,height=0.78\textheight,keepaspectratio]{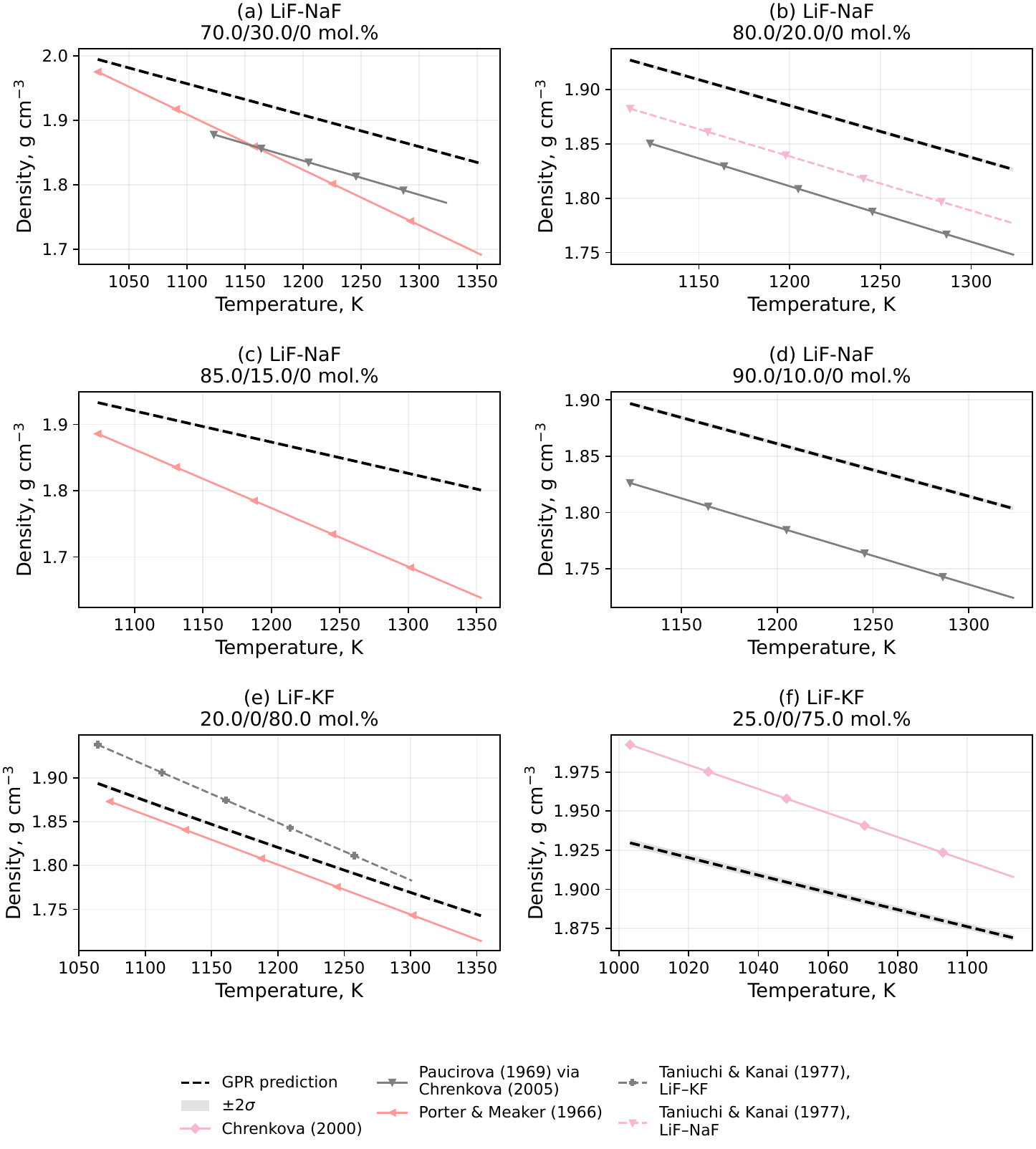}
\caption{Calculated and experimental density for LiF--NaF, LiF--KF. Black dashed curves show the GPR predictions, and gray bands indicate $\pm2\sigma$. Colored curves represent published correlations; unconnected symbols denote tabulated or digitized measurements. Numerical triples in panel titles give LiF/NaF/KF mol.\% in that order. Source references: \protect\cite{SI-Chrenkova2000,SI-Chrenkova2005,SI-PorterMeaker1966,SI-Taniuchi1977_LiFKF,SI-Taniuchi1977_LiFNaF}.}
\label{SI-fig:compact_density_03}
\end{figure}\clearpage
\begin{figure}[!htbp]
\centering\includegraphics[width=\textwidth,height=0.78\textheight,keepaspectratio]{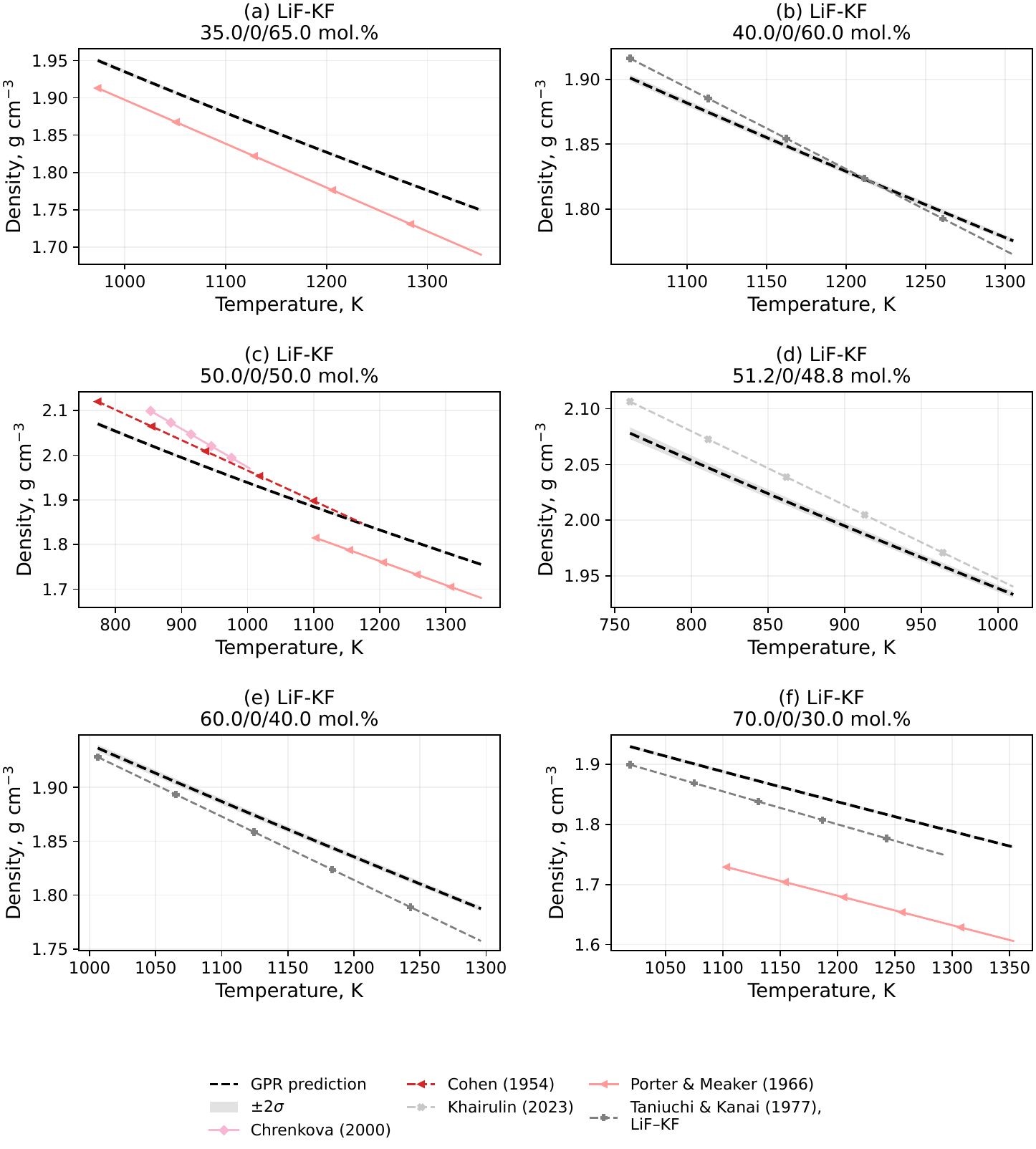}
\caption{Calculated and experimental density for LiF--KF. Black dashed curves show the GPR predictions, and gray bands indicate $\pm2\sigma$. Colored curves represent published correlations; unconnected symbols denote tabulated or digitized measurements. Numerical triples in panel titles give LiF/NaF/KF mol.\% in that order. Source references: \protect\cite{SI-CohenJones1954,SI-Khairulin2023,SI-Chrenkova2000,SI-PorterMeaker1966,SI-Taniuchi1977_LiFKF}.}
\label{SI-fig:compact_density_04}
\end{figure}\clearpage
\begin{figure}[!htbp]
\centering\includegraphics[width=\textwidth,height=0.78\textheight,keepaspectratio]{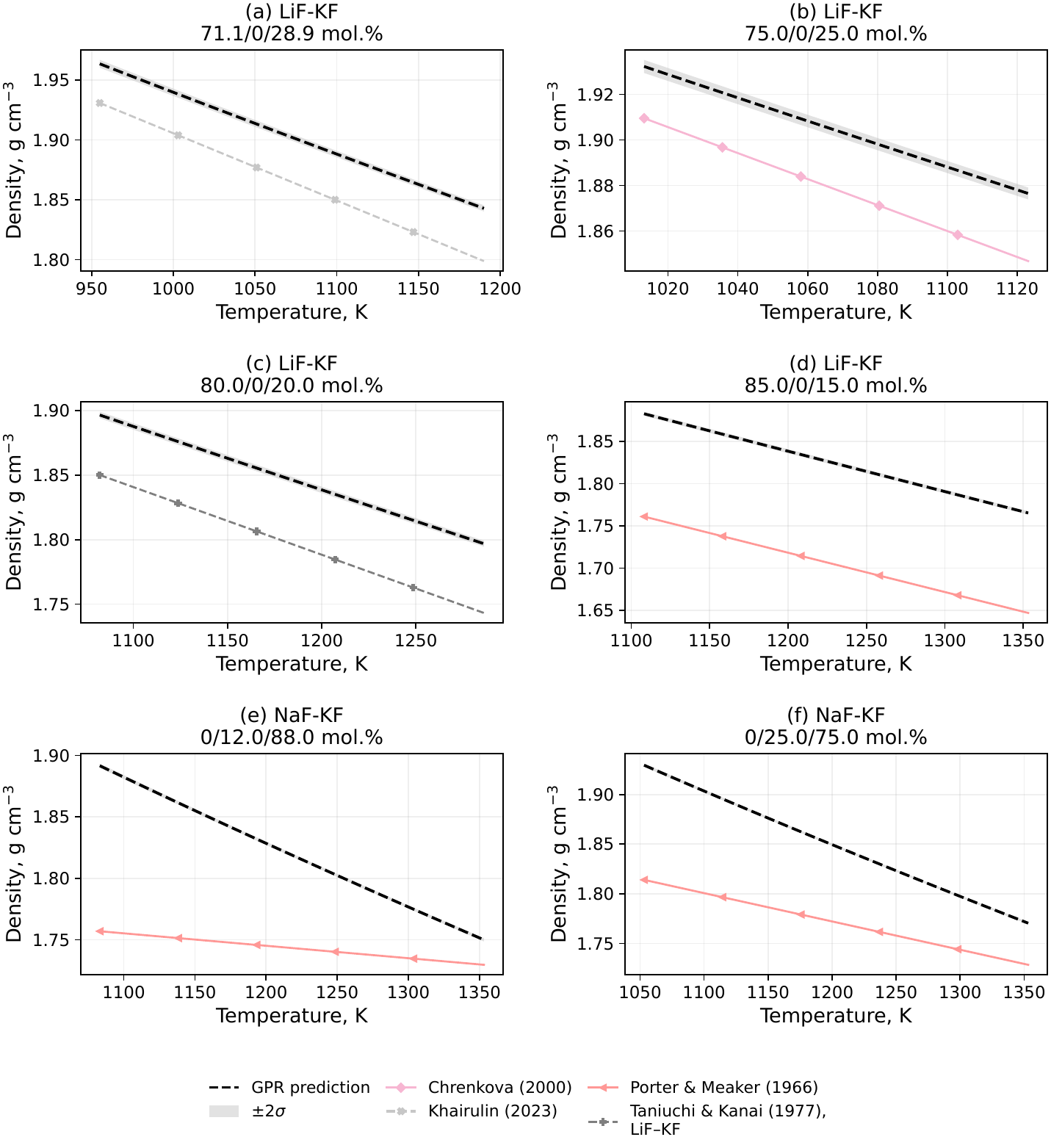}
\caption{Calculated and experimental density for LiF--KF, NaF--KF. Black dashed curves show the GPR predictions, and gray bands indicate $\pm2\sigma$. Colored curves represent published correlations; unconnected symbols denote tabulated or digitized measurements. Numerical triples in panel titles give LiF/NaF/KF mol.\% in that order. Source references: \protect\cite{SI-Chrenkova2000,SI-Khairulin2023,SI-PorterMeaker1966,SI-Taniuchi1977_LiFKF}.}
\label{SI-fig:compact_density_05}
\end{figure}\clearpage
\begin{figure}[!htbp]
\centering\includegraphics[width=\textwidth,height=0.78\textheight,keepaspectratio]{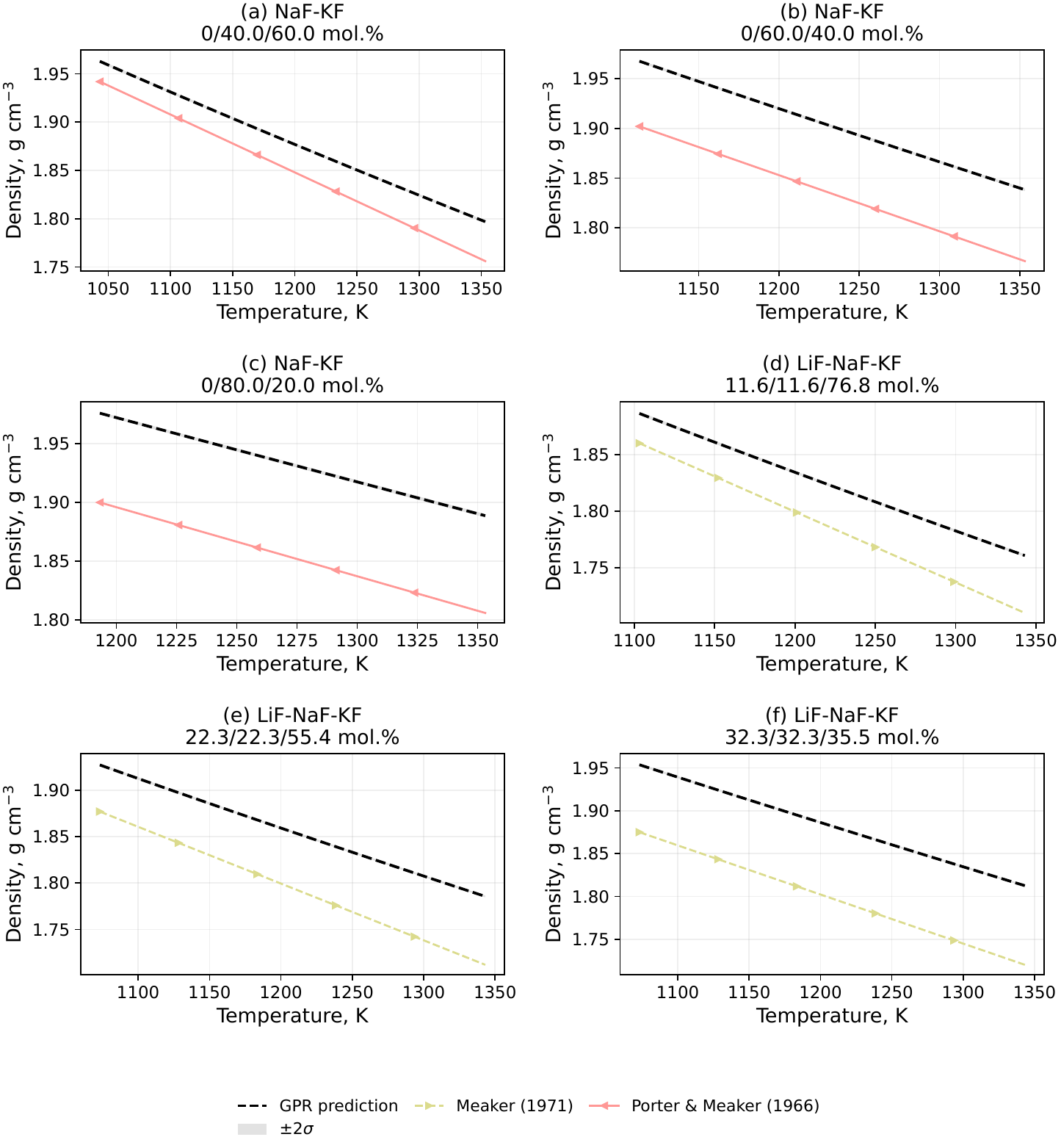}
\caption{Calculated and experimental density for NaF--KF, LiF--NaF--KF. Black dashed curves show the GPR predictions, and gray bands indicate $\pm2\sigma$. Colored curves represent published correlations; unconnected symbols denote tabulated or digitized measurements. Numerical triples in panel titles give LiF/NaF/KF mol.\% in that order. Source references: \protect\cite{SI-Meaker1971,SI-PorterMeaker1966}.}
\label{SI-fig:compact_density_06}
\end{figure}\clearpage
\begin{figure}[!htbp]
\centering\includegraphics[width=\textwidth,height=0.78\textheight,keepaspectratio]{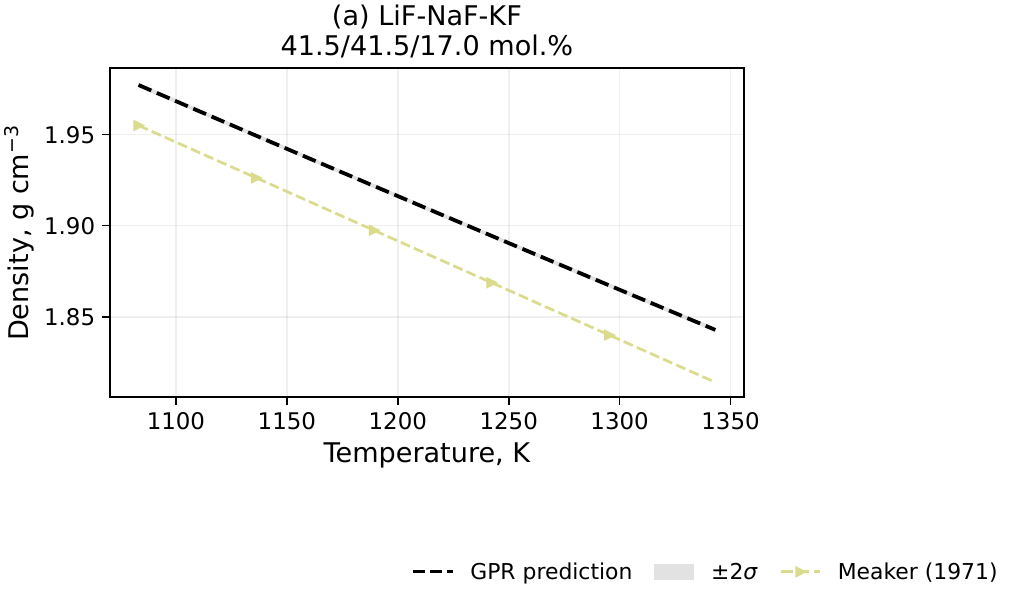}
\caption{Calculated and experimental density for LiF--NaF--KF. Black dashed curves show the GPR predictions, and gray bands indicate $\pm2\sigma$. Colored curves represent published correlations; unconnected symbols denote tabulated or digitized measurements. Numerical triples in panel titles give LiF/NaF/KF mol.\% in that order. Source references: \protect\cite{SI-Meaker1971}.}
\label{SI-fig:compact_density_07}
\end{figure}\clearpage
\section{Dynamic viscosity}\label{SI-sec:viscosity}
Figures~\ref{SI-fig:compact_viscosity_01}--\ref{SI-fig:compact_viscosity_04} compare the GPR predictions with experimental dynamic viscosity data. Compositions in the panels are given as LiF/NaF/KF molar percentages; FLiNaK denotes 46.5/11.5/42.0. Experimental composition coverage is shown in the main text.

\begin{figure}[!htbp]
\centering\includegraphics[width=\textwidth,height=0.78\textheight,keepaspectratio]{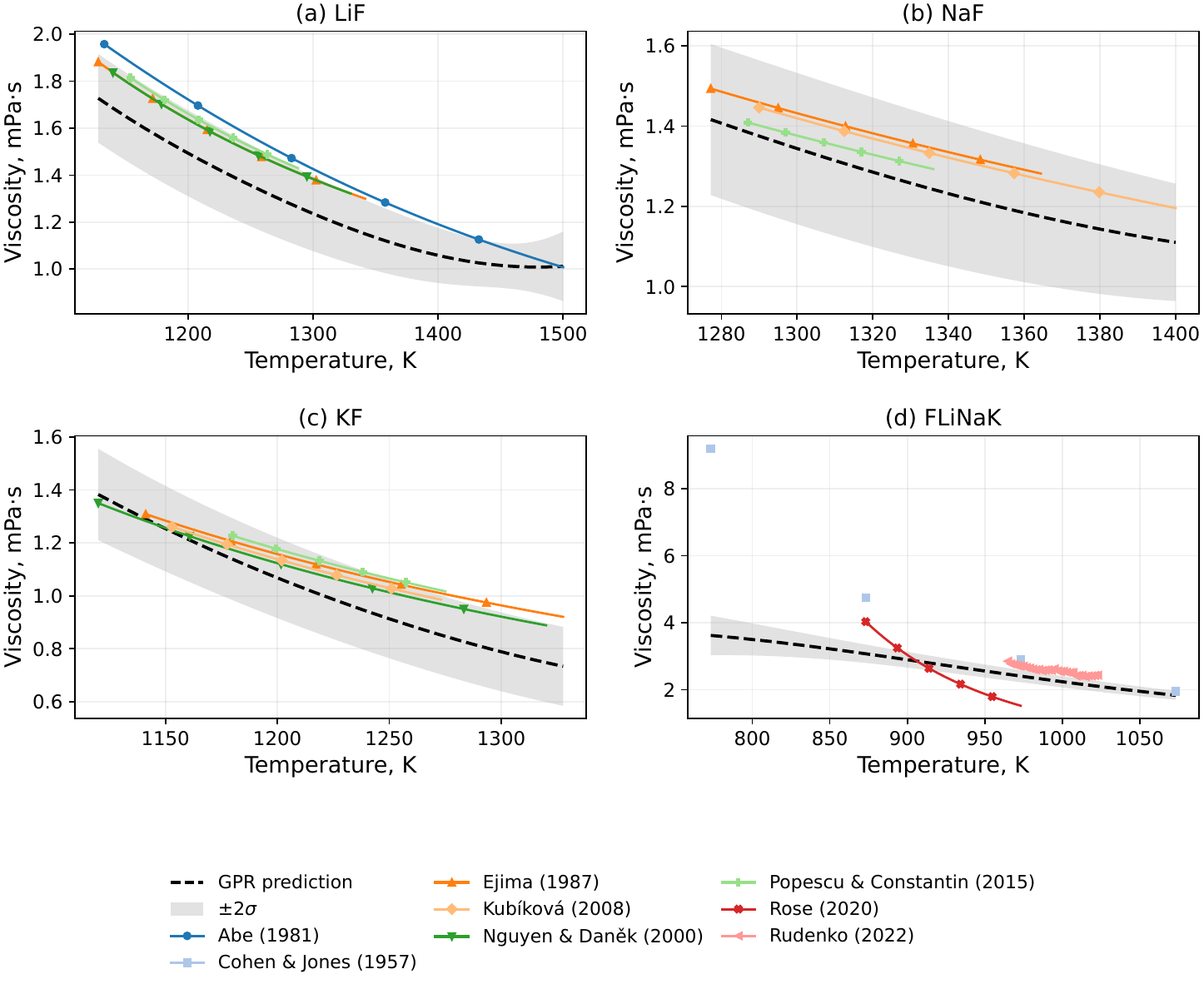}
\caption{Calculated and experimental dynamic viscosity for LiF, NaF, KF, FLiNaK. Black dashed curves show the GPR predictions, and gray bands indicate $\pm2\sigma$. Colored curves represent published correlations; unconnected symbols denote tabulated or digitized measurements. Source references: \protect\cite{SI-Abe1981Viscosity,SI-Ejima1987Viscosity,SI-NguyenDanek2000Viscosity,SI-PopescuConstantin2015Viscosity,SI-Kubikova2008Viscosity,SI-CohenJones1957Viscosity,SI-Rose2020Viscosity,SI-Rudenko2022Viscosity}.}
\label{SI-fig:compact_viscosity_01}
\end{figure}\clearpage
\begin{figure}[!htbp]
\centering\includegraphics[width=\textwidth,height=0.78\textheight,keepaspectratio]{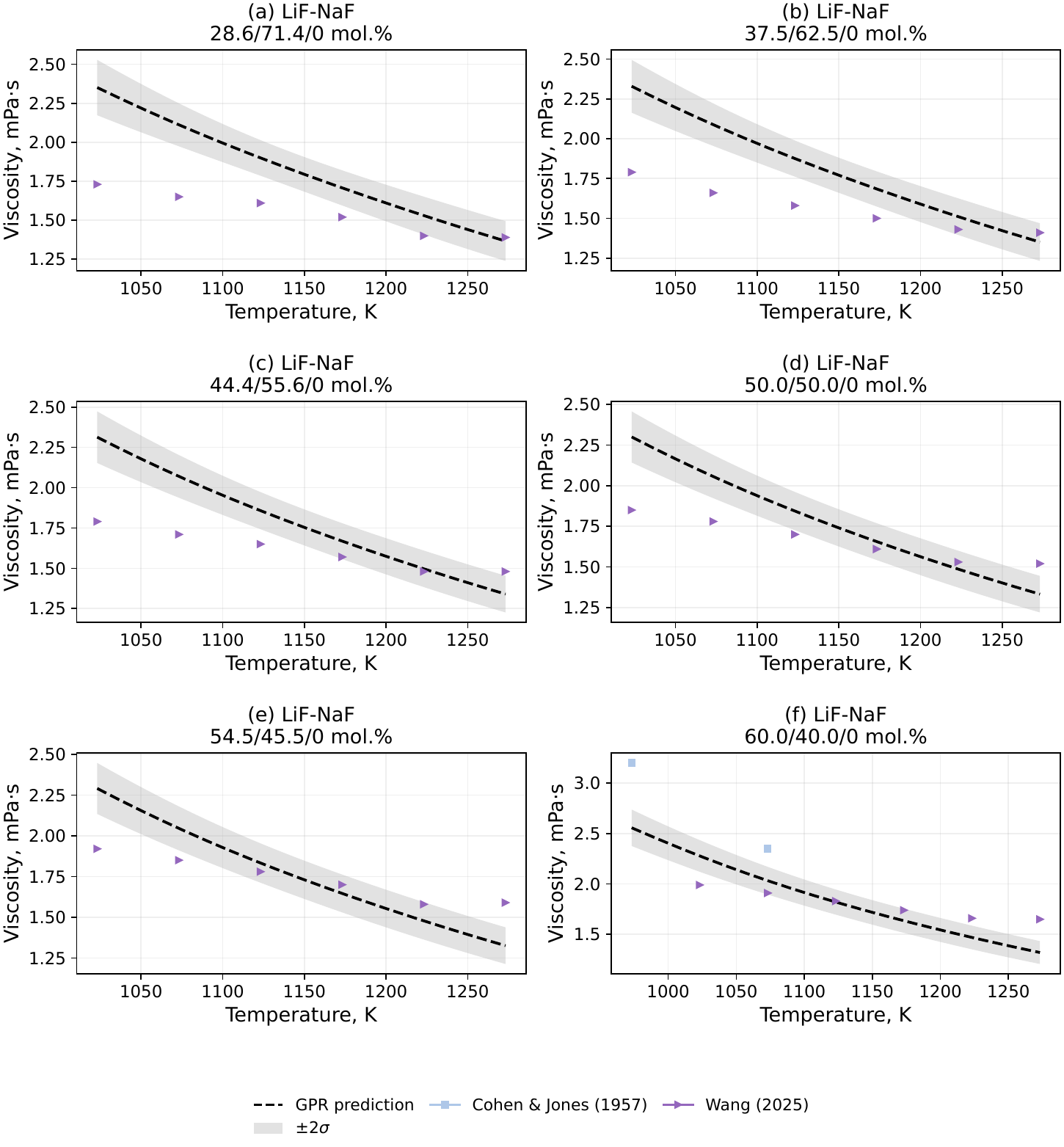}
\caption{Calculated and experimental dynamic viscosity for LiF--NaF. Black dashed curves show the GPR predictions, and gray bands indicate $\pm2\sigma$. Colored curves represent published correlations; unconnected symbols denote tabulated or digitized measurements. Numerical triples in panel titles give LiF/NaF/KF mol.\% in that order. Source references: \protect\cite{SI-CohenJones1957Viscosity,SI-Wang2025Viscosity}.}
\label{SI-fig:compact_viscosity_02}
\end{figure}\clearpage
\begin{figure}[!htbp]
\centering\includegraphics[width=\textwidth,height=0.78\textheight,keepaspectratio]{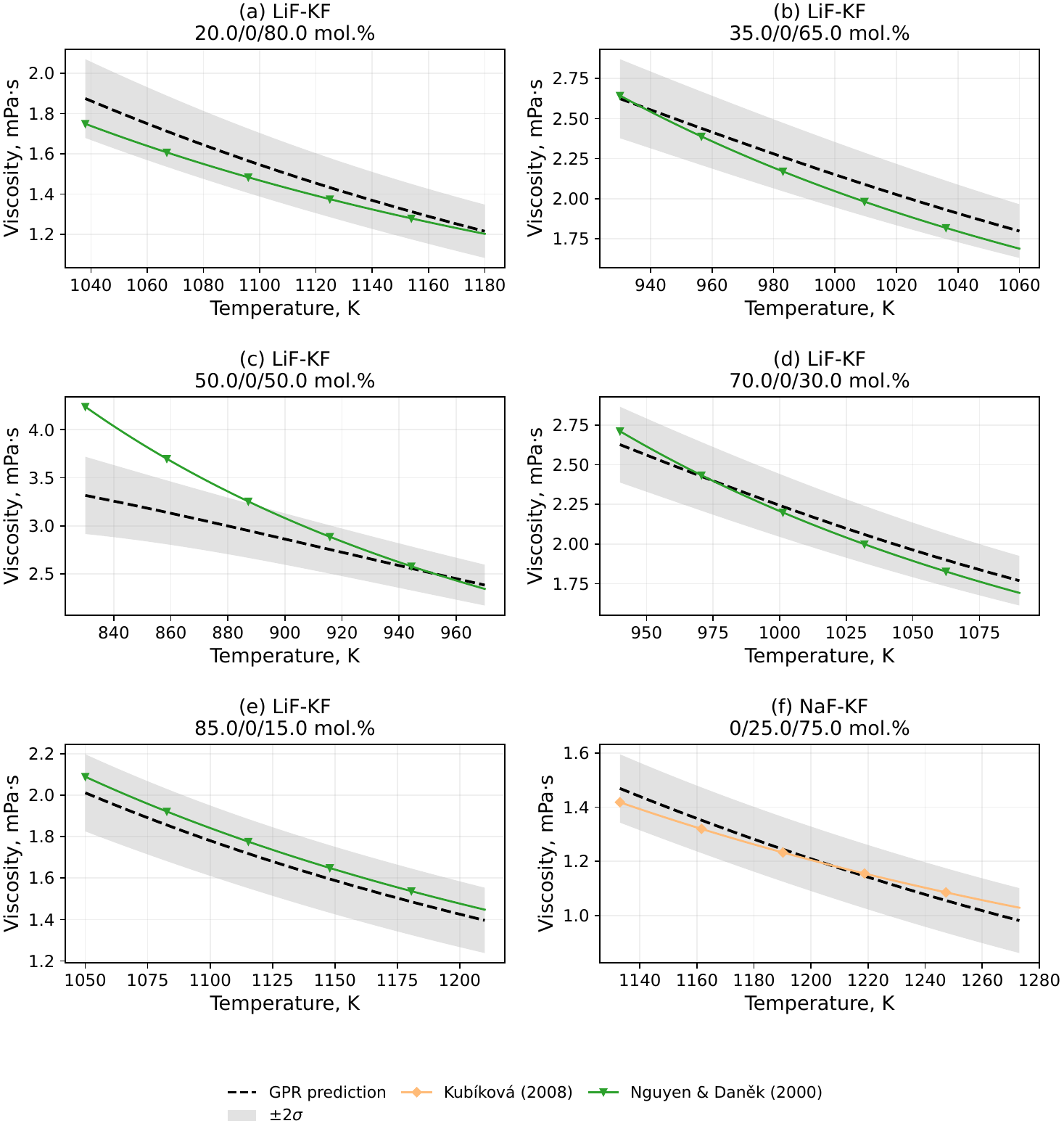}
\caption{Calculated and experimental dynamic viscosity for LiF--KF, NaF--KF. Black dashed curves show the GPR predictions, and gray bands indicate $\pm2\sigma$. Colored curves represent published correlations; unconnected symbols denote tabulated or digitized measurements. Numerical triples in panel titles give LiF/NaF/KF mol.\% in that order. Source references: \protect\cite{SI-NguyenDanek2000Viscosity,SI-Kubikova2008Viscosity}.}
\label{SI-fig:compact_viscosity_03}
\end{figure}\clearpage
\begin{figure}[!htbp]
\centering\includegraphics[width=\textwidth,height=0.78\textheight,keepaspectratio]{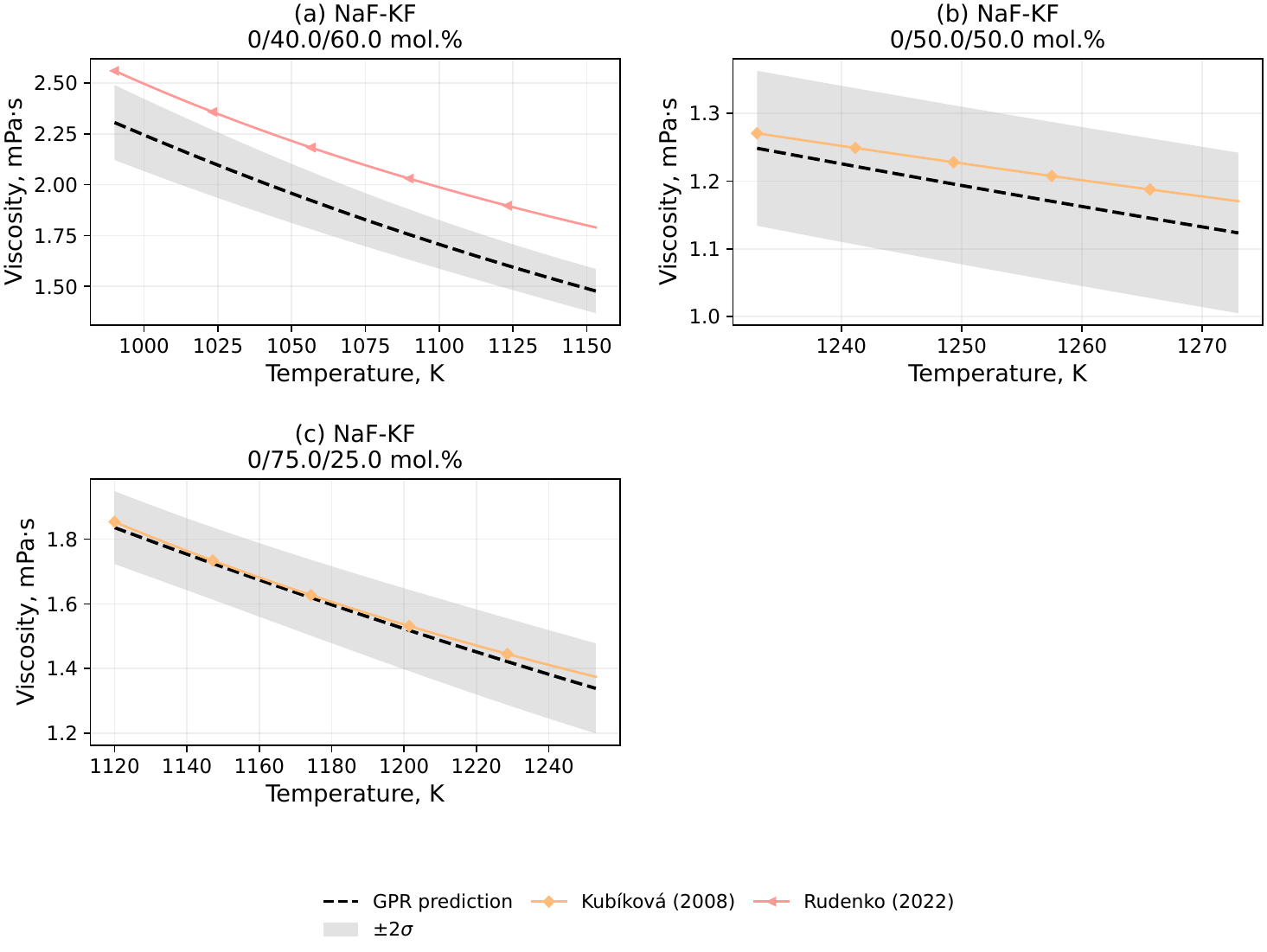}
\caption{Calculated and experimental dynamic viscosity for NaF--KF. Black dashed curves show the GPR predictions, and gray bands indicate $\pm2\sigma$. Colored curves represent published correlations; unconnected symbols denote tabulated or digitized measurements. Numerical triples in panel titles give LiF/NaF/KF mol.\% in that order. Source references: \protect\cite{SI-Kubikova2008Viscosity,SI-Rudenko2022Viscosity}.}
\label{SI-fig:compact_viscosity_04}
\end{figure}\clearpage
\section{Ionic conductivity}\label{SI-sec:conductivity}
Figures~\ref{SI-fig:compact_ionic_conductivity_01}--\ref{SI-fig:compact_ionic_conductivity_07} compare the GPR predictions with the accepted experimental ionic conductivity data. Compositions in the panels are given as LiF/NaF/KF molar percentages; FLiNaK denotes 46.5/11.5/42.0. Experimental composition coverage is shown in the main text.

\begin{figure}[!htbp]
\centering\includegraphics[width=\textwidth,height=0.78\textheight,keepaspectratio]{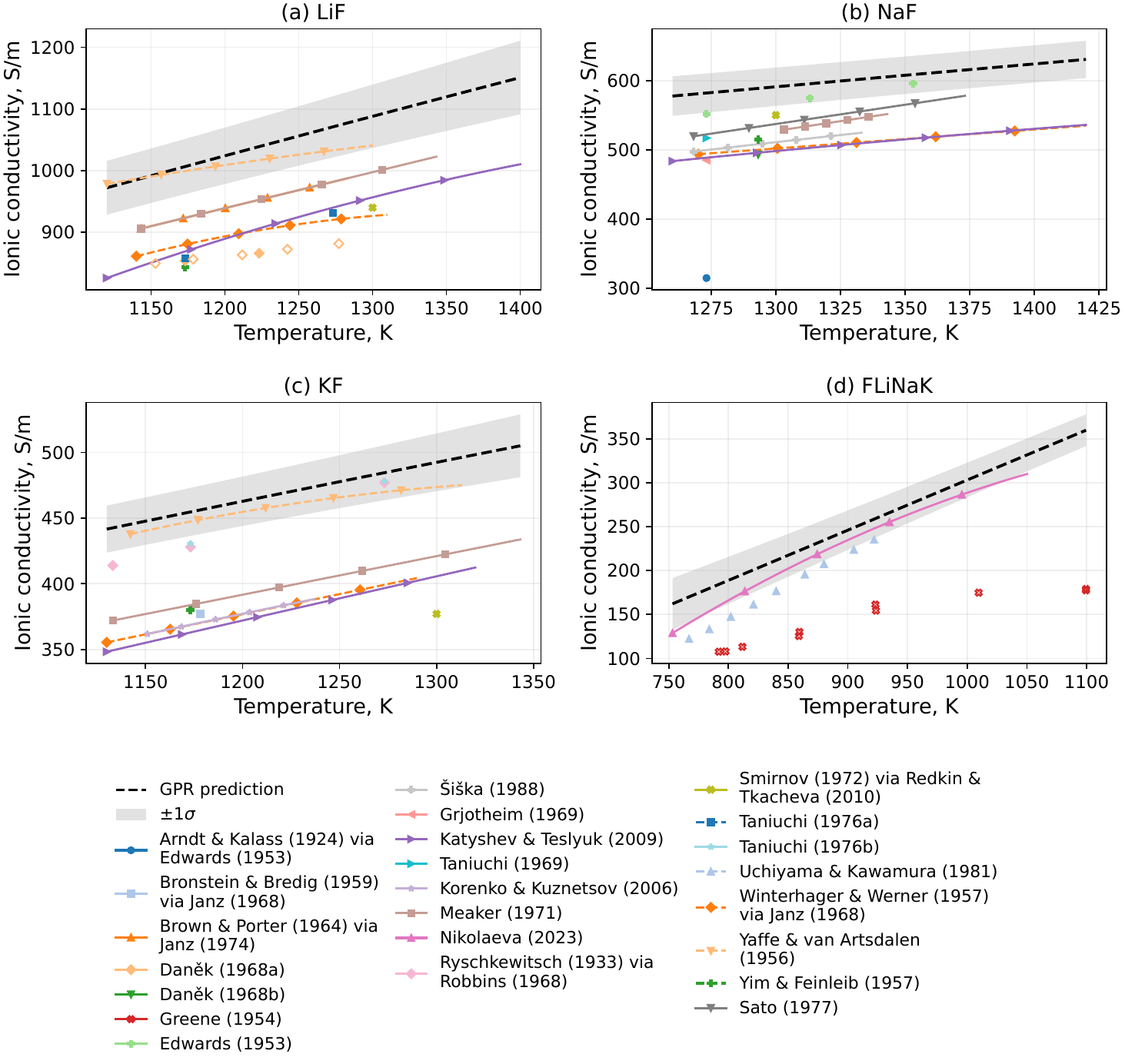}
\caption{Calculated and experimental ionic conductivity for LiF, NaF, KF, FLiNaK. Black dashed curves show the GPR predictions, and gray bands indicate $\pm1\sigma$. Colored curves represent published correlations; unconnected symbols denote tabulated or digitized measurements. Source references: \protect\cite{SI-Edwards1953,SI-icJanz1968,SI-Janz1974,SI-icDanekMalinovskyMatiasovsky1968LiF,SI-icDanekMalinovskyMatiasovsky1968Method,SI-icGreene1954,SI-icGrjotheim1969,SI-icKatyshevTeslyuk2009,SI-icKorenkoKuznetsov2006,SI-Meaker1971,SI-icNikolaevaEtAl2023FLiNaKCeF3,SI-icRobbins1968MoltenFluorides,SI-icSatoKojimaEjima1977,SI-icSiskaEtAl1988NaFAlF3,SI-icRedkinTkacheva2010,SI-icTaniuchi1969,SI-icTaniuchiKanai1976,SI-icTaniuchiKanaiInoue1976,SI-icUchiyamaKawamura1981,SI-YaffeVanArtsdalen1956,SI-icYimFeinleib1957PartII}.}
\label{SI-fig:compact_ionic_conductivity_01}
\end{figure}\clearpage
\begin{figure}[!htbp]
\centering\includegraphics[width=\textwidth,height=0.78\textheight,keepaspectratio]{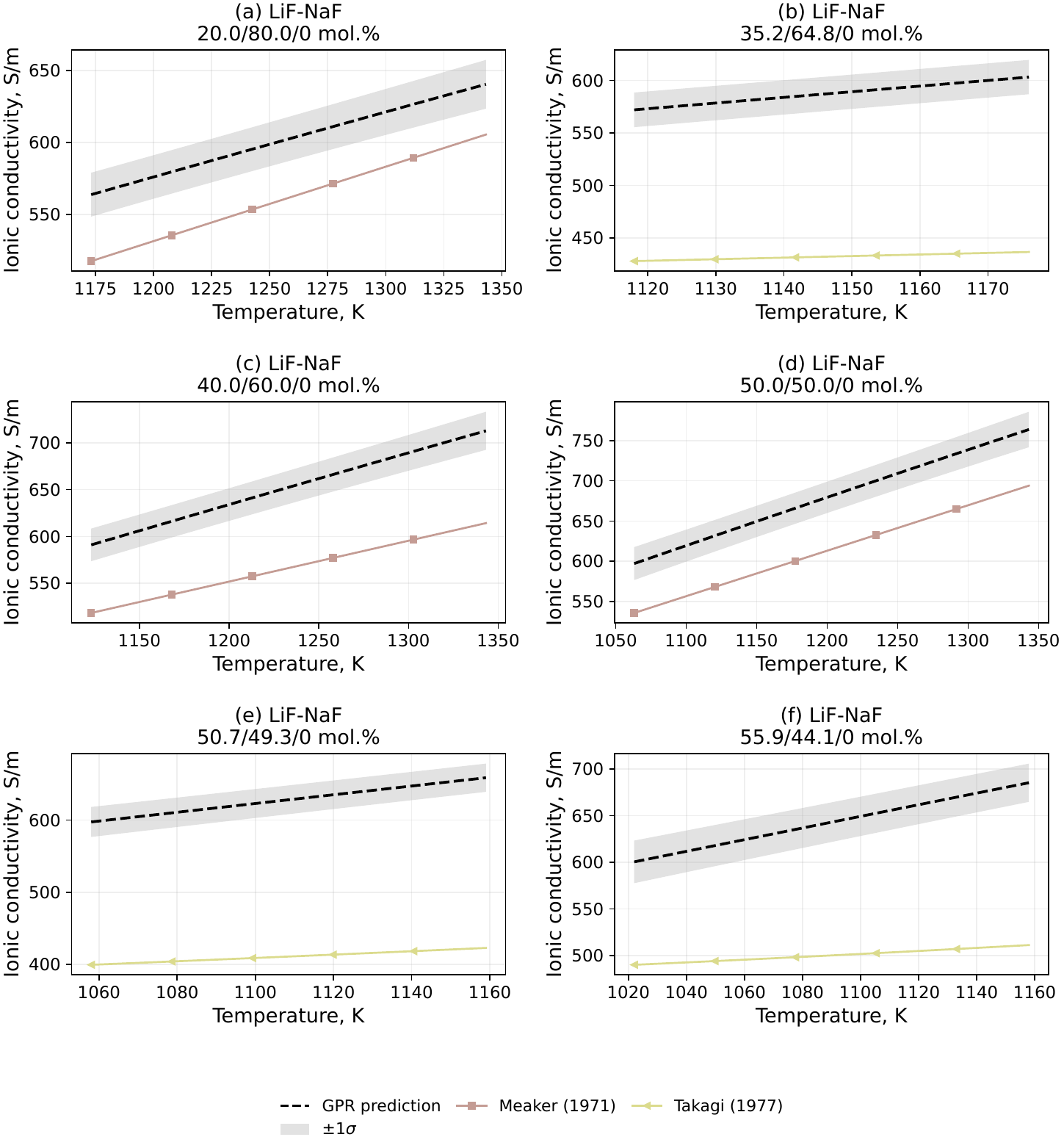}
\caption{Calculated and experimental ionic conductivity for LiF--NaF. Black dashed curves show the GPR predictions, and gray bands indicate $\pm1\sigma$. Colored curves represent published correlations; unconnected symbols denote tabulated or digitized measurements. Numerical triples in panel titles give LiF/NaF/KF mol.\% in that order. Source references: \protect\cite{SI-Meaker1971,SI-icTakagiEtAl1977}.}
\label{SI-fig:compact_ionic_conductivity_02}
\end{figure}\clearpage
\begin{figure}[!htbp]
\centering\includegraphics[width=\textwidth,height=0.78\textheight,keepaspectratio]{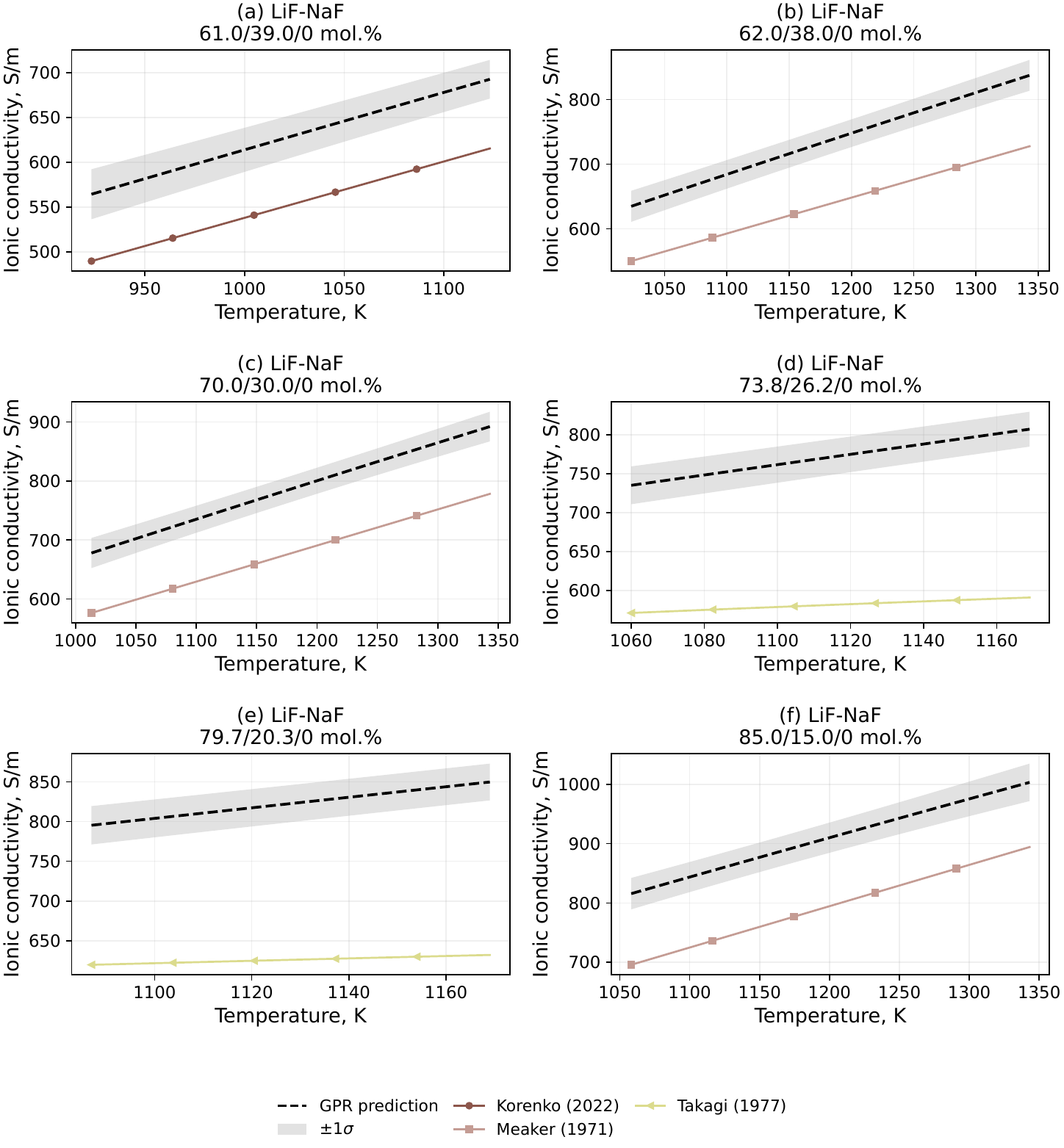}
\caption{Calculated and experimental ionic conductivity for LiF--NaF. Black dashed curves show the GPR predictions, and gray bands indicate $\pm1\sigma$. Colored curves represent published correlations; unconnected symbols denote tabulated or digitized measurements. Numerical triples in panel titles give LiF/NaF/KF mol.\% in that order. Source references: \protect\cite{SI-icKorenkoEtAl2022NdF3,SI-Meaker1971,SI-icTakagiEtAl1977}.}
\label{SI-fig:compact_ionic_conductivity_03}
\end{figure}\clearpage
\begin{figure}[!htbp]
\centering\includegraphics[width=\textwidth,height=0.78\textheight,keepaspectratio]{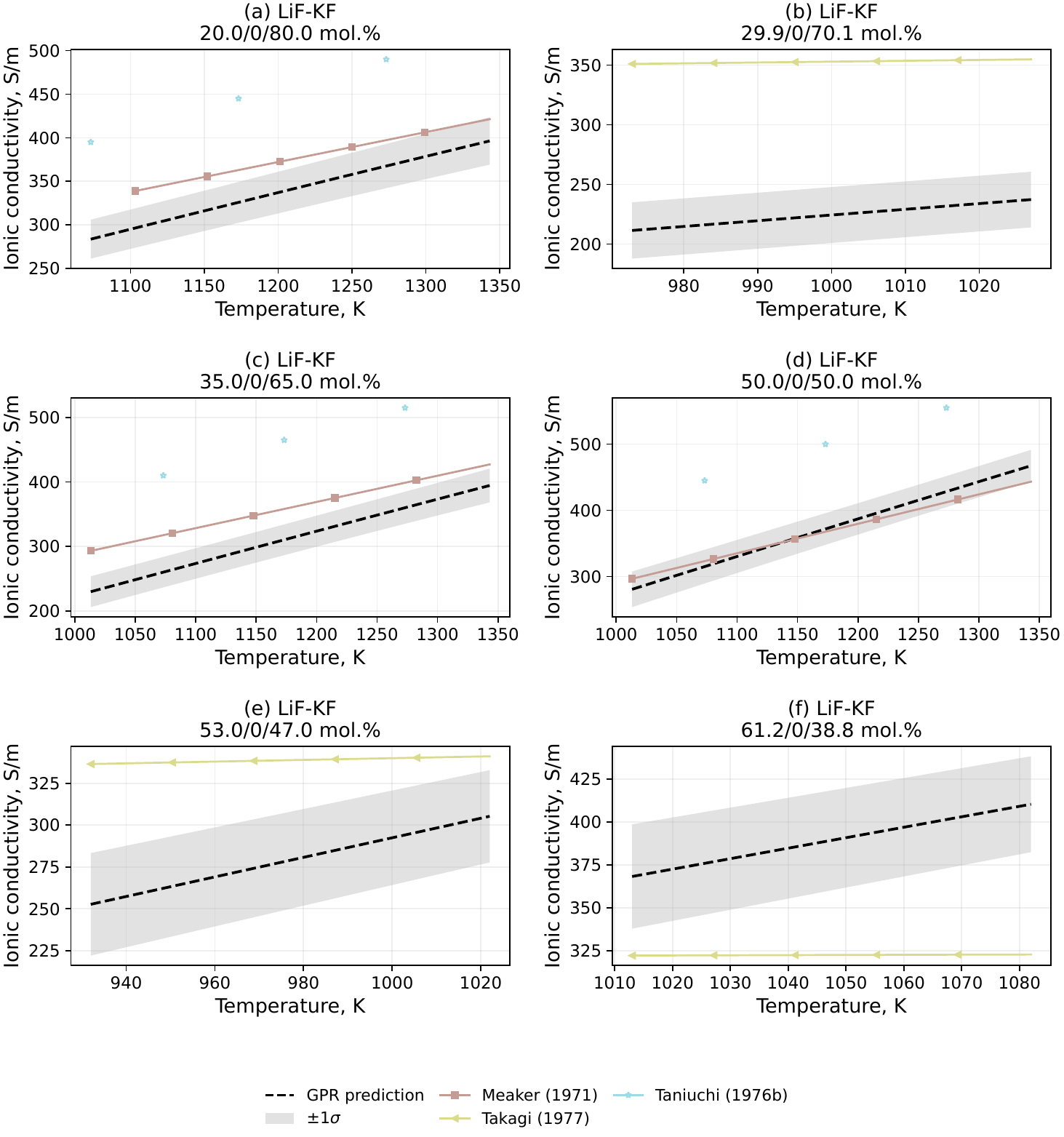}
\caption{Calculated and experimental ionic conductivity for LiF--KF. Black dashed curves show the GPR predictions, and gray bands indicate $\pm1\sigma$. Colored curves represent published correlations; unconnected symbols denote tabulated or digitized measurements. Numerical triples in panel titles give LiF/NaF/KF mol.\% in that order. Source references: \protect\cite{SI-Meaker1971,SI-icTakagiEtAl1977,SI-icTaniuchiKanai1976}.}
\label{SI-fig:compact_ionic_conductivity_04}
\end{figure}\clearpage
\begin{figure}[!htbp]
\centering\includegraphics[width=\textwidth,height=0.78\textheight,keepaspectratio]{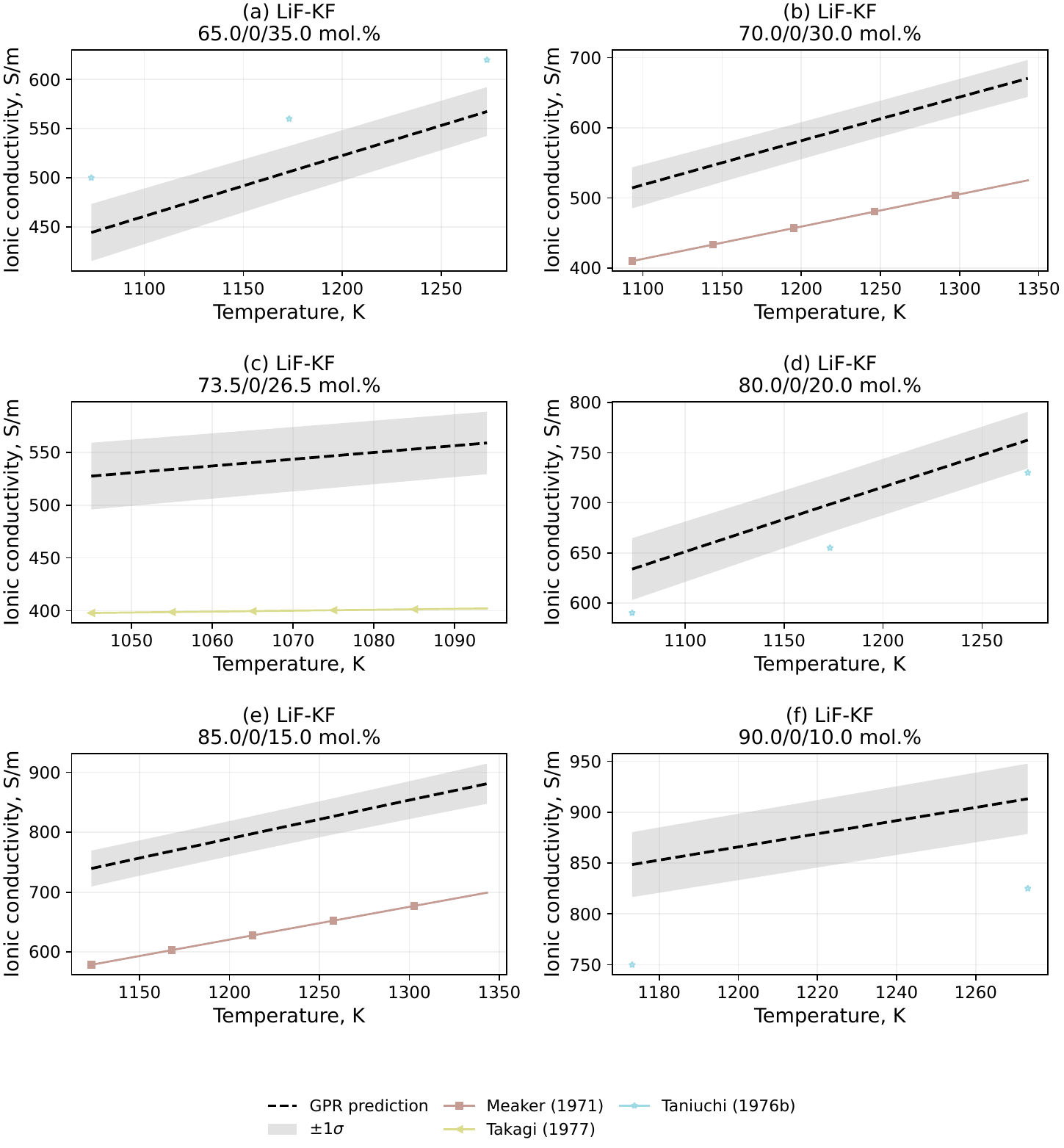}
\caption{Calculated and experimental ionic conductivity for LiF--KF. Black dashed curves show the GPR predictions, and gray bands indicate $\pm1\sigma$. Colored curves represent published correlations; unconnected symbols denote tabulated or digitized measurements. Numerical triples in panel titles give LiF/NaF/KF mol.\% in that order. Source references: \protect\cite{SI-Meaker1971,SI-icTakagiEtAl1977,SI-icTaniuchiKanai1976}.}
\label{SI-fig:compact_ionic_conductivity_05}
\end{figure}\clearpage
\begin{figure}[!htbp]
\centering\includegraphics[width=\textwidth,height=0.78\textheight,keepaspectratio]{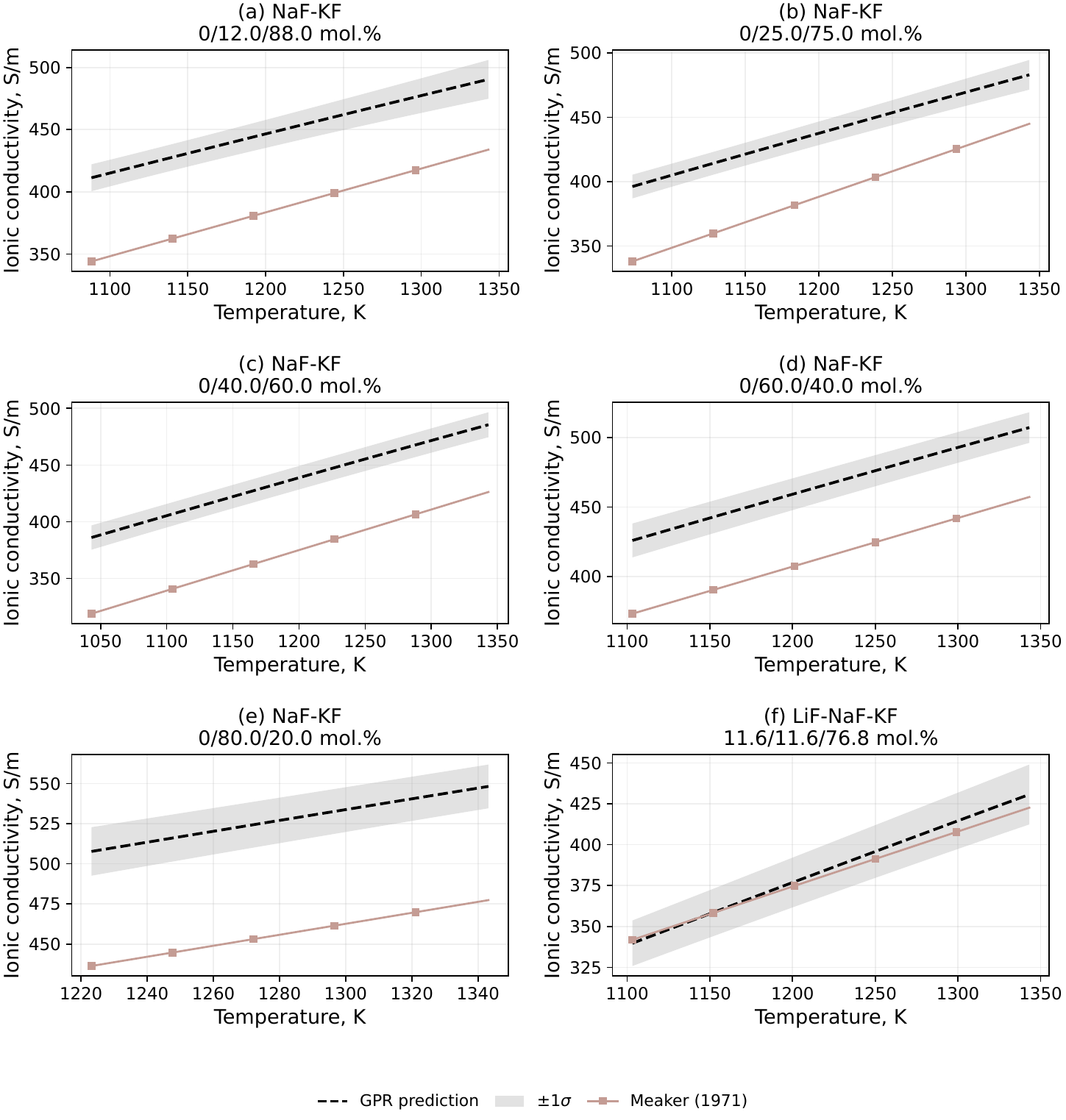}
\caption{Calculated and experimental ionic conductivity for NaF--KF, LiF--NaF--KF. Black dashed curves show the GPR predictions, and gray bands indicate $\pm1\sigma$. Colored curves represent published correlations; unconnected symbols denote tabulated or digitized measurements. Numerical triples in panel titles give LiF/NaF/KF mol.\% in that order. Source references: \protect\cite{SI-Meaker1971}.}
\label{SI-fig:compact_ionic_conductivity_06}
\end{figure}\clearpage
\begin{figure}[!htbp]
\centering\includegraphics[width=\textwidth,height=0.78\textheight,keepaspectratio]{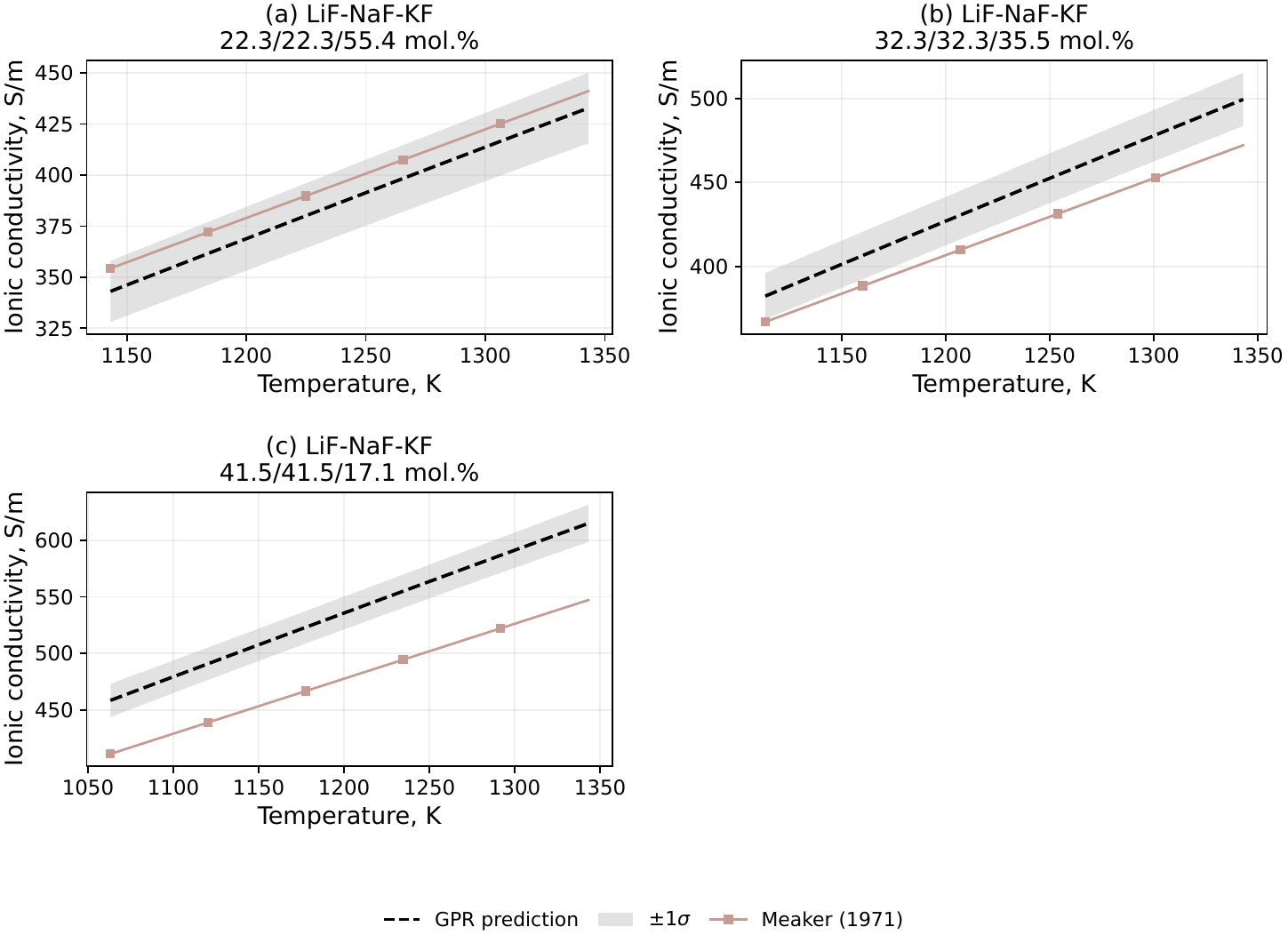}
\caption{Calculated and experimental ionic conductivity for LiF--NaF--KF. Black dashed curves show the GPR predictions, and gray bands indicate $\pm1\sigma$. Colored curves represent published correlations; unconnected symbols denote tabulated or digitized measurements. Numerical triples in panel titles give LiF/NaF/KF mol.\% in that order. Source references: \protect\cite{SI-Meaker1971}.}
\label{SI-fig:compact_ionic_conductivity_07}
\end{figure}

\clearpage
\endgroup

\end{document}